\documentclass[aps,prd,showpacs,floatfix,twocolumn,
superscriptaddress,
nofootinbib,preprintnumbers,
10pt]{revtex4-2}
\makeatletter
\def\p@subsection{}
\makeatother

\usepackage{graphicx,amsmath,amssymb,lipsum,bm}

\usepackage[dvipsnames]{xcolor}
\definecolor{xlinkcolor}{rgb}{0.7752941176470588, 0.22078431372549023, 0.2262745098039215}
\definecolor{BrickRed}{rgb}{0.7752941176470588, 0.22078431372549023, 0.2262745098039215}
\definecolor{xlinkcolor}{HTML}{1c1e94}
\usepackage{booktabs} 
\usepackage[normalem]{ulem}
\usepackage[utf8]{inputenc} 
\usepackage{mathtools}
\usepackage{aux_files/aas_macros}
\usepackage{xspace}

\usepackage{ulem}
\usepackage{diagbox}

\usepackage[dvipsnames]{xcolor}
\usepackage{mathrsfs}
\usepackage[T1]{fontenc}
\usepackage[colorlinks=true,citecolor=xlinkcolor,linkcolor=xlinkcolor,urlcolor=xlinkcolor, backref=false,pdfborder={0 0 0}]{hyperref}

\newcommand{\beqa}{\begin{eqnarray}}
\newcommand{\eeqa}{\end{eqnarray}}

\newcommand{\be}{\begin{equation}}
\newcommand{\ee}{\end{equation}}
\newcommand{\beq}{\begin{equation}}
\newcommand{\eeq}{\end{equation}}

\newcommand\G{\mathcal{G}_2}

\newcommand{\bseq}{\begin{subequations}}
\newcommand{\eseq}{\end{subequations}}

\renewcommand{\ln}{\mathop{\rm ln}\nolimits}

\def\ltsima{$\; \buildrel < \over \sim \;$\xspace}
\def\gtsima{$\; \buildrel > \over \sim \;$\xspace}
\def\simlt{\lower.5ex\hbox{\ltsima}}
\def\simgt{\lower.5ex\hbox{\gtsima}}

\newcommand{\hinvMpc}{\,h^{-1}\, {\rm Mpc}\xspace}

\newcommand{\hMpcinv}{\,h\, {\rm Mpc}^{-1}\xspace}

\newcommand{\zeff}{z_{\rm eff}}

\newcommand{\Lya}{Ly-$\alpha$\xspace}

\def\gsim{\raise0.3ex\hbox{$\;>$\kern-0.75em\raise-1.1ex\hbox{$\sim\;$}}}
\def\lsim{\raise0.3ex\hbox{$\;<$\kern-0.75em\raise-1.1ex\hbox{$\sim\;$}}}

\def\beqn#1{\begin{equation}\label{#1}}
\def\eeqn{\end{equation}}

\def\beqa#1{\begin{eqnarray}\label{#1}}
\def\eeqa{\end{eqnarray}}

\def\Z2{$\mathcal{Z_2}$}

\newcommand{\LCDM}{$\Lambda$CDM\xspace}

\newcommand {\ignore}[1]{}

\DeclareRobustCommand{\ion}[2]{%
\relax\ifmmode
\ifx\testbx\f@series
{\mathbf{#1\,\mathsc{#2}}}\else
{\mathrm{#1\,\mathsc{#2}}}\fi
\else\textup{#1\,{\mdseries\textsc{#2}}}%
\fi}

\newcommand{\MIT}{Center for Theoretical Physics -- a Leinweber Institute, Massachusetts Institute of Technology, Cambridge, MA 02139, USA}
\newcommand{\IAIFI}{The NSF AI Institute for Artificial Intelligence and Fundamental Interactions, Cambridge, MA 02139, USA}

\begin{document}

\preprint{MIT-CTP/6070}

\title{Dark Matter Constraints from Cosmological Matter Power Reconstruction}

\author{Roger de Belsunce}
\email{belsunce@mit.edu}
\affiliation{\MIT}
\affiliation{\IAIFI}
\author{Mikhail M. Ivanov}
\email{ivanov99@mit.edu}
\affiliation{\MIT}
\affiliation{\IAIFI}
\author{James M.~Sullivan}
\email{jms3@mit.edu}\thanks{Brinson Prize Fellow}
\affiliation{\MIT}
\affiliation{\IAIFI}
\author{Vera Gluscevic}
\email{vera.gluscevic@usc.edu}
\affiliation{Department of Physics \& Astronomy, University of Southern California, Los Angeles, CA, 90089, USA}
\affiliation{Institute for Advanced Study, 1 Einstein Drive, Princeton, NJ 08540, USA}
\affiliation{Center for Computational Astrophysics, Flatiron Institute, 162 5th Avenue, New York, NY, 10010, USA}
\author{Anton~Chudaykin}
\affiliation{Ru\dj er Bo\v{s}kovi\'c Institute, Bijeni\v{c}ka cesta 54, 10000 Zagreb, Croatia}
\affiliation{D\'epartement de Physique Th\'eorique and Center for Astroparticle Physics,\\
Universit\'e de Gen\`eve, 24 quai Ernest  Ansermet, 1211 Gen\`eve 4, Switzerland}
\author{Oliver~H.\,E.~Philcox}
\affiliation{Leinweber Institute for Theoretical Physics at Stanford, 382 Via Pueblo, Stanford, CA 94305, USA}
\affiliation{Kavli Institute for Particle Astrophysics and Cosmology, 382 Via Pueblo, Stanford, CA 94305, USA}

\begin{abstract}
\noindent A broad range of models beyond the cold dark matter (CDM) paradigm affect the large-scale structure of the Universe through
 characteristic
 modulations of the linear matter power spectrum, $P(k)$. Many of them lead to 
 scale-dependent modifications of $P(k)$, including free-streaming and interacting dark matter, ultralight axions, non-standard neutrinos, and primordial black holes. 
We propose an efficient method to constrain such models
with a reconstruction of $P(k)$ from its band-powers.
Combining \emph{Planck} and the Atacama Cosmology Telescope (ACT) DR6 observations of the cosmic microwave background (CMB) primary anisotropies and lensing, Dark Energy Spectroscopic Instrument (DESI) DR1 galaxy and quasar clustering, and high-resolution Lyman-$\alpha$ (\Lya) forest data from MIKE/HIRES, we reconstruct $P(k)$ as a set of bandpowers over nearly five decades in wavenumber. 
We assume a $\Lambda$CDM expansion history
and 
account for the cosmology dependence of the matter power spectrum
via a Gaussian approximation
to the full large-scale structure likelihoods. 
We model each tracer except the CMB primaries at one-loop order in effective field theory
which
allows an efficient analytic 
reconstruction of the underlying
linear matter power spectrum.
The resulting bandpowers
can be used to constrain 
dark matter models. 
As an illustration, 
we apply it to two dark matter candidates and constrain
(i) the thermal-relic warm dark matter mass to $m_{\rm WDM} > 4.27\,\mathrm{keV}$ (95\% C.L.); and
(ii) density fractions $f_{\rm ax}$ of an ultralight axion subcomponent in the range $10^{-32}\leq m_a\, [\mathrm{eV}] \leq 10^{-22}$. In particular,  the \Lya forest yields the tightest constraints to date 
for axion masses ($m_a \geq 10^{-25}\,\mathrm{eV}$), $f_{\rm ax}\lesssim 10\%$~(95\% C.L.).
\end{abstract}

\maketitle

\section{Introduction}\label{sec:intro}
 The linear matter power spectrum, $P(k)$, is the central statistical quantity of modern cosmology -- it encodes the clustering of matter in the early Universe, and presents the natural meeting point between cosmological observations and fundamental physics. In the standard cold, collisionless dark matter (CDM) paradigm, the shape of $P(k)$ as a function of the wavenumber $k$ is fixed by a handful of cosmological parameters. However, a broad class of extensions to CDM can leave a distinct imprint on $P(k)$, most prominently on small scales, where the free streaming of warm dark matter (WDM;~\cite{Irsic:2017ixq, Bird2010MinimallyPP, Baur:2016, Viel:2013fqw, Seljak:2006qw, Viel05, Narayanan:2000tp}), ultralight axion mass and interactions~\cite{Grin:2019mub, Svrcek:2006yi, Arvanitaki:2009fg, Arza:2026rsl}, neutrino properties~\cite{He:2025jwp,Parashari:2026dxo,He:2023oke,An:2023mkf,Kreisch:2019yzn,Kreisch:2022zxp,Cyr-Racine:2013jua,Lancaster:2017ksf,Ivanov:2019hqk,DESI:2024mwx,Palanque-Delabrouille:2015pga, Seljak:2005, Viel:2010}, primordial black holes, and other beyond-CDM physics can suppress or enhance power relative to CDM~\cite{Gluscevic:2017ywp,Boddy:2018kfv,Driskell:2022pax,Nadler2025_COZMIC,An:2025gju,Nadler:2024kyz,Nadler:2025crd,Fischer:2025snw,Benson:2026kdp} \citep[for a review, see][]{Bechtol:2022koa}. 
Inferring the shape of $P(k)$ over as wide a range of scales as possible is one of the most direct windows into the nature of the dark sector, assuming 
a $\Lambda$CDM expansion history.\footnote{We refer to the six-parameter $\Lambda$CDM model (spatially flat, power-law scalar adiabatic fluctuations, cosmological constant) as the standard cosmological model~\cite{Planck18}.} 

No single observation captures $P(k)$ in its entirety. Instead, a sequence of complementary cosmological tracers probes the matter distribution at different epochs and on different scales: the cosmic microwave background (CMB) primary anisotropies and lensing constrain the large to intermediate scales~\cite{Planck18, Planck_lensing:2020, Madhavacheril2023, SPT-3G:2025bzu}; galaxy and quasar clustering map the intermediate scales~\cite{DESI:2025fxa}; and the Lyman-$\alpha$ (\Lya) forest, Milky Way substructure, and cosmic shear provide the most sensitive tracers down to small scales~\cite{DES:2020fxi, Dekker2022,Viel:2013fqw,Gilman2020,Nadler:2019zrb,Maamari:2020aqz,Nguyen:2021cnb,Crumrine:2024sdn,Crumrine:2026rnp,Nadler:2024ims,Nadler:2026wtt}. Taken together, these probes span nearly five decades in wavenumber, $(10^{-4}\lesssim k \lesssim 10)\,\hMpcinv$, each tracing the same underlying matter power spectrum at a different effective redshift. Observations of the CMB~\cite{Planck18, Madhavacheril2023}, the baryon acoustic oscillations (BAO;~\cite{DESI:2024mwx, Chudaykin:2025aux}) and Type Ia supernovae~\cite{Scolnic:2021amr} have provided strong support for our standard model of cosmology on large scales. Yet, on small scales this picture is potentially more complex due to the onset of non-linear physics, dark matter signatures, or baryonic physics~\cite{Preston2024}.

Despite their synergies, these tracers are usually analyzed in isolation and compressed into the handful of standard $\Lambda$CDM parameters that best fit each dataset. 
This approach explicitly assumes a particular model of the dark sector and a specific forward model for each tracer. 
As a consequence, constraints on departures from \LCDM are difficult to analyze jointly for multiple probes if not placed on a common modeling footing.

In this work, we perform a unified reconstruction of the linear matter power spectrum, combining CMB lensing, galaxy and quasar clustering, and the \Lya forest into a single, present-day estimate of the linear matter power spectrum, $P(k,z{=}0)$, covering $(10^{-4}\simlt k\, [\hMpcinv] \simlt 10)$. We adopt the bandpower--Fisher strategy first developed in Ref.~\cite{Tegmark2002}~\cite[see also Refs.][]{2019MNRAS.489.2247C, DES:2022qpf, Preston2024, Amendola:2023awr}, in which every probe is given as a window-weighted integral over $P(k)$ and inverted into a set of model-independent bandpowers. We extend this framework in two ways: 
First, we model each late-time tracer in the effective field theory (EFT) of large-scale structure at one-loop order in the power spectrum. This extends the reconstruction into the mildly non-linear regime, which carries additional small-scale information.\footnote{EFT provides a perturbative description of large-scale dynamics by incorporating only the symmetries relevant to the tracer, dimensional analysis and the equivalence principle~\cite{McDonald:2009dh,Baumann:2010tm,Carrasco:2013mua,Ivanov:2022mrd, Belsunce_Sullivan_skewspectrum}.} 
Second, we analytically marginalize over the EFT nuisance (or bias) parameters of each tracer, but not over the cosmological parameters. We keep them explicitly in each tracer's compressed data vector, together with their full cross-covariance with the bandpowers, so that the tracers can be combined with one shared set of cosmological parameters that is marginalized over only once, in the joint likelihood.
The resulting data vector and covariance for the present-day matter power spectrum can be directly confronted with any theoretical model that \textit{only} modifies the linear spectrum, allowing for beyond-CDM searches.

As a proof-of-principle application, we use our $P(k)$ reconstruction to constrain two types of dark matter candidates: (i) thermal-relic warm dark matter (WDM), and (ii) ultralight axions (ULAs) as a fraction of the dark matter. Both models leave a scale-dependent imprint in the small-scale matter power spectrum.
In the present reconstruction we assume the $\Lambda$CDM expansion history and the non-linear evolution of cold dark matter, while the linear spectrum at the redshift of each tracer is free to depart from its $\Lambda$CDM shape. Namely, we infer $P(k)$ by forward modeling each observable at one-loop order in EFT, with loop kernels and bias expansions that assume cold dark matter, and we define the bandpowers relative to a fiducial $\Lambda$CDM spectrum. Since every bandpower is a free parameter, the reconstruction does not assume a growth history at the redshift of each tracer: we use the $\Lambda$CDM growth factor only to express all bandpowers at $z=0$, and within the redshift range covered by CMB lensing and by the \Lya forest.
Significant deviations of the reconstructed linear spectrum from its $\Lambda$CDM shape would point to new physics 
in the dark sector (or to effects that our reconstruction does not capture). For models that only change the linear spectrum and leave the late-time evolution unchanged, comparing the altered linear spectra to the reconstructed bandpowers is a consistency test. Examples include early dark energy~\cite{Karwal:2016vyq,Poulin:2018cxd,Hill:2020osr,Ivanov:2020ril,McDonough:2023qcu} and  primordial features~\cite[see, e.g.,][]{Meerburg:2013dla,Beutler:2019ojk,Vasudevan:2019ewf,Chen:2026gxp}. Models that also change 
the non-linear evolution, for example through dark matter interactions, or the expansion history 
require forward modeling each observable, including its non-linear features, through the full framework. Both dark matter models we consider in this work are (to a good approximation) of the first kind on the scales we probe. Thermal-relic WDM becomes non-relativistic early, and its free-streaming scale is much smaller than the scale of the suppression, so that it evolves like CDM once the suppression is imprinted. For ULAs at the fractions allowed by the data, the main effect is likewise a suppression of the linear spectrum, most of which is accumulated before the redshifts of our tracers. Finally, our compressed likelihood is an expansion around the fiducial spectrum: for models that depart strongly from it on the scales probed by a given tracer, the full likelihood of that tracer should be used instead.
Looking ahead, the addition of very small-scale tracers with beyond-EFT modeling such as the UV luminosity function~\cite{2016PASA...33...37F, Munoz:2023cup, Munoz:2026diy}, Milky Way satellites~\cite{DES:2020fxi}, and stellar streams~\cite{Banik:2019smi} promises to extend the reconstruction further into the regime where the imprints of the dark sector are largest, and may lead to new discoveries on the composition of dark matter.

This paper is organized as follows. In Sec.~\ref{sec:data} we describe the complementary cosmological datasets used to cover large to small scales, and in Sec.~\ref{sec:theory} the theory modeling of each tracer. We present our reconstruction procedure in Sec.~\ref{sec:methods}. As an application of our reconstruction method, we introduce  models for two dark matter candidates (WDM and ULAs) in Sec.~\ref{sec:DM_models}, and present our results in Sec.~\ref{sec:res}. We conclude and discuss future directions in Sec.~\ref{sec:conclusion}.

\section{Data}\label{sec:data}
 We use the following complementary cosmological observables to reconstruct the present-day linear matter power spectrum from large to small scales.
\begin{itemize}
    \item \textbf{CMB primary anisotropies}: We use the \emph{Planck} 2018 and Atacama Cosmology Telescope (ACT) DR6 likelihood \texttt{P-ACT}~\cite{ACT_DR6_Louis2025}: \emph{Planck}~2018 (PR3) \texttt{plik\_lite} $TT$ at $\ell\leq1000$ and $TE$, $EE$ at $\ell\leq600$, the low-$\ell$ \texttt{Commander} $TT$ and \texttt{SRoll2} $EE$ likelihoods~\cite{Planck18, Pagano:2019tci}\footnote{The main conclusion of this work does not change when replacing the low-$\ell$ likelihoods with those from Ref.~\cite{Belsunce21}.}, and the ACT~DR6 CMB-only (foreground-marginalized) $TT$, $TE$, $EE$ bandpowers at $\ell\geq600$ (45 per spectrum, extending to $\ell\simeq6300$)~\cite{ACT_DR6_Louis2025,ACT_DR6_Calabrese2025}. One variant of our analysis uses it in compressed form as a Gaussian likelihood on the five \LCDM~parameters $\bm\theta_{\rm cosmo}=(\ln(10^{10}A_s),n_s,h,\omega_b,\omega_{\rm cdm})$ obtained from the public \texttt{P-ACT} chains, with the optical depth marginalized. Since the primary CMB does not directly trace the linear matter power spectrum, we use it only to set a tight prior on the cosmological parameters, as discussed in Sec.~\ref{sec:recon_cmb_primaries}.

    \item \textbf{CMB lensing}: We use the released lensing-convergence bandpowers, $\hat C_L^{\kappa\kappa}$, of  ACT DR6~\cite{Qu2023,Madhavacheril2023} (baseline range $40\leq L\leq 763$, 10 bands) and of \emph{Planck} PR4~\cite{Carron:2022eyg} ($8\leq L\leq 400$, 9 bands). We use their released binning matrices and the joint covariance (i.e., the ``lens-only'' variant of the ACT likelihood\footnote{Publicly available at \url{https://github.com/ACTCollaboration/act_dr6_lenslike}.}). The bandpowers are modeled with the one-loop EFT, as discussed in Sec.~\ref{sec:recon_cmb_lesning}, and enter as a Gaussian distribution parametrized by $\bm\theta_{\rm cosmo}$ and 11 log-spaced bandpowers on $0.005\leq k\leq 0.5\,\hMpcinv$.

    \item \textbf{Galaxy \& quasar clustering}: To cover intermediate scales, we use the six DESI DR1 galaxy and quasar clustering samples~\cite{DESI:2025fxa,DESICollaboration2024, Chudaykin:2025aux} which consist of the Bright Galaxy Survey (BGS; $0.1 \leq z \leq 0.4$), the Luminous Red Galaxies (LRG; $0.4 \leq z \leq 0.6$; $0.6 \leq z \leq 0.8$; $0.8 \leq z \leq 1.1$), the Emission Line Galaxies (ELG; $1.1 \leq z \leq 1.6$), and quasars (QSO; $0.8 \leq z \leq 2.1$). For each sample we use the quasi-optimal monopole, quadrupole, and hexadecapole measurements in 18 bins on $0.02\leq k\leq 0.20\,\hMpcinv$, alongside their Gaussian covariance and the ``theory matrix'' that maps a model spectrum to the measured bins~\cite{Chudaykin:2025aux}, obtained using the \textsc{PolyBin3D} code \citep{Philcox:2024rqr,polybin3d}. In this work, we use the full-shape information of the power spectrum and do not separately include the bispectrum or BAO data. Each sample is fitted with the one-loop EFT of redshift-space galaxy clustering, as discussed in Sec.~\ref{sec:methods_recon}. 

    \item \textbf{Lyman-$\alpha$ forest}: To access small scales, we use a \Lya forest sample of 25 high-resolution spectra, 14 from the Keck High Resolution Echelle Spectrometer (HIRES) and 11 from the Magellan Inamori Kyocera Echelle (MIKE) spectrograph on the Magellan Clay telescope~\cite{Viel:2013fqw, Irsic:2017yje, Irsic:2017ixq, Esposito:2022plo}, with spectral resolutions (FWHM) of $6.7$ (HIRES) and $13.6\,{\rm km\,s^{-1}}$ (MIKE) and median forest signal-to-noise ratios of 10 to 20 per pixel~\cite{Viel:2013fqw}. The one-dimensional flux power spectra are measured in redshift bins $z=4.2,\, 4.6,\, 5.0,\, 5.4$ (the last from HIRES alone) at seven line-of-sight wavenumbers each (28 points), $0.005\leq k_\parallel\leq 0.079\,{\rm s\,km^{-1}}$ ($0.65\leq k\leq 11.3\,\hMpcinv$ at the \emph{Planck}~2018 cosmology). The flux power is modeled at one loop in the EFT of the \Lya forest~\cite{Ivanov2024, Ivanov:2024jtl,deBelsunce:2024rvv,Ivanov:2025pbu}. 
    We combine all redshift bins into a single data vector, a Gaussian parametrized by $\bm\theta_{\rm cosmo}$ and 7 bandpowers, as discussed in Sec.~\ref{sec:methods_lya}.

\end{itemize}
Each tracer is modeled at its effective redshift $\zeff$ and the
reconstructed bandpowers are evolved to $z{=}0$ through the linear growth factor $D(z)$ which is evaluated at the fiducial cosmology of each tracer which is each tracer's own \LCDM~best fit. 
We use \texttt{CLASS-PT} as Boltzmann solver to compute the linear and non-linear matter power spectra~\cite{Chudaykin:2020aoj}.

\section{Theoretical Forward Model} \label{sec:theory}
In this section we present the perturbative forward model that maps the linear matter power spectrum to the observed summary statistic of each tracer.  
We first introduce the CMB primary anisotropies in Sec.~\ref{sec:recon_cmb_primaries}, 
then the general one-loop EFT structure in Sec.~\ref{sec:EFT_model} and discuss each used tracer subsequently: 
the CMB lensing convergence spectrum, $C_L^{\kappa\kappa}$, observed by \emph{Planck} PR4 and ACT DR6 in Sec.~\ref{sec:recon_cmb_lesning},
the DESI DR1 galaxy and quasar clustering multipoles, $P_\ell(k)$, in Sec.~\ref{sec:methods_recon}, and 
the high-resolution \Lya forest data observed with MIKE/HIRES in form of the one-dimensional power spectrum, $P_{\rm 1D}(k_\parallel)$, in Sec.~\ref{sec:methods_lya}.

\subsection{CMB Primary anisotropies} \label{sec:recon_cmb_primaries}

We do not use the 
bandpower reconstruction 
for the CMB primaries because they
are not directly sensitive
to the modified growth of
dark matter fluctuations~\cite{Voruz:2013vqa}.
As such, they probe
$P_{\rm mm}$ 
not 
through dark matter modes,
but through the 
cosmological parameters
shared between the CMB and dark
matter initial conditions and transfer functions,
such as $n_s,A_s,\omega_b$, etc.
Thus the reconstructed bandpower
of the matter power spectrum
from the CMB primaries 
is an indirect prediction with a strong model-dependence,
which is why we prefer not to
compress it to a set of bandpowers in this work.

\subsection{One-loop EFT power spectrum}\label{sec:EFT_model}
For the remaining tracers used in this work, our analysis is based on the effective field theory (EFT) of large-scale structure framework at one-loop order~\cite{McDonald:2009dh,Baumann:2010tm,Carrasco:2013mua,Desjacques:2016bnm, Desjacques:2018pfv, Ivanov:2022mrd}. This formalism describes large-scale dynamics by incorporating only the symmetries relevant to the tracer, dimensional analysis and the equivalence principle. For galaxies, this consists of the $SO(3)$ group, whereas for the \Lya forest, we use $SO(2)$ around the line-of-sight due to a relaxed set of symmetries \cite{Ivanov2024, Belsunce_Sullivan_skewspectrum, deBelsunce:2025bqc, Chudaykin:2025gsh, deBelsunce:2026tks, deBelsunce:2026lnd}.

The quantity of interest is the power spectrum which we model at one-loop order consisting of four components
\begin{equation} \label{eq:Pmodel}
    P^{\rm th}(k) = P^{\rm tree}(k) + P^{\rm 1-loop}(k) + P^{\rm ct}(k) + P^{\rm st}(k) \,,
\end{equation}
where $k$ is the wavenumber, $P^{\rm tree}(k)$ the Kaiser power spectrum with the linear bias parameter $b_1$ \citep{Kaiser:1987} (and for the \Lya forest an additional velocity bias, $b_\eta$, which is unity for galaxies~\cite{Desjacques:2018pfv}), $P^{\rm 1-loop}(k)$ the one-loop tracer power spectrum, $P^{\rm ct}(k)$ the counterterms marginalizing over higher-order loop corrections, and $P^{\rm st}(k)$ the stochastic contributions. The latter two terms can be physically understood as ``short-range non-locality'' terms that contribute to dynamics on scales larger than the non-locality scale through bias terms. The notion of naturalness in EFT predicts that these coefficients are of order unity (after scaling by the non-linear scale and the inverse galaxy density)~\cite{McDonald:2009dh}. Throughout, $P_{\rm lin}(k)$ denotes the linear matter power spectrum which serves as input to Eq.~\eqref{eq:Pmodel} and we perform an IR-resummation following~\cite{Ivanov:2018gjr, Chudaykin:2020aoj} 

\subsection{CMB lensing} \label{sec:recon_cmb_lesning}
The lensing-convergence spectrum is a window-weighted integral over the matter spectrum along the line of sight~\cite{Lewis:2006fu},
\be \label{eq:cmblens}
C_L^{\kappa\kappa}=\int_0^{\chi_\ast}\!\frac{d\chi}{\chi^2}\,\bigl[W^\kappa(\chi)\bigr]^2\,
P_{\rm mm}\!\Bigl(k=\tfrac{L+1/2}{\chi};\,z(\chi)\Bigr)\,,
\ee
with the lensing kernel
\be \label{eq:lenskernel}
W^\kappa(\chi)=\frac{3\Omega_{\rm m}H_0^2}{2c^2}\,\frac{\chi}{a(\chi)}\,\frac{\chi_\ast-\chi}{\chi_\ast}\,,
\ee
where $\chi$ is the comoving distance, $\chi_\ast = \chi(z_{\ast}{=}1100)$ its value at last scattering, $\Omega_{\rm m}$ the present-day total matter density, $H_0$ the Hubble constant, $c$ the speed of light, $a=1/(1{+}z)$ the scale factor, and we evaluate the matter power spectrum at wavenumber $k=(L+1/2)/\chi$ within the Limber approximation for lensing multipole $L$~\cite{Limber:1954zz, LoVerde:2008re}.

To model CMB lensing at one loop in EFT we compute the real-space matter power spectrum at one loop and treat the total matter (CDM, baryons and one massive neutrino of $0.06\,$eV) as the lensing source. The broad redshift support of $W^\kappa$ requires the time dependence of each term and a model of the real-space matter power spectrum down to small scales, for which we assume the functional form~\cite{Chen:2024vuf, Ivanov:2026dvl}
\begin{align}\label{eq:Pmm_1loop}
P_{\rm mm}^{\rm th,\, lens}(k,z) & = D^2(z)\,P_{\rm lin}(k) + D^4(z)\,P^{\text{1-loop}}_{\rm mm}(k) - \nonumber \\
&\qquad \frac{2\,c_{\rm s}\,D^{\,2+\alpha}(z)}{1+\beta_0 D^{-\gamma}(z)\,k^4}\;
k^2 P_{\rm lin}(k)\,,
\end{align}
where the linear and one-loop contributions scale as $D^2$ and $D^4$ respectively, and the counterterm follows the additional time dependence of the effective sound speed, $c_{\rm s}$. The denominator is a regularization that suppresses the counterterm above $k_\star(z)=[\beta_0 D^{-\gamma}(z)]^{-1/4}$, preventing the $k^2$ term from dominating in the UV-sensitive regime where Eq.~\eqref{eq:cmblens} retains 
some support but the one-loop
EFT expansion has broken down. 
The parameters $(c_{\rm s},\alpha,\beta_0,\gamma)$ in the above function are fixed by a fit to the dark matter \texttt{HMcode}~\cite{Mead:2015yca} predictions across a range of redshifts relevant to CMB lensing. While this is a phenomenological approach, it is sufficiently accurate for our purposes because 
after the above UV-regularization, the counterterm makes only a sub-dominant contribution to the CMB lensing power spectrum across the relevant scales~(see the discussion in \cite{Chen:2024vuf,Ivanov:2026dvl}). 
Eq.~\eqref{eq:Pmm_1loop} is evaluated and projected through Eq.~\eqref{eq:cmblens} to obtain the angular power spectrum at one loop. 

\subsection{Galaxy and quasar clustering}\label{sec:methods_recon}
 The DESI DR1 galaxy and quasar data samples are described at one loop using a number of EFT parameters. These include the set of bias coefficients
\be \label{eq:gal_bias}
\{b_1,b_2,b_{\G}\}\,,
\ee
with the linear, quadratic and tidal term being denoted collectively by $\bm b$. In addition to those, the model depends on eight EFT coefficients, encompassing four counterterms, one higher-order bias and three stochastic parameters:
\be \label{eq:gal_ct}
\{c_{0},c_{2},c_{4},b_4, b_{\Gamma_3},P_{\mathrm{shot}},a_0,a_2\}\,,
\ee
which we collectively denote by $\bm c$. As these eight parameters enter the model linearly, these are  analytically marginalized over~\cite[see, e.g.,~][]{Philcox:2020zyp,deBelsunce:2025qku}. 

We use Gaussian priors $\mathcal{N}(\mu,\sigma)$ with mean $\mu$ and
standard deviation $\sigma$. 
For our analysis we define $A\equiv[\sigma_8(z)/\sigma_{8,{\rm fid}}]^2$, where $\sigma_{8,{\rm fid}}$ is the value of $\sigma_8(z)$ of each sample in the fiducial cosmology of Ref.~\cite{Chudaykin:2025aux}, we use $b_1 \sim \mathcal{N}(\hat b_1, 3)$, centered on each sample's best-fit value $\hat b_1$; $\sigma_8^2(z)\,b_2 \sim \mathcal{N}(0, 5)$ and $\sigma_8^2(z)\,b_{\mathcal{G}_2} \sim \mathcal{N}(0, 5)$; $A\,b_{\Gamma_3} \sim \mathcal{N}\big(23(b_1-1)/42,\,1\big)$; $A\,c_0 \sim \mathcal{N}(0, 30)$, $A\,c_2 \sim \mathcal{N}(30, 30)$ and $A\,c_4 \sim \mathcal{N}(0, 30)$; $A\,b_4 \sim \mathcal{N}(400, 400)$; and $P_{\rm shot} \sim \mathcal{N}(0, 1/\bar n)$, $a_0 \sim \mathcal{N}(0, 1/\bar n)$ and $a_2 \sim \mathcal{N}(0, 1/\bar n)$, with $1/\bar n$ [$(h^{-1}{\rm Mpc})^3$] $=$ 5251, 4654, 4772, 8796, 9604, 45160, respectively, the inverse number density of each sample~\cite{Chudaykin:2025aux}. This parametrization reduces projection effects and samples more closely what the data are sensitive to~\cite[see, e.g.,][]{Tsedrik:2025hmj, Maus:2024dzi,Chudaykin:2025aux,Chudaykin:2025lww,Chudaykin:2024wlw,Ivanov:2026dvl}. For $b_1$, $b_2$ and $b_{\mathcal{G}_2}$ we linearize the model once, around each sample's best-fit point (obtained from running a minimizer on the DESI DR1 full-shape likelihood), where all nuisance parameters are first re-fitted, and subsequently integrated out assuming a Gaussian. The cosmological parameters $\bm\theta_{\rm cosmo}$ carry a flat prior.

\subsection{Lyman-$\alpha$ forest data}\label{sec:methods_lya}
For the  three-dimensional \Lya forest power spectrum we have a larger number of linear and quadratic bias parameters due to the relaxed set of symmetries compared to galaxies~\cite{Ivanov2024, Belsunce_Sullivan_skewspectrum}
\begin{equation} \label{eq:lya_bias}
    \{b_1, b_{\eta}, b_2, b_{\G}, b_{\eta 2}, b_{\delta \eta}, b_{(KK)_\parallel}, b_{\Pi_\parallel}^{[2]}\}\,.
\end{equation}
We additionally analytically marginalize over the  cubic bias parameters
\begin{align} \label{eq:lya_cubic}
\{b_{\Pi_\parallel}^{[3]}, b_{(K \Pi^{[2]})_\parallel}, b_{\delta \Pi_\parallel}^{[2]}, b_{\eta \Pi_\parallel}^{[2]},b_{\Gamma_3}\}\,,
\end{align}
as well as over the EFT nuisance and bias parameters that enter the model linearly, 
\begin{align} \label{eq:lya_ct}
\{ c_{0,2,4},a_{0,2},P_{\text{shot}}\} \,,
\end{align}
which amounts to a total of 19 parameters~\cite{Ivanov2024, deBelsunce:2024rvv, Chudaykin:2025gsh, Hadzhiyska:2025cvk, deBelsunce:2025bqc, Belsunce_Sullivan_skewspectrum, deBelsunce:2026tks}. 

The observable is the one-dimensional flux power spectrum, a line-of-sight integral of the three-dimensional flux power,
\be \label{eq:p1d}
   P_{\mathrm{1D}}(k_\parallel)=\frac{1}{2\pi}\int_{k_\parallel}^{\infty}\mathrm{d}k\,
        k\,P_{\mathrm{3D}}(k, k_{\parallel}) \,,
\ee
where $k_{\parallel}$ is the line-of-sight projection of the wavevector $\bm{k}$. The 3D flux power\footnote{Reconstructions of the 3D power spectrum from the 1D flux power have been investigated in Refs.~\cite{Croft:1997jf, Croft:1998pe,Tegmark2002, 2019MNRAS.489.2247C, Karacayli:2025dcw}.} is given by Eq.~\eqref{eq:Pmodel}~\cite{Ivanov2024, deBelsunce:2024rvv}, but this integral involves UV modes which we regularize by introducing counterterms, $\mathcal{C}_{0,2,4}$, i.e.,~\cite{Garny:2018byk,Ivanov2024}
\begin{align} \label{eq:p1d_eft}
P^{\mathrm{EFT}}_{1\mathrm{D}}(k_{\parallel})
&=
\frac{1}{2\pi}
\int_{k_{\parallel}}^{k_{\max}}
dk\, k\, P_{3\mathrm{D}}(k,k_{\parallel}) \\
& \qquad
+\mathcal{C}_0
+\mathcal{C}_2 (k_{\parallel}/k_{\rm NL})^{2}
+\mathcal{C}_4 (k_{\parallel}/k_{\rm NL})^{4}\,,\nonumber
\end{align}
with $k_{\max}=10\,\hMpcinv$ and $k_{\rm NL}=20 \hMpcinv$.
This $k_{\rm max}$ for the one-loop model was validated in~\cite{Ivanov:2025pbu}.

In the present work, we marginalize over the four 3D bias parameters $\{b_1,b_2,b_{\G},b_\eta\}$ and fix all remaining bias parameters through the simulation-calibrated relations $b_{\mathcal O}(b_1)$ of Refs.~\cite{Karacayli:2026wtw, deBelsunce:2024rvv,Ivanov:2024jtl}. 
The varied parameters capture the main principal components of the EFT model in the Fisher matrix approximation~\cite{Karacayli:2026wtw}.

For the reconstruction of the bandpowers we use the following priors for the EFT model. 
For the linear bias parameter we use $b_1 \sim \mathcal{N}(\bar b_1, 0.027)$, 
where $\bar b_1$ is the best-fit value
from the 3D power spectrum of ACCEL2:
$\bar b_1 = -0.418$, $-0.487$,
$-0.605$ and $-0.866$ at $z = 4.2$, 4.6, 5.0 and 5.4 \cite{Ivanov:2024jtl}.
The size of the prior
is motivated by the variance of the ACCEL2-based measurements at $z=4$
from~\cite{deBelsunce:2024rvv}.
For the velocity gradient bias we use $b_\eta \sim \mathcal{N}(\bar b_\eta, 0.060)$, and for the quadratic biases $b_2 \sim \mathcal{N}(\bar b_2, 0.850)$ and $b_{\mathcal{G}_2} \sim \mathcal{N}(\bar b_{\mathcal{G}_2}, 0.518)$, whose
means follow from linear relations in $b_1$ \cite{Ivanov:2024jtl}, evaluated at the
expansion point $b_{1,{\rm fid}} = -0.425$, $-0.494$, $-0.627$ and $-0.901$. 
The variances, again, follow
from the uncertainty of the ACCEL2 measurements.\footnote{Our aproach here is more conservative than~\cite{Ivanov:2025pbu} because we marginalize over three extra nuisance parameters per redshift bin.} 
The free parameters of the \Lya model are the three counterterms $\mathcal{C}_{0,2,4}$ of Eq.~\eqref{eq:p1d_eft}, at the effective redshifts of the \Lya forest data, the four leading \Lya bias parameters $\{b_1,b_2,b_{\G},b_\eta\}$, and the five cosmological parameters $\bm\theta_{\mathrm{cosmo}}$. 
To be more conservative we allow for departures from the ACCEL2-calibrated counterterms which are marginalized with Gaussian priors centered at zero with a width of $\sigma_{\mathcal{C}}= 0.05 \hinvMpc$, 
motivated by the 
EFT naturalness arguments~\cite{Ivanov:2024jtl}. Beyond regularizing the UV modes of Eq.~\eqref{eq:p1d}, the counterterms $\mathcal{C}_{0,2,4}$ absorb the leading effect of the unknown thermal state of the intergalactic medium. 

In each redshift bin, the four bias parameters are marginalized with the above Gaussian priors and the three counterterms either marginalized with a zero-centered Gaussian prior of width given above (conservative option) or fixed to the bias relation obtained from the ACCEL2 hydrodynamic simulation (simulation-informed option;~\cite{Ivanov:2024jtl,deBelsunce:2024rvv}). 

\section{Matter power reconstruction} \label{sec:methods}
 The question of how to combine different observations of our Universe into a single quantity -- the linear matter power spectrum -- has been addressed in Ref.~\cite{Tegmark2002} using the Fisher formalism. Here, we follow their approach, to which the reader is referred for a fuller presentation. (For more recent approaches, see, e.g., Refs.~\cite{2019MNRAS.489.2247C, DES:2022qpf, Preston2024}.) Our key improvement is that we model the power spectrum of each tracer using the one-loop EFT model of Sec.~\ref{sec:theory}, which allows us to access information from mildly non-linear scales. 
 Crucially, we analytically marginalize only over the EFT nuisance and bias parameters and keep the cosmology dependence of each tracer explicitly in the data vector and the covariance matrix, accounting for the different reference cosmologies of the tracers. Marginalizing over cosmology separately for each tracer would count the uncertainty in the shared cosmological parameters once per tracer and lose the information that the primary CMB provides as anchor. Keeping $\bm\theta_{\rm cosmo}$ in each data vector, together with its cross-covariance with the bandpowers, lets all tracers share one set of cosmological parameters that is constrained by the CMB and marginalized over only once, in the joint likelihood of Sec.~\ref{sec:jointlike}.

At linear order, every probe considered here can be written as a window-weighted integral over the linear matter power spectrum,
\be \label{eq:window}
\langle d_i\rangle
=\int W_i(k)\,P_{\rm mm}(k)\,d\ln k\,,
\ee
where $d_i$ is a measured data point and $W_i(k)$ the corresponding window: the multipole kernels for galaxies and quasars, the line-of-sight integral for the \Lya forest, and the Limber projection for CMB lensing. At one-loop, the observables are no longer linear in  $P_{\rm mm}$ and the expression from Eq.~\eqref{eq:window} only holds for small deviations from a fiducial one where the window captures the response of the one-loop model. 
Discretizing $P_{\rm mm}$ onto a $k$-grid which is denoted by $x$ yields the linear model for the data vector $y=Wx+n$ where $y$ corresponds to the stacked  data points $d_i$, $W$ the discretized windows, and noise covariance $N$, whose regularized generalized-least-squares solution is
\begin{subequations}\label{eq:tz02}
\begin{align}
\hat x &= \Sigma\,W^{\top} N^{-1} y\,,\\
\Sigma &= \bigl(W^{\top} N^{-1} W + \sigma^{-2}\mathbf{1}\bigr)^{-1}\,,
\end{align}
\end{subequations}
where the $\sigma^{-2}\mathbf{1}$ term is a prior of width $\sigma$ that regularizes the modes the data cannot constrain.\footnote{This approach is similar to a quadratic maximum likelihood estimator \cite{Tegmark:1997rp,Tegmark:1997yq,Seljak:1997wx,Bond:1998zw,Bond:1998qg}.} In the following we introduce how to compress the likelihoods of each tracer into a set of bandpowers that trace the linear matter power spectrum.

\subsection{Bandpower parametrization}
\label{sec:bandpower}
We divide the range of wavenumbers probed by each tracer into $N_k$ bins $[k_j^{\rm lo},k_j^{\rm hi}]$ ($j=1,\dots,N_k$) and parametrize the linear matter power spectrum\footnote{The galaxy and quasar models use the linear spectrum of cold dark matter and baryons, $P_{\rm cb}$ while the CMB lensing and \Lya forest models use the total matter spectrum, $P_{\rm mm}$.}, $P(k,z{=}0)$, at present-day redshift as
\be \label{eq:bandpower_def}
P_{\mathrm{mm}}(k,z{=}0) = \bigl[1+\sum_{j=1}^{N_k}\hat p_j K_j(k)\bigr]\, P^{\mathrm{fid}}_{\mathrm{mm}}(k,z{=}0)\,,
\ee
which uses a top-hat $K_j(k)$ in log-space which is normalized such that $\sum_j K_j(k)=1$. 
The fractional deviations (i.e., the bandpowers) $\hat{\bm p}=\{\hat p_i\}_{i=1}^{N_k}$ from the fiducial linear spectrum, $P^{\mathrm{fid}}_{\mathrm{mm}}$, are the parameters of interest and $\hat{\bm p}=\mathbf 0$ recovers the fiducial cosmology. Each tracer carries its own fiducial power spectrum, taken from the best-fit values of the corresponding individual \LCDM minimizer runs and its own set of bandpowers. The reconstruction described below is therefore performed separately for each tracer 
and the results are combined at the likelihood level in Sec.~\ref{sec:jointlike}.

Each tracer is observed at its effective redshift $\zeff$ and evolved from $z=0$ using the fiducial linear growth factor $D(z)$ of $\Lambda$CDM,
\be \label{eq:phat_zeff}
P_{\mathrm{mm}}(k,\zeff) = \bigl[1+\sum_{j=1}^{N_k}\hat p_jK_j(k)\bigr]\,D^2(\zeff)\,P^{\mathrm{fid}}_{\mathrm{mm}}(k,z{=}0)\,,
\ee
where we have assumed that $\hat p_j$ is independent of redshift across the range spanned by the analyzed tracers. 

Note that in our procedure
each bandpower of a given wavenumber
at $z_{\rm eff}$ is a free parameter,
so that our reconstruction at this redshift does not make an assumption
that this amplitude has evolved 
with a particular growth factor $D(z)$.
For the one-loop prediction we work
in the EdS approximation, in which 
the one-loop theory model at $z_{\rm eff}$
depends only on the amplitude of the linear power spectrum at this redshift.
We use $D(z)$ only to extrapolate the 
matter power spectrum to $z=0$. This extrapolation is justified within 
the EdS approximation for massive neutrinos, light relics and the
ultralight axions, because most of their
growth suppression is accumulated 
before $z_{\rm eff}$, and the $\Lambda$CDM extrapolation to $z=0$
therefore generates only a negligible
error.
In addition, we assume that the logarithmic growth rate $f$ follows $\Lambda$CDM, which is a standard
and quite accurate assumption
even beyond $\Lambda$CDM, see e.g.~\cite{Chudaykin:2019ock}
for the discussion in the context of massive neutrinos.

For galaxy and quasar clustering we model the power specgtrum  multipoles as
\be     \label{eq:Pell_th}
P_\ell^{\mathrm{th}}(k_i) = \mathcal{F}_\ell\!\bigl[P_{\mathrm{mm}}(k \,,\zeff);\,\bm b, \bm c\bigr](k_i)\,,
\ee
where $\mathcal{F}_\ell$ encodes the one-loop EFT galaxy power spectrum of Sec.~\ref{sec:theory}, and $\bm b$ is defined in Eq.~\eqref{eq:gal_bias} and $\bm c$ in Eq.~\eqref{eq:gal_ct}. 
In practice, we stack for galaxies the data and model vectors for each multipole $\ell=0,2,4$ as 
\begin{equation}
\mathbf d=(P_0,P_2,P_4)    \,,
\end{equation}
on the $N_k=18$ bins of the data, so that $N_d=3N_k=54$.

\subsection{Linear-response matrix}
\label{sec:response}

In our procedure, the fractional bandpowers in different
$k$ bins are effectively treated as free parameters, which are then extracted in the linear Fisher approximation around the best-fit. To make our analysis
more robust, we include also the cosmology dependence of the power spectrum bins (and the growth factors),
working in the same Fisher approximation.

 Given the parameter set $\bm\theta=(\hat{\bm p},\bm b,\bm c,\bm\theta_{\mathrm{cosmo}})$ for bandpowers $\hat{\bm p}$, biases $\bm b$, counterterms $\bm c$ and cosmological parameters $\bm\theta_{\mathrm{cosmo}}\equiv(\ln(10^{10}A_s),n_s,h,\omega_b, \omega_{\mathrm{cdm}})$ (with fiducial values $\mathbf{0}$, $\mathbf{b}_{\rm fid}$, $\mathbf{c}_{\rm fid}$ and $\bm\theta_{\mathrm{cosmo}}^{\rm fid}$ respectively), we linearize Eq.~\eqref{eq:Pell_th} around $\bm\theta^{\rm fid}$. This defines the response matrix
\be \label{eq:Edef}
E_{aA}\equiv\frac{\partial d^{\mathrm{th}}_a}{\partial\theta_A}\,,
\ee
of shape $N_d\times N_\theta$, where, for galaxies, $a$ indexes the data vector with multipole $\ell$ and $A$ runs over the four parameter blocks in turn, of lengths $N_k$, $N_b=3$, $N_c=7$ and $5$, so that $N_\theta=N_k+15$, for the DESI galaxy data.

The bandpower columns are constructed as follows. 
For each bandpower $j$ we multiply the fiducial linear spectrum at $1\pm \epsilon K_j(k)$, with $\epsilon=0.05$, and compute for each value the full one-loop power spectrum multipoles for the galaxy or quasar power spectrum~\cite{Chudaykin:2025aux}, denoted by $P_\ell^{th, \pm j}$ at fixed values of $\bm b,\, \bm c$ and $\bm{\theta}_{\rm cosmo}$,
\be \label{eq:Ebandpower_fd}
\bigl(E_{\mathrm{bandpower}}\bigr)_{(\ell,i),\,j} = \frac{P_\ell^{\mathrm{th},+j}(k_i)-P_\ell^{\mathrm{th},-j}(k_i)}{2\epsilon}\,.
\ee
Previous matter power reconstructions modeled the galaxy power spectrum using a linear biasing model~\cite{Kaiser:1987}. Each multipole bin then responds only to the bandpower at the same wavenumber multiplied by the fiducial spectrum resulting in diagonal bandpower columns. At one-loop order this no longer holds as this term  is (partly) quadratic in the linear spectrum and couples all wavenumbers resulting in dense columns of Eq.~\eqref{eq:Ebandpower_fd}. The six galaxy and quasar samples enter the joint likelihood of Sec.~\ref{sec:jointlike} as separate data vectors.

For CMB lensing we compute the response of the lensing power spectrum to each wavenumber, resulting in  $N_k=11$  angular bandpowers  spanning $k\simeq0.005 - 0.5\,\hMpcinv$, using a single-source-plane convergence kernel paired with the window functions which are provided by the \emph{Planck} and ACT collaborations. We use Eq.~\eqref{eq:Ebandpower_fd} and recompute the full one-loop power spectrum for each value in the parameter space. 

For the \Lya forest we parametrize $P_{\mathrm{mm}}(k,z{=}0)$ on $N_k=7$ bandpowers spanning $k=0.2$--$10\,\hMpcinv$ exactly as in Eq.~\eqref{eq:bandpower_def}. Similarly to the case for galaxies each bandpower column is a top-hat fractional perturbation of the linear $P_{\rm mm}(k)$ over its $k$-bin, propagated through the full one-loop $P_{\mathrm{1D}}$ forward model of Eq.~\eqref{eq:p1d_eft}. The four redshifts are combined by inverse-covariance weighting.

The bias columns are the analytic derivatives $\partial\mathbf d^{\mathrm{th}}/\partial\bm b$. The counterterm and stochastic parameters enter the model linearly, so their columns yield directly the templates. The five cosmology columns are symmetric finite differences of the full multipoles,
\be \label{eq:Ecosmo}
E_{\theta}\simeq\frac{\mathbf{d}^{\rm th}(\theta+\Delta\theta) -\mathbf{d}^{\rm th}(\theta-\Delta\theta)}{2\Delta\theta}\,,
\ee
with step size $\Delta\theta$ chosen to be $1\%$ of the fiducial parameter value and all remaining parameters held at the linearization point.\footnote{We have verified that decreasing the step size by a factor of two does not change the conclusions of this paper.} At $\theta\pm \Delta \theta$ we recompute the linear spectrum, growth factor, growth rate, the Alcock--Paczy\'nski distortion, the lensing kernel and the conversion from the \Lya forest velocity units to comoving wavenumbers. The obtained bandpowers $\bm \hat{p}$ measure the deviation from the linear matter power spectrum from the $\Lambda$CDM spectrum at the same $\bm \theta_{\rm cosmo}$. 

\subsection{Two-step Fisher solve}
\label{sec:fisher}
In the following we introduce the Fisher approach that is split into two steps. First, we solve a least-squares fit for the EFT counterterms around $\hat{\bm p}=\mathbf 0$, setting $\bm b=\bm b_{\mathrm{fid}}$ while fixing cosmology. 
Writing $\mathbf E_{\bm c}\equiv\partial\mathbf d^{\rm th}/\partial\bm c$ for the counterterm block of $\mathbf E$, $\Delta\mathbf d^{(1)}=\mathbf d^{\mathrm{th}}(\bm c=\mathbf 0)-\mathbf d$ for the residuals about $\bm c=\mathbf 0$, and $\mathcal P_{\bm c}$ and $\bm c_{\rm prior}$ for the precision and the center of the counterterm priors  of Secs.~\ref{sec:methods_recon} and~\ref{sec:methods_lya}, the maximum-posterior counterterm values at $\hat{\bm p}=\mathbf 0$ follow from the normal equations
\begin{align} \label{eq:stepa}
F^{(1)}&=\mathbf E_{\mathrm{\bm c}}^{\top}\mathbf{C}^{-1}\,\mathbf E_{\mathrm{\bm c}} + \mathcal{P}_{\bm c}\,, \\
\mathbf g^{(1)}&=-\mathbf E_{\mathrm{\bm c}}^{\top}\mathbf{C}^{-1}\,\Delta\mathbf d^{(1)} + \mathcal{P}_{\bm c}\,\bm c_{\rm prior}\,, \\
\bm c_\star&=\bigl(F^{(1)}\bigr)^{-1}\mathbf g^{(1)}\,, \label{eq:cstar}
\end{align}
where the superscript $(1)$ denotes the first step, $\mathbf{C}^{-1}$ is the inverse covariance of each tracer, and $\bm c_\star$ is the expansion point of the second step. Note that since Eq.~\eqref{eq:stepa} includes the priors, $\bm c_\star$ is the maximum-posterior rather than the maximum-likelihood value. To avoid a poorly conditioned $F^{(1)}$ we use $\mathcal P_{\bm c}$ for regularization. For the galaxy and quasar samples the prior centers are  zero except for $c_2$, $b_4$ and $b_{\Gamma_3}$ (Sec.~\ref{sec:methods_recon};~\cite{Chudaykin:2025aux}). For these samples $\bm b_{\rm fid}$ and $\bm c_\star$ are obtained jointly by fitting the biases at $\hat{\bm p}=\mathbf 0$, with the counterterms at each trial value of $\bm b$ given by Eq.~\eqref{eq:cstar}. For the \Lya forest, the counterterms of Eq.~\eqref{eq:p1d_eft} are corrections to the simulation-calibrated model of Sec.~\ref{sec:methods_lya}, so their priors are centered at zero. 

Second, we jointly solve over all four parameter blocks around $(\hat{\bm p}=\mathbf 0,\,\delta\bm\theta_{\rm cosmo}=\mathbf 0,\,\bm b=\bm b_{\rm fid},\,\bm c=\bm c_\star)$, including the priors. We need the first step because the model is not linear in all parameters since the  biases enter quadratically. Additionally, the counterterms multiply the linear spectrum resulting in the bandpower columns of $\mathbf E$ to depend on $\bm c$ and the linear solution neglects terms of order $(\bm c-\bm c_\star)\,\hat{\bm p}$.\footnote{Note that if the model were linear in all parameters, similar to Ref.~\cite{Tegmark2002}, a single solve from any expansion point would be exact.}
The residuals are given by  $\Delta\mathbf d^{(2)}\equiv \mathbf d^{\mathrm{th}}(\bm c_\star)-\mathbf d$, with
\begin{align}\label{eq:Fisher}
F&=\tilde F+\mathcal P\,, \\ 
\quad \tilde F & \equiv\mathbf E^{\top}\mathbf{C}^{-1}\,\mathbf E\,, \label{eq:Ftilde}\\ 
\qquad \mathbf g & =-\mathbf E^{\top}\mathbf{C}^{-1}\,\Delta\mathbf d^{(2)} -\mathcal P\bigl(\bm\theta_\star-\bm\theta_{\rm prior}\bigr)\,,
\end{align} 
where $\bm\theta_\star$ is the expansion point, 
including $\bm b_{\rm fid}$ and $\bm c_\star$, and $\bm\theta_{\rm prior}$ which denotes the prior center. The second term in $\mathbf g$ is required to account for a mismatch between  the expansion point and the prior center. For the DESI data the biases are at $\bm b_{\rm fid}$ and the first step moves the counterterms to $\bm c_\star\neq\bm c_{\rm prior}$, and for the \Lya forest $b_1$ is at its maximum-posterior value. This avoids that the priors are automatically re-centered on the best-fit values. All other priors are centered on the expansion point, so this term vanishes for CMB lensing.
We can now read off the reconstructed bandpowers and their covariances from the joint solution,
\begin{align}\label{eq:phat}
\widehat{\delta\bm\theta}& =F^{-1}\mathbf g\,, \quad
\hat{\bm p}=\bigl(\widehat{\delta\bm\theta}\bigr)_{1\dots N_k}\,, \\
\mathrm{Cov}(\hat{\bm p})&=\bigl(F^{-1}\bigr)_{1\dots N_k,\,1\dots N_k}. \label{eq:cov_phat}
\end{align}
The central value $\hat{\bm p}$ is the bandpower block of the full solution $F^{-1}\mathbf g$.

Splitting the parameters into the bandpowers $\hat{\bm p}$ (subscript $p$) and all remaining parameters, $(\bm b,\bm c,\bm\theta_{\rm cosmo})$ (subscript $\nu$), Eq.~\eqref{eq:cov_phat} is the inverse of the Schur complement
\be \label{eq:schur}
\mathrm{Cov}(\hat{\bm p})= \bigl[\tilde F_{pp}+\mathcal{P}_{pp}- \tilde F_{p\nu}\,(\tilde F_{\nu\nu} + \mathcal{P}_{\nu\nu})^{-1}\,\tilde F_{\nu p}\bigr]^{-1}\,,
\ee
where $\tilde F$, given in Eq.~\eqref{eq:Ftilde}, is the prior-free Fisher matrix of Eq.~\eqref{eq:Fisher} and the prior blocks appear explicitly because $\mathcal P$ is block diagonal, leaving $\tilde F_{p\nu}=F_{p\nu}$. 

For the likelihood of Sec.~\ref{sec:jointlike} we marginalize only over $(\bm b,\bm c)$ and keep $\bm\theta_{\rm cosmo}$. Thus, we only  extract the $(\bm\theta_{\rm cosmo},\hat{\bm p})$ sub-block of $F^{-1}$ together with its full cross-covariance. The corresponding bandpower block is Eq.~\eqref{eq:cov_phat}, which is also marginalized over the cosmology of each tracer.
Assuming that $\hat{\bm p}$ 
is the same at $\zeff$ and at present times, see Sec.~\ref{sec:bandpower}, the reconstructed $P_{\rm mm}(k,z=0)$ and its covariance follow directly,
\begin{align} \label{eq:z0}
P_{\mathrm{mm}}(k_i,z{=}0)&= \bigl\langle P^{\mathrm{fid}}_{\mathrm{mm}}\bigr\rangle_i\,\bigl[1+\hat p_i\bigr]\,, \\
\bigl(\mathrm{Cov}\bigr)_{ij}
    &= \bigl\langle P^{\mathrm{fid}}_{\mathrm{mm}}\bigr\rangle_i\,\bigl\langle P^{\mathrm{fid}}_{\mathrm{mm}}\bigr\rangle_j\,\bigl(\mathrm{Cov}(\hat{\bm p})\bigr)_{ij}\,,\label{eq:covz0}
\end{align}
where $\langle P^{\mathrm{fid}}_{\mathrm{mm}}\rangle_i$ is the fiducial spectrum at $z{=}0$ averaged over the kernel $K_i$ and $k_i$ the center of the bin. This yields the linear spectrum and the loops enter through the forward model of Eq.~\eqref{eq:Pell_th}, with which $\hat{\bm p}$ is fitted. 

For a linear model a single iteration would be sufficient and exact. In the present work, we use the one-loop power spectrum requiring an iterative approach. Hence, the joint solution only approximates the maximum of the posterior. The most general solution, would be to iterate and evaluate $\bm E$ and $\Delta \bm d^{(2)}$ until $\hat{\delta \bm \theta}$ converges. In the present work we have found that, since the maximum of the $\Lambda$CDM posterior is very close to the expansion point, a second iteration does not affect the conclusions of this paper. 

\subsection{Gaussian Likelihood}
\label{sec:jointlike}

 For each tracer $X$ we form a Gaussian data vector and stack cosmological parameters and reconstructed bandpowers, $\mathbf d^X=(\bm{\theta}_{\rm cosmo}, \hat{\bm p}^{\,X})$, with the corresponding covariance 
\be \label{eq:cov}
\mathbf C^X=\Bigl[\bigl(\mathbf E^{\mathsf T}\mathbf{C}^{-1}\mathbf E +\mathcal P\bigr)^{-1}\Bigr]_{(\bm\theta_{\rm cosmo},\hat{\bm p})}\,, 
\ee 
which is the sub-block of the inverse joint Fisher of Eq.~\eqref{eq:cov_phat}. The cross-blocks in the covariance encode how the recovered bandpowers respond to a change in cosmology. We build this data vector for each of the six DESI samples, the MIKE/HIRES \Lya forest, and CMB lensing data.

The resulting joint likelihood is 
\begin{equation}
\begin{aligned}
-2\ln&\mathcal{L}(\bm{\theta}_{\mathrm{cosmo}},\bm{\pi})\\
=& \sum_X
\bigl[\mathbf d^X-\bm\mu^X\bigr]^{\mathsf T}
(\mathbf C^X)^{-1}
\bigl[\mathbf d^X-\bm\mu^X\bigr] \\
&+
\bigl[\bm\theta_{\mathrm{cosmo}}-\bm\theta_{\mathrm{CMB}}\bigr]^{\mathsf T}
\mathbf C_{\mathrm{CMB}}^{-1}
\bigl[\bm\theta_{\mathrm{cosmo}}-\bm\theta_{\mathrm{CMB}}\bigr]\,,
\end{aligned}
\label{eq:jointlike}
\end{equation}
where $\bm\pi$ denotes the investigated parameter of an, e.g., beyond-CDM model and for each tracer we use a mean data vector 
\begin{equation}
\bm{\mu}^X(\bm{\theta}_{\mathrm{cosmo}},\bm{\pi})
=\begin{pmatrix}
\bm{\theta}_{\mathrm{cosmo}} \\[2pt]
\bigl\langle T^2(k;\bm{\pi})\bigr\rangle_j-1
\end{pmatrix}\,,
\label{eq:jointmodel}
\end{equation}
where the transfer function $T^2(k;\bm\pi)$ is the ratio of the linear matter power spectrum of the model to the \LCDM one, and $\langle T^2\rangle_j=\int d\ln k\,K_j(k)\,T^2(k;\bm\pi)\big/\!\int d\ln k\,K_j(k)$ is its average over the kernel of bandpower $j$. We stack the comparison between the cosmological parameters (top block) and the predicted with the reconstructed bandpowers (bottom block). 
For WDM we use a Gaussian compressed likelihood in $\bm\theta_{\rm cosmo}$, computed from the public \texttt{P-ACT} chains with the optical depth marginalized (Sec.~\ref{sec:data}). For ULAs, which the compressed likelihood cannot capture at the lightest masses, we instead use the full CMB primary and lensing likelihoods (Sec.~\ref{sec:res_ula}).


\section{Dark Matter Models} \label{sec:DM_models}
 In this section we present two dark matter candidates: warm dark matter in Sec.~\ref{sec:wdm} and ultralight axions as a subcomponent of dark matter in Sec.~\ref{sec:ula}. Both leave a scale-dependent imprint on the CDM power spectrum specific to each model, which we briefly summarize in the following.

\subsection{Warm dark matter} \label{sec:wdm}

Thermal-relic warm dark matter (WDM) consists of particles of mass $\mathcal{O}(\mathrm{keV})$ that were in thermal equilibrium with the primordial plasma and decouple while still relativistic, $T_{\rm dec}\gg m_{\rm WDM}$, retaining a relativistic momentum distribution that subsequently redshifts as $p\propto a^{-1}$.  Similar to massive neutrinos, warm dark matter has a (potentially large) free-streaming length that erases primordial density perturbations below a characteristic scale. This leaves a smooth small-scale suppression in the linear matter power spectrum relative to CDM \citep{BondSzalay1983, Bode2001} which is determined by the  particle mass, $m_\mathrm{WDM}$. 

We model this effect using a set of transfer functions~\cite{Viel05}
\begin{equation}\label{eq:tf_def}
  T^{2}_\mathrm{WDM}(k) \equiv
  \frac{P_\mathrm{WDM}(k)}{P_\mathrm{CDM}(k)}\,,
\end{equation}
which are based on the functional form~\cite{VogelAbazajian2023, Nadler2025_COZMIC}
\begin{equation} \label{eq:tf_wdm}
  T^{2}_\mathrm{WDM}(k, m_\mathrm{WDM}) =
  \left[\,1 + \left(\alpha\, k\right)^{2\nu}\,\right]^{-10/\nu}\,,
\end{equation}
for $\nu = 1.049$ and 
\begin{equation}\label{eq:alpha}
  \alpha(m_\mathrm{WDM}) = a
  \left(\frac{m_\mathrm{WDM}}{1~\mathrm{keV}}\right)^{\!b}
  \left(\frac{\omega_\mathrm{WDM}}{0.12}\right)^{\!\eta}
  \left(\frac{h}{0.6736}\right)^{\!\theta} h^{-1}~\mathrm{Mpc}.
\end{equation}
The  physical WDM density is given by $\omega_\mathrm{WDM} \equiv \Omega_\mathrm{WDM} h^{2}$ and we use $(a, b, \theta, \eta) = (0.0437, -1.188, 2.012, 0.2463)$ for a
spin-$1/2$ thermal relic.\footnote{Note that this functional form from Ref.~\cite{Nadler2025_COZMIC} yields a colder transfer function at the $\approx 10\%$ level for $m_\mathrm{WDM} \gtrsim
3~\mathrm{keV}$ \citep[see also][]{Decant2022} compared to the original form of Ref.~\cite{Viel05}. We assume that WDM comprises the full dark matter content, $\Omega_\mathrm{WDM} = \Omega_\mathrm{cdm}$, so that $P_\mathrm{WDM}(k)$ differs from $P_\mathrm{CDM}(k)$ only through Eq.~\eqref{eq:tf_wdm} and otherwise evolves identically to CDM.}

\begin{figure}
    \centering
    \vspace{-0.1in}
    \includegraphics[width=1\linewidth]{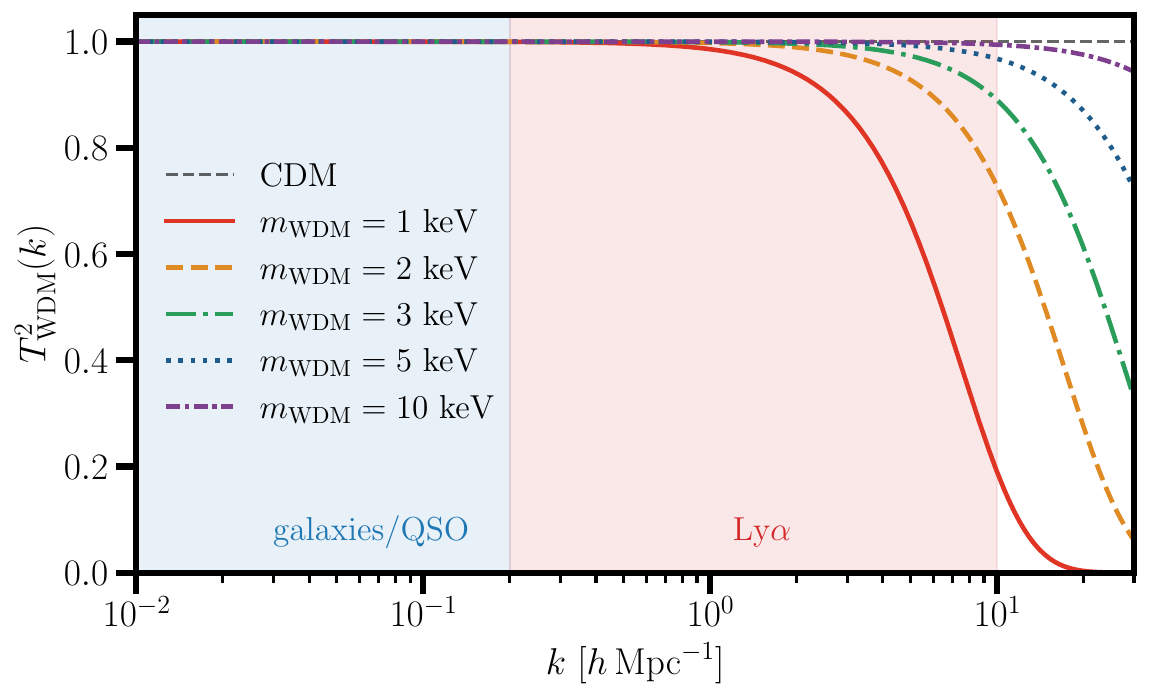}
    \caption{\textbf{Suppression from Warm Dark Matter:} Effect of the suppression induced by WDM with different mass scales illustrated on the transfer functions $T^2_{\rm WDM}=P_{\rm WDM}(k)/P_{\rm CDM}(k)$ which are the ratios of the linear matter power spectra of WDM models (colored lines) to CDM (gray dashed line). To guide the eye we show the scales probed by DESI DR1 galaxy and quasar clustering data in blue and the MIKE/HIRES \Lya forest data in red. We use the functional form for the transfer function from Eq.~\eqref{eq:tf_wdm} with the parameters from Ref.~\cite{Nadler2025_COZMIC} and show five masses between 1 and 10 keV.}
    \label{fig:wdm_transfer_func}
\end{figure}

The cutoff is set by $T^{2}_\mathrm{WDM}(k_{\ast}) \equiv 1/4$, and with an associated mass $M_{\ast} \equiv M(k_{\ast})$, where the linear-theory mass and wavenumber relation is given by \citep{Nadler:2019zrb}
\begin{align}\label{eq:mk}
  M(k) &= \frac{4\pi}{3}\,\bar{\rho}_\mathrm{m}\!\left(\frac{\pi}{k}\right)^{\!3} \nonumber \\ 
 &= 5.1\times10^{9}~M_\odot\left(\frac{k}{10~\mathrm{Mpc}^{-1}}\right)^{\!-3}\,.
\end{align}
From Eqs.~\eqref{eq:tf_wdm}-\eqref{eq:mk} we get $M_{\ast}(m_\mathrm{WDM}) = 4.3\times10^{8}~M_\odot\,
(m_\mathrm{WDM}/3~\mathrm{keV})^{-3.564}$ which sets the free-streaming scale at $\lambda_\mathrm{fs} = 2\pi/k_\mathrm{fs}$, with $k_\mathrm{fs} = 13.93\, k_\mathrm{hm}$ \citep{Schneider2012}, is much smaller than $\lambda_\mathrm{hm}$ over the mass range of interest, so the direct dynamical effects of WDM free
streaming (e.g.\ thermal velocities) are negligible and $T^{2}_\mathrm{WDM}(k)$ alone captures the impact of WDM on $P_{\rm mm}(k)$ \citep{Nadler2025_COZMIC}. In Fig.~\ref{fig:wdm_transfer_func} we illustrate the suppression for five different WDM masses in the 1--10 keV range.

\subsection{Ultralight axions} \label{sec:ula}
\begin{figure}
    \centering
    \vspace{-0.1in}
    \includegraphics[width=1\linewidth]{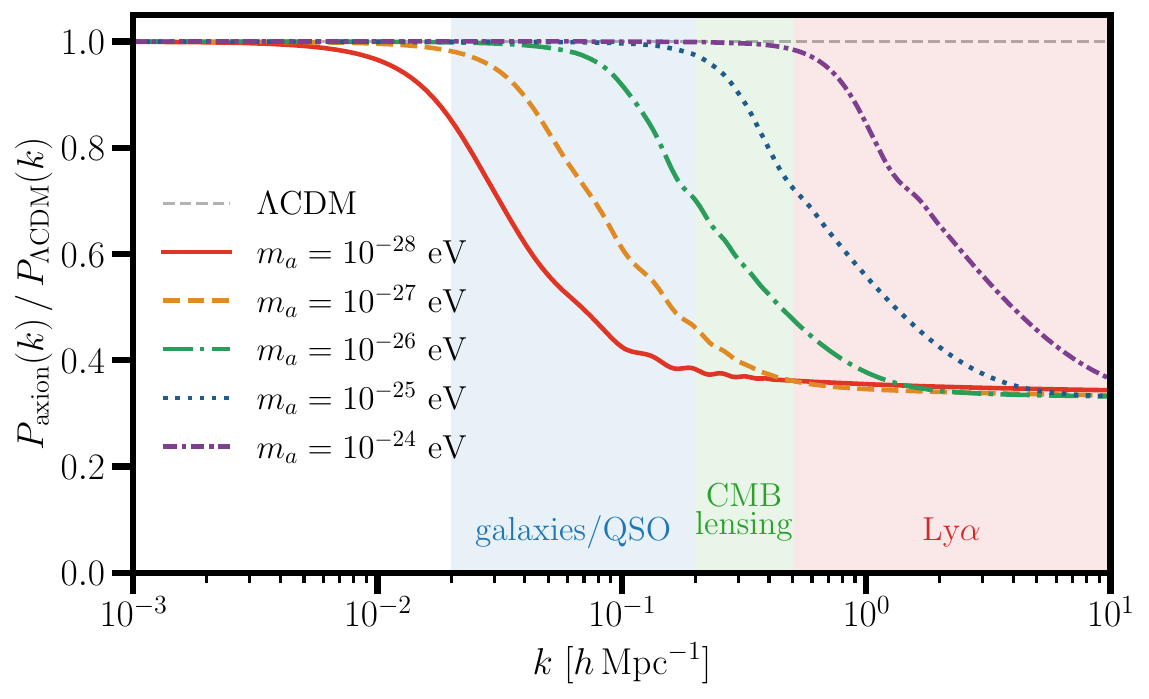}
    \caption{\textbf{Suppression from ultralight axions:} Illustration of the effect of the suppression induced by ULAs with respect to \LCDM at $z{=}0$. We compare five different axion masses ($m_a$) with an exaggerated axion fraction of $f_{\rm ax}=10\%$ (colored lines) to the CDM one (gray dashed line). To guide the eye we show approximately the scales which are best probed by the different data sets: DESI DR1 galaxy and quasar clustering data in blue, CMB lensing in green, and the MIKE/HIRES \Lya forest data in red.}
    \label{fig:ula_transfer_func}
\end{figure}

A second proposed candidate as dark matter (or a subcomponent thereof) is the axion. Axions were initially proposed to solve the strong $CP$ problem~\cite{Peccei:1977hh, Weinberg:1977ma, Wilczek:1977pj} and have since been shown to arise generically in string theory, with a spectrum of different masses~\cite{Svrcek:2006yi,Arvanitaki:2009fg}. Depending on the mass range these can either be DM candidates or act as a dark energy component in the Universe~\cite{Hlozek:2014lca}. Over the past decade, axions have been proposed to resolve the observed deficit in small-scale clustering \cite{Bullock:2017xww, Weinberg:2013aya, Hui:2016ltb}. In the present work, we will focus on the signature of ultralight axions (ULAs) on the linear matter power spectrum. Once the ULAs start to oscillate they match the background evolution of CDM  and act only on the perturbations, leaving an imprint on the linear matter power spectrum for axions in the mass range $10^{-32}\,  \simlt m_a\, [\mathrm{eV}] \simlt 10^{-22}$. 

ULAs are scalar fields, $\phi$, of mass $m_a$, with an approximately quadratic potential, $V(\phi)=\tfrac12 m_a^2\phi^2$ \cite{Hu2000_fuzzy,Marsh2016_review,Hui:2016ltb}. The background evolution of the field is governed by the Klein-Gordon equation~\cite{Weinberg08}. At early times, when the Hubble friction dominates, $3H\gg m_a$, the field is frozen  and its energy density behaves as dark energy. Once $H \approx m_a$, the field begins to oscillate around the minimum of its potential and its energy density redshifts like matter, $\rho_a \propto a^{-3}$. For oscillations starting during radiation domination the redshift is approximately given by
\begin{equation} \label{eq:zosc}
1+z_{\rm osc}\simeq 2.7\times10^{4}\left(\frac{m_a}{10^{-26}\,{\rm eV}}\right)^{1/2}.
\end{equation}
Thus, heavier axions behave as non-relativistic matter at recombination, whereas lighter axions start to oscillate only afterwards. In Eq.~\eqref{eq:zosc} we assume radiation domination which holds for $m_a\gtrsim2\times10^{-28}\,$eV. We treat the ULA as a subcomponent of the dark matter,
\begin{equation} \label{eq:fax}
f_{\rm ax}=\Omega_a/\Omega_m\,,
\end{equation}
while holding the total physical dark-matter density fixed, $\omega_a+\omega_{\rm cdm}=0.12$, so that $\Lambda$CDM is recovered in the limit of vanishing ULA fraction. We quote constraints on $\omega_a=\Omega_a h^2$ with the fraction of ULAs, $f_{\rm ax}$. We calculate the linear matter power spectrum including the impact of axions using \texttt{axiCAMB} based on Ref.~\cite{Passaglia:2022bcr}.\footnote{Publicly available at \url{https://github.com/adammoss/AxiCAMB}.} In Fig.~\ref{fig:ula_transfer_func} we show the impact of different axion masses on a universe with an exaggerated axion fraction of 10\%. Note that changing the axion mass changes both the scale and the shape of the suppression in a more pronounced way than for WDM.

\section{Results}\label{sec:res}
 In this section, we use the cosmological datasets introduced in Sec.~\ref{sec:data}, which are modeled at one loop in EFT, briefly discussed in Sec.~\ref{sec:theory}, to reconstruct the present-day linear matter power spectrum, as described in Sec.~\ref{sec:methods}, and constrain two dark matter models introduced in Sec.~\ref{sec:DM_models}. In Sec.~\ref{sec:res_recon} we present the results of the bandpower reconstruction for key cosmological tracers covering  nearly five orders of magnitude in comoving wavenumber, before presenting results on warm dark matter in Sec.~\ref{sec:res_wdm} and on ultralight axions as dark matter candidates in Sec.~\ref{sec:res_ula}. 
 Throughout this work we assume a \emph{Planck} 2018 best-fit cosmology as our fiducial model~\cite{Planck18}: $\ln(10^{10}A_s)=3.044$, $n_{\rm s}=0.9649$, $h=0.6736$, $\Omega_{\rm b}h^2=0.02237$, $\Omega_{\rm c}h^2=0.12$ and $\Omega_\nu h^2=0.00064$. For the matter power reconstruction we use the best-fit cosmology of each tracer as the fiducial cosmology.  

\subsection{Matter Power Reconstruction}\label{sec:res_recon}
\begin{figure*}
    \centering
    \includegraphics[width=0.9\linewidth]{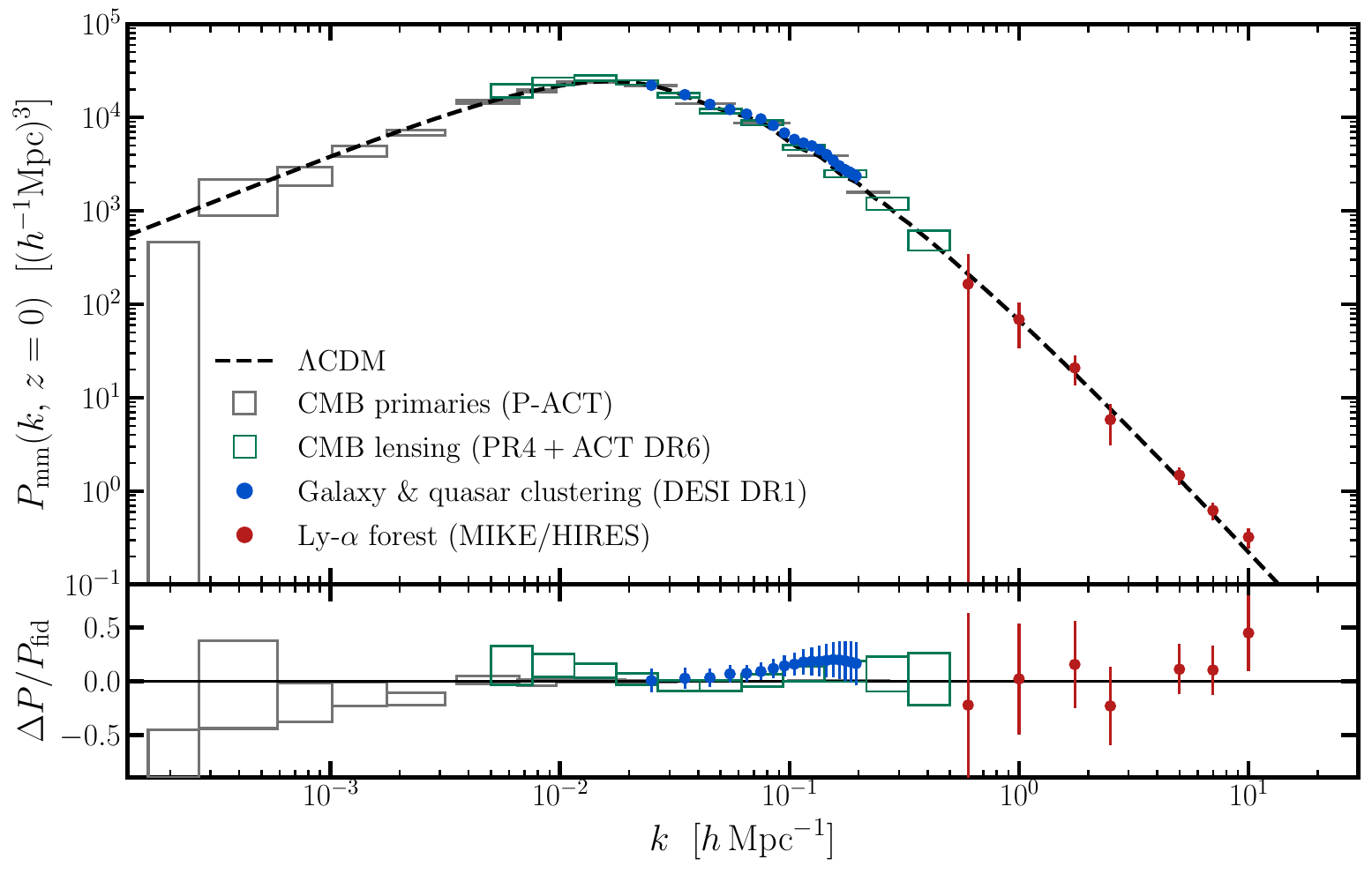}
    \caption{\textbf{Matter Power Reconstruction across five decades in length scale:} Cosmological datasets, introduced in Sec.~\ref{sec:data}, covering large (CMB primaries \emph{Planck} 2018 and Atacama Cosmology Telescope (ACT) DR6 likelihood \texttt{P-ACT} in gray and CMB lensing from \emph{Planck} PR4 and ACT DR6 in green \cite{Planck18,  Carron:2022eyg, Madhavacheril2023, ACT_DR6_Louis2025}), intermediate (inverse-variance weighted sum over the DESI DR1 tracers in blue \cite{DESI:2025fxa, DESICollaboration2024, Chudaykin:2025aux}), and small (\Lya forest data from MIKE/HIRES in red \cite{Viel:2013fqw}) scales. The top panel shows the reconstructed linear matter power spectrum at $z{=}0$ in units of $(\hinvMpc)^3$. The bottom panel shows the residuals with respect to the fiducial \emph{Planck} 2018 best-fit cosmology \cite{Planck18}. We analytically marginalize over EFT nuisance parameters. For the CMB we show error bars along the $x$-axis to indicate that individual data points are not independent from each other due to the projection kernel mixing scales.  We emphasize that the different reconstructed bandpowers, i.e., the data points at different $k$ values, are not fully independent, in particular for the DESI measurements, which is shown in App.~\ref{app:corr_matrices} for the covariance matrices for each tracer.
    }
    \label{fig:pk_recon}
\end{figure*}
 In Fig.~\ref{fig:pk_recon} we show the reconstructed bandpowers for each data set using four different color schemes: (i) CMB primary anisotropies as measured by \emph{Planck} PR3 and ACT DR6 (\texttt{P-ACT} likelihood) in temperature and polarization shown in gray\footnote{For illustration purposes we plot the matter power spectrum as traced by the CMB primaries but following the discussion in Sec.~\ref{sec:recon_cmb_primaries} we only use the CMB primaries as cosmological anchor.}; 
 (ii) CMB lensing as measured by \emph{Planck} PR4 and ACT DR6 is shown in green; 
 (iii) DESI DR1 galaxy and quasar clustering in blue for the inverse-variance weighted sum over all samples; and 
 (iv) the \Lya forest as observed by MIKE/HIRES in red. Note that these data points are not all independent of each other as illustrated by the horizontal ``error bars'' which for the CMB are given by the window functions~\cite{Tegmark2002, 2019MNRAS.489.2247C}. For the primaries, we convert the used multipoles to wavenumbers assuming a \textit{Planck} 2018 fiducial cosmology. For lensing, the width of the green boxes is determined by the reconstruction itself. 
 The corresponding covariance matrices to the data vectors are discussed in App.~\ref{app:corr_matrices}. 
 
 We find a remarkable consistency between independent surveys and data samples. 
 To quantify the agreement with \LCDM, we compare the joint likelihood of Eq.~\eqref{eq:jointlike} for \LCDM, i.e., $\hat{\bm p}^X=\mathbf 0$ for all tracers, with that for freely varying bandpowers, in both cases profiling over $\bm\theta_{\rm cosmo}$ with the cosmological anchor from the CMB primaries. If \LCDM is correct, the difference, $\Delta\chi^2$, follows a $\chi^2$ distribution whose number of degrees of freedom is the number of bandpower combinations constrained by the data. With the conservative treatment of the \Lya counterterms, \LCDM gives $\Delta\chi^2=112.7$ for 98 combinations, a probability to exceed (PTE) of 0.15. Individually, we find $\Delta\chi^2=10.6$ for 6 combinations (PTE $=0.10$) for CMB lensing, 94.2 for 84 (PTE $=0.21$) for the six DESI samples, and 6.7 for 8 (PTE $=0.57$) for the \Lya forest. Among the DESI samples, LRG2 deviates most, with $\Delta\chi^2=31.4$ for 14 combinations (PTE $=0.005$). 

\subsection{Warm dark matter constraints}\label{sec:res_wdm}
 In this section, we apply our matter power reconstruction procedure to constrain warm dark matter models, as parametrized through a suppression of the matter power spectrum on small scales (see Fig.~\ref{fig:wdm_transfer_func} and Eq.~\eqref{eq:tf_wdm}). We use as the data vector the stacked data sets: DESI DR1 galaxy and quasar clustering, the \Lya forest from MIKE + HIRES and CMB lensing with the corresponding covariance matrices for the cosmological response and reconstructed bandpowers. 

Tab.~\ref{tab:wdm_constraints} summarizes the obtained constraints on WDM candidates using a one-sided 95\% confidence limit. Following  baseline expectation, CMB data alone and even jointly with DESI DR1 clustering data cannot provide any meaningful constraints on $\mathrm{keV}$-scale particles, since the maximum wavenumber probed is well below $k \ll 1 \hMpcinv$ (where the suppression is consistent with zero as shown in Fig.~\ref{fig:wdm_transfer_func}). On the other hand, adding the \Lya forest yields meaningful constraints even in 
the conservative setup.
Note that we quote two values for the \Lya forest based on  the prior for the $\sigma_{\mathcal{C}}$ counterterm. In our most general treatment we set a prior informed by the ACCEL2 simulations (and allow for deviations from this simulation-calibrated relation) as discussed in Sec.~\ref{sec:methods_lya}~\cite{Ivanov:2024jtl}. If we now fix the prior to the exact value from the 
ACCEL2 simulations, we obtain only slightly weaker constraints than simulation-based analyses~\cite[see, e.g.,][]{Irsic:2017ixq}. This illustrates the flexibility of an EFT treatment by allowing to marginalize over a (potentially) broad range of values at the cost of losing constraining power. 

\begin{table}
\setlength{\tabcolsep}{2pt}
\centering
\begin{tabular}{lccc}
\hline\hline
Dataset & $N_{\rm data}$ & $\chi^2_{\rm min}$ & $m_{\rm WDM}\,[\mathrm{keV}]$ \\
\hline
CMB (primaries + lensing)                                  &  21 &  7.4 & $>0.11$ \\
+ DESI galaxies                                            & 159 & 50.0 & $>0.12$ \\
+ Ly$\alpha$ forest (conservative)  & 194 & 58.9 & $>1.65$ \\
+ Ly$\alpha$ forest (simulation-informed)                   & 194 & 78.4 & $>4.27$ \\
\hline
\end{tabular}
\caption{\textbf{WDM constraints from the joint compressed likelihood.}
One-sided 95\% C.L. lower limits on WDM masses for the different data combinations, giving a data-vector length of $N_{\rm data}$, and the minimum $\chi^2_{\rm min}$. For the \Lya forest we quote a conservative (free $\sigma_{\mathcal{C}}$) and a simulation-informed value (fixed $\sigma_{\mathcal{C}}$), $>1.65$ and $>4.27$\,keV, which differ in the treatment of the counterterms of Eq.~\eqref{eq:p1d_eft}.}
\label{tab:wdm_constraints}
\end{table}

\subsection{Constraints on ULAs}\label{sec:res_ula}
\begin{figure}
    \centering
    \includegraphics[width=1\linewidth]{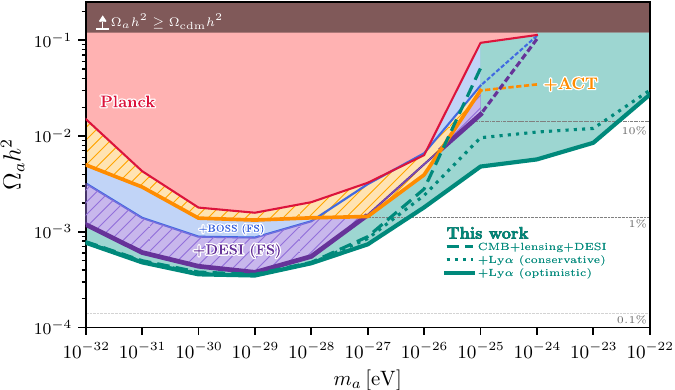}
    \caption{\textbf{Constraints on ultralight axions:} Comparison of 95\% upper limits on the energy density, $\Omega_ah^2$, of ULAs as a function of the axion mass, $m_a$. The results from the present work are shown in teal using the full likelihoods for CMB primaries and CMB lensing, and the reconstructed bandpowers for DESI DR1 full-shape for which we show their combination as a dashed line. We illustrate the addition of the \Lya forest data by a dotted line for the conservative and a solid line for the optimistic option. Note that for the heavy end of the mass range $m_a\geq 10^{-26}\, \mathrm{eV}$ we find significant improvement through the inclusion of the \Lya forest, independent of the counterterm treatment. For the light end we find results similar to those of Ref.~\cite{Verdiani:2026ula}. The gray horizontal dashed lines indicate the axion fraction, $f_{\rm ax}$, and we present an updated version of the constraints presented in Ref.~\cite{Verdiani:2026ula}.}
    \label{fig:ula_constraints}
\end{figure}

\begin{table}
\centering
\setlength{\tabcolsep}{2.5pt}
\begin{tabular}{lccc}
\hline\hline
$m_a$ [eV]
& \shortstack{CMB + lensing\\+ DESI}
& \shortstack{+ \Lya\ forest\\(conservative)}
& \shortstack{+ \Lya\ forest\\(optimistic)} \\
\hline
$10^{-32}$ & 0.00079 (0.55\%) & 0.00077 (0.54\%) & 0.00071 (0.50\%) \\
$10^{-31}$ & 0.00050 (0.35\%) & 0.00049 (0.34\%) & 0.00045 (0.31\%) \\
$10^{-30}$ & 0.00038 (0.27\%) & 0.00037 (0.26\%) & 0.00034 (0.24\%) \\
$10^{-29}$ & 0.00036 (0.25\%) & 0.00035 (0.24\%) & 0.00032 (0.22\%) \\
$10^{-28}$ & 0.00048 (0.34\%) & 0.00047 (0.33\%) & 0.00042 (0.29\%) \\
$10^{-27}$ & 0.00089 (0.63\%) & 0.00085 (0.60\%) & 0.00074 (0.52\%) \\
$10^{-26}$ & 0.0028 (1.9\%)  & 0.0024 (1.7\%)  & 0.0018 (1.3\%) \\
$10^{-25}$ & 0.051 (36\%)    & 0.0096 (6.7\%)  & 0.0048 (3.4\%) \\
$10^{-24}$ & -- & 0.011 (7.9\%) & 0.0057 (4.0\%) \\
$10^{-23}$ & -- & 0.012 (8.5\%) & 0.0085 (6.0\%) \\
$10^{-22}$ & -- & 0.030 (21\%)  & 0.027 (19\%) \\
\hline\hline
\end{tabular}
\caption{95\% upper limits on the axion density $\Omega_a h^2$ as a function of the axion mass $m_a$. We give in parentheses the axion fraction, $f_{\rm ax} = \Omega_a/\Omega_m$, in percent for $\Omega_m h^2 = 0.14237$. We use the full likelihoods for the CMB primaries and CMB lensing (PR4 + DR6), and reconstructed bandpowers for the six DESI DR1 full-shape samples, and we compare the conservative (central column) and optimistic case (rightmost column) for the \Lya forest obtained from the MIKE/HIRES data. The table is visualized in Fig.~\ref{fig:ula_constraints}.}
\label{tab:ula_final}
\end{table}
We summarize the results in Tab.~\ref{tab:ula_final} for the eleven analyzed mass bins. We use the full CMB likelihoods for the primaries and lensing as a compressed version of the likelihoods does not capture ULAs, which behave like dark energy before they start oscillating (for $m_a \simlt 10^{-28}\, \mathrm{eV}$) while both the DESI DR1 and \Lya forest data use the compressed bandpowers. For a fixed axion mass we scan over the axion density using two data combinations. First, using CMB primaries, CMB lensing and DESI DR1 full-shape data tabulated in the left column and, second, including the \Lya forest high-resolution data with a conservative counterterm choice, as tabulated in the central column, and one variant with the optimistic (simulation-informed) choice, tabulated in the rightmost column. 
We visualize these results in Fig.~\ref{fig:ula_constraints} and obtain constraints that are comparable to previous ones across the analyzed mass ranges. 
We find  results comparable to those of Ref.~\cite{Verdiani:2026ula} (see also~\cite{Rogers2023_axions} for the BOSS-based constraints) for masses $m_a \leq 10^{-27}\, \mathrm{eV}$ and obtain the tightest constraints for the heavier end $10^{-26} \leq m_a\, [\mathrm{eV}] \leq 10^{-22}$. 
As a variation of our analysis we have used the ``extended'' PR4 and DR6 lensing likelihood, resulting in an 11\% improvement for the mass bin centered at $10^{-27}\,\mathrm{eV}$.
The key improvement for the heavy end stems from the inclusion of the \Lya forest.

\section{Discussion \& Conclusion} \label{sec:conclusion}
 Observations of our Universe have established the standard \LCDM model on large scales. Yet, on small scales the situation is less clear. To address this we have performed a matter power reconstruction to combine observations from the CMB primary anisotropies from \emph{Planck} PR3 and ACT DR6, CMB lensing as observed by \emph{Planck} PR4 and ACT DR6, DESI DR1 galaxy and quasar clustering, and high-resolution \Lya forest observations from MIKE/HIRES. Combining these distinct data sets covers close to five orders of magnitude in length scale and probes deviations from the cold dark matter (CDM) model. Ample observational evidence supports the hypothesis of dark matter, yet its constituents and physical mechanism remains elusive. We thus investigate two key dark matter candidates: warm dark matter (WMD) and ultralight axions (ULAs; as a dark matter subcomponent). Both leave a characteristic imprint in the linear matter power spectrum at small scales, which can be probed using observations. 

In the present work we have performed a matter power reconstruction for all three tracers which are modeled within the EFT one-loop power spectrum formalism; our key result is presented in Fig.~\ref{fig:pk_recon} and accompanying covariances presented in the Appendix. This perturbative framework allows us to extract more information by extending the reach of the model to mildly non-linear scales. As a proof-of-principle, we apply our method to WDM and ULAs. Our constraints are in agreement with, but slightly weaker than, the lower limits derived on thermal-relic WDM from the \Lya forest of Ref.~\cite{Irsic:2023} (see also Ref.~\cite{Palanque2020}). The particular strength of Ref.~\cite{Irsic:2023} is that it uses a grid of realistic hydrodynamic simulations to model the WDM signal at all scales which includes its impact on non-linear structure formation. Whilst our approach assumes that WDM can be modeled as a purely early-time effect, we find that the counterterms of the \Lya forest one-dimensional power spectrum (given in Eq.~\eqref{eq:p1d_eft}) are degenerate with the WDM signal. As a consequence, if we choose a conservative approach and marginalize over the counterterms the constraints weaken considerably. Calibrating these counterterms to a set of hydrodynamic simulations~\cite{Ivanov:2024jtl, Ivanov:2025pbu} breaks this degeneracy and tightens the constraints substantially to the value in Eq.~\eqref{eq:mwdm_optimistic}, summarized in the following at 95\% C.L.:
\begin{subequations}
    \begin{align}
        m_{\rm WDM} & > 1.65\,\mathrm{keV}\, \qquad \mathrm{conservative}\,, \label{eq:mwdm_conservative} \\
        m_{\rm WDM} & > 4.27\,\mathrm{keV}\, \qquad \mathrm{simulation{-}informed}\,.\label{eq:mwdm_optimistic}
    \end{align}
\end{subequations}
For an overview of WDM constraints beyond the \Lya forest we refer the reader to Table II of Ref.~\cite{Nadler:2026waz} with the tightest constraints coming from analyses of dwarf galaxies~\cite{Nadler:2019zrb,DES:2020fxi,Liu:2025vhk}, the flux ratios from strong lensing~\cite{Gilman:2025fhy}, high-redshift galaxies~\cite{Ellis:2025dpw}, stellar streams~\cite{Banik:2019smi}, and culminating in the state-of-the-art results obtained from combining strong gravitational lensing and Milky Way satellite galaxies~\cite{Nadler:2021dft}. 

For the ULAs, we keep the full CMB likelihoods for the primaries and lensing to be sensitive to the axions. This yields state-of-the-art constraints  across the entire mass range of $10^{-32}\leq m_a\, [\mathrm{eV}] \leq 10^{-22}$, as illustrated in Fig.~\ref{fig:ula_constraints}. For the lightest masses we find comparable, yet not identical, results to Ref.~\cite{Verdiani:2026ula}. This comes from two main differences: First, we do not adopt a two-fluid expansion which would improve our bandpower reconstruction for models that are further away from the fiducial expansion point and accurately capture the backreaction of ULAs on the reconstruction. Second, we use the reconstructed bandpowers from the full-shape DESI DR1 data for which the analysis pipelines are not identical~\cite{Chudaykin:2025aux} and Ref.~\cite{Verdiani:2026ula} forward models the entire one-loop EFT mechanism. In addition, the inclusion of the reconstructed \Lya forest bandpowers substantially improves the constraints for $m_a \simgt 10^{-26}\, \mathrm{eV}$. 

In the following we highlight the limitations of our reconstruction procedure. 
First, we use a two-step Fisher 
method instead of a full non-linear parameter minimization.
The latter can be implemented, but we do not 
expect it to appreciably change the Fisher results.
Second, we account for cosmology-dependence only in the Gaussian (Fisher) approximation to the likelihood.
More sophisticated 
approaches such as the 
singular value decomposition~\cite{Philcox:2020zyp} 
can be used to improve our method.
In addition, one can
extend the set of cosmological parameters to
$N_{\rm eff}$, $w_0w_a$CDM etc.
Third,
we do not include 
model-specific corrections
to the reconstruction 
routine. This is done on purpose: the inclusion of these corrections, 
such as e.g., in~\cite{Verdiani:2025jcf,Verdiani:2026ula} is possible and it makes the analysis more robust but also model-dependent. Our motivation here 
is to develop  
tools that can be used to estimate the impact of dark matter models on large-scale structure data efficiently and in a model-independent fashion.
This comes at the expense of 
approximating the impact of the 
dark matter models on the large-scale structure statistics.
However, this approach leads to a significant reduction in
computational time, and
provides a notion of universality: any model whose leading impact on the observables can be approximated as a simple suppression
(or enhancement) 
in the matter power spectrum can be analyzed using the
reconstructed linear power spectrum data. 
As can be seen in Fig.~\ref{fig:ula_constraints}, this reproduces the full-modeling results of~\cite{Verdiani:2026ula} 
with relatively high accuracy. 
In summary, our reconstruction assumes the $\Lambda$CDM expansion history and the one-loop kernels for the non-linear evolution of cold dark matter (EdS approximation). The linear spectrum at the redshift of each tracer is free, and we use the $\Lambda$CDM growth factor only to evolve the bandpowers to present day and within the redshift ranges of CMB lensing and of the \Lya forest. A model whose linear spectrum evolves differently with redshift can therefore be compared with the bandpowers of each tracer at its own redshift. We caution against the application of our likelihood to models that strongly change the expansion history or the non-linear evolution.

We leave the addition of  cosmic shear measurements~\cite{Preston2024} (which can be done using an EFT likelihood such as~\cite{Chen:2026usz,Saraivanov:2026sxc}), the real-space proxy $Q_0$~\cite{Ivanov:2021fbu,Chen:2026gxp} as intermediate- and small-scale tracers to future work. The framework described here may be extended beyond EFT, potentially including small scale tracers under an expanded modeling framework such as the UV luminosity function~\cite{2016PASA...33...37F,Munoz:2023cup} and future observations of stellar streams and fast radio bursts~\cite{Connor:2026nex, CHIMEFRB:2025crt, Bandura2026OverviewOT, Newburgh:2016mwi} will  add  data points on very small scales. 

\acknowledgments
 We thank George Efstathiou
and Mike Toomey
for fruitful discussions. 
We thank
Vid Ir\v{s}i\v{c}
for sharing the MIKE/HIRES data 
with us.
RdB thanks the Institute for Advanced Study for its hospitality. 
JMS acknowledges that support for this work was provided by The Brinson Foundation through a Brinson Prize.
The work of MMI is supported by the Office of High Energy Physics of the U.S. Department of Energy under Contract No.~DE-SC0012567.
VG acknowledges the support from the National Science Foundation (NSF) CAREER Grant No. PHY-2239205, from the Research Corporation for Science Advancement under the Cottrell Scholar Program, the IBM Einstein Fellowship at the Institute for Advanced Study, and the Grant 63667 from the John Templeton Foundation. The opinions expressed in this publication are those of the author(s) and do not necessarily reflect the views of the John Templeton Foundation nor the NSF. 
AC acknowledges funding from the Swiss National Science Foundation.
OHEP is supported in part by the National Science Foundation under grant number PHY-2609396.
This research used resources of the National Energy Research Scientific Computing Center (NERSC), a U.S. Department of Energy Office of Science User Facility operated under Contract No. DE-AC02-05CH11231.
This work is supported by the National Science Foundation under Cooperative Agreement PHY-2019786 (The NSF AI Institute for Artificial Intelligence and Fundamental Interactions, \url{http://iaifi.org/}). 

\textit{AI Use Disclosure:} This work was entirely conceptualized and written by the authors. Claude (Opus 5.5 and Fable 5.1 through Anthropic's AI for Science program) was used for code optimization in \texttt{Python}. The accuracy of the results was checked by obtaining byte-identical results with the original bandpower reconstruction code written by the authors. The authors have used Fable 5.1 to edit the manuscript for clarity. The authors have checked and validated all the results, taking full responsibility for all results presented herein.

\section*{Data availability}
We make our reconstructed bandpower likelihood publicly available upon publication in the journal. All the data used in this work is publicly available.

\bibliographystyle{aux_files/JHEP}
\bibliography{short.bib, references}

@inproceedings{Bechtol:2022koa,
    author        = "Bechtol, Keith and others",
    title         = "{Snowmass2021 Cosmic Frontier White Paper: Dark Matter Physics from Halo Measurements}",
    booktitle     = "{Snowmass 2021}",
    eprint        = "2203.07354",
    archivePrefix = "arXiv",
    primaryClass  = "hep-ph",
    month         = "3",
    year          = "2022"
}

@article{Chen:2026usz,
    author = "Chen, Shi-Fan and DeRose, Joseph and Ivanov, Mikhail M. and Philcox, Oliver H. E.",
    title = "{Cosmic Shear in Effective Field Theory at Two-Loop Order: Revisiting $S_8$ in Dark Energy Survey Data}",
    eprint = "2603.28761",
    archivePrefix = "arXiv",
    primaryClass = "astro-ph.CO",
    reportNumber = "MIT-CTP/6019",
    month = "3",
    year = "2026"
}

@article{Verdiani:2025jcf,
    author = "Verdiani, Francesco and Castorina, Emanuele and Salvioni, Ennio and Sefusatti, Emiliano",
    title = "{The Effective Field Theory of Large Scale Structure for mixed dark matter scenarios}",
    eprint = "2507.08792",
    archivePrefix = "arXiv",
    primaryClass = "astro-ph.CO",
    doi = "10.1088/1475-7516/2026/01/047",
    journal = "JCAP",
    volume = "01",
    pages = "047",
    year = "2026"
}

@article{Planck18,
    author        = "Aghanim, N. and others",
    collaboration = "Planck",
    title         = "{Planck 2018 results. VI. Cosmological parameters}",
    eprint        = "1807.06209",
    archivePrefix = "arXiv",
    primaryClass  = "astro-ph.CO",
    doi           = "10.1051/0004-6361/201833910",
    journal       = "Astron. Astrophys.",
    volume        = "641",
    pages         = "A6",
    year          = "2020",
    note          = "[Erratum: Astron.Astrophys. 652, C4 (2021)]"
}

@article{DESI:2025fxa,
    author        = "Abdul Karim, M. and others",
    collaboration = "DESI",
    title         = "{Data Release 1 of the Dark Energy Spectroscopic Instrument}",
    eprint        = "2503.14745",
    archivePrefix = "arXiv",
    primaryClass  = "astro-ph.CO",
    doi           = "10.3847/1538-3881/ae4c43",
    journal       = "Astron. J.",
    volume        = "171",
    number        = "5",
    pages         = "285",
    year          = "2026"
}

@article{Tegmark2002,
    author        = "Tegmark, Max and Zaldarriaga, Matias",
    title         = "{Separating the early universe from the late universe: Cosmological parameter estimation beyond the black box}",
    eprint        = "astro-ph/0207047",
    archivePrefix = "arXiv",
    doi           = "10.1103/PhysRevD.66.103508",
    journal       = "Phys. Rev. D",
    volume        = "66",
    pages         = "103508",
    year          = "2002"
}

@article{2019MNRAS.489.2247C,
    author        = "Chabanier, Sol{\`e}ne and Millea, Marius and Palanque-Delabrouille, Nathalie",
    title         = "{Matter power spectrum: from Ly$\alpha$ forest to CMB scales}",
    eprint        = "1905.08103",
    archivePrefix = "arXiv",
    primaryClass  = "astro-ph.CO",
    doi           = "10.1093/mnras/stz2310",
    journal       = "Mon. Not. Roy. Astron. Soc.",
    volume        = "489",
    number        = "2",
    pages         = "2247--2253",
    year          = "2019"
}

@article{Preston2024,
    author        = "Preston, Calvin and Amon, Alexandra and Efstathiou, George",
    title         = "{Reconstructing the matter power spectrum with future cosmic shear surveys}",
    eprint        = "2404.18240",
    archivePrefix = "arXiv",
    primaryClass  = "astro-ph.CO",
    doi           = "10.1093/mnras/stae1848",
    journal       = "Mon. Not. Roy. Astron. Soc.",
    volume        = "533",
    number        = "1",
    pages         = "621--631",
    year          = "2024"
}

@article{2016PASA...33...37F,
    author        = "Finkelstein, Steven L.",
    title         = "{Observational Searches for Star-Forming Galaxies at z > 6}",
    eprint        = "1511.05558",
    archivePrefix = "arXiv",
    primaryClass  = "astro-ph.GA",
    doi           = "10.1017/pasa.2016.26",
    journal       = "Publ. Astron. Soc. Austral.",
    volume        = "33",
    pages         = "e037",
    year          = "2016"
}

@article{Munoz:2023cup,
    author        = "Mu{\~n}oz, Julian B. and Mirocha, Jordan and Furlanetto, Steven and Sabti, Nashwan",
    title         = "{Breaking degeneracies in the first galaxies with clustering}",
    eprint        = "2306.09403",
    archivePrefix = "arXiv",
    primaryClass  = "astro-ph.CO",
    doi           = "10.1093/mnrasl/slad115",
    journal       = "Mon. Not. Roy. Astron. Soc.",
    volume        = "526",
    number        = "1",
    pages         = "L47--L55",
    year          = "2023"
}

@article{Dekker2022,
    author        = "Dekker, Ariane and Ando, Shin'ichiro and Correa, Camila A. and Ng, Kenny C. Y.",
    title         = "{Warm dark matter constraints using Milky Way satellite observations and subhalo evolution modeling}",
    eprint        = "2111.13137",
    archivePrefix = "arXiv",
    primaryClass  = "astro-ph.CO",
    doi           = "10.1103/PhysRevD.106.123026",
    journal       = "Phys. Rev. D",
    volume        = "106",
    number        = "12",
    pages         = "123026",
    year          = "2022"
}

@article{Gilman2020,
    author        = "Gilman, Daniel and Birrer, Simon and Nierenberg, Anna and Treu, Tommaso and Du, Xiaolong and Benson, Andrew",
    title         = "{Warm dark matter chills out: constraints on the halo mass function and the free-streaming length of dark matter with eight quadruple-image strong gravitational lenses}",
    eprint        = "1908.06983",
    archivePrefix = "arXiv",
    primaryClass  = "astro-ph.CO",
    doi           = "10.1093/mnras/stz3480",
    journal       = "Mon. Not. Roy. Astron. Soc.",
    volume        = "491",
    number        = "4",
    pages         = "6077--6101",
    year          = "2020"
}

@article{Grin:2019mub,
    author        = "Grin, Daniel and Amin, Mustafa A. and Gluscevic, Vera and Hlo\v{z}ek, Ren{\'e}e and Marsh, David J. E. and Poulin, Vivian and Prescod-Weinstein, Chanda and Smith, Tristan L.",
    title         = "{Gravitational probes of ultra-light axions}",
    eprint        = "1904.09003",
    archivePrefix = "arXiv",
    primaryClass  = "astro-ph.CO",
    journal       = "Bull. Am. Astron. Soc.",
    volume        = "51",
    number        = "3",
    pages         = "567",
    year          = "2019"
}

@article{He:2025jwp,
    author        = "He, Adam and Ivanov, Mikhail M. and Bird, Simeon and An, Rui and Gluscevic, Vera",
    title         = "{Fresh look at neutrino self-interactions with the Lyman-$\alpha$ forest: Constraints from EFT and PRIYA simulations}",
    eprint        = "2503.15592",
    archivePrefix = "arXiv",
    primaryClass  = "astro-ph.CO",
    doi           = "10.1103/wzpy-p7w8",
    journal       = "Phys. Rev. D",
    volume        = "112",
    number        = "6",
    pages         = "063540",
    year          = "2025"
}

@article{Parashari:2026dxo,
    author        = "Parashari, Priyank and Gluscevic, Vera and Zhang, Yue and Bird, Simeon and Ivanov, Mikhail M. and He, Adam",
    title         = "{Ly$\alpha$ forest bounds on sterile neutrino production via neutrino self-interactions}",
    eprint        = "2602.17821",
    archivePrefix = "arXiv",
    primaryClass  = "astro-ph.CO",
    month         = "2",
    year          = "2026"
}

@article{He:2023oke,
    author        = "He, Adam and An, Rui and Ivanov, Mikhail M. and Gluscevic, Vera",
    title         = "{Self-interacting neutrinos in light of large-scale structure data}",
    eprint        = "2309.03956",
    archivePrefix = "arXiv",
    primaryClass  = "astro-ph.CO",
    doi           = "10.1103/PhysRevD.109.103527",
    journal       = "Phys. Rev. D",
    volume        = "109",
    number        = "10",
    pages         = "103527",
    year          = "2024"
}

@article{An:2023mkf,
    author        = "An, Rui and Gluscevic, Vera and Nadler, Ethan O. and Zhang, Yue",
    title         = "{Can Neutrino Self-interactions Save Sterile Neutrino Dark Matter?}",
    eprint        = "2301.08299",
    archivePrefix = "arXiv",
    primaryClass  = "astro-ph.CO",
    doi           = "10.3847/2041-8213/acf049",
    journal       = "Astrophys. J. Lett.",
    volume        = "954",
    number        = "1",
    pages         = "L18",
    year          = "2023"
}

@article{Kreisch:2019yzn,
    author        = "Kreisch, Christina D. and Cyr-Racine, Francis-Yan and Dor{\'e}, Olivier",
    title         = "{Neutrino puzzle: Anomalies, interactions, and cosmological tensions}",
    eprint        = "1902.00534",
    archivePrefix = "arXiv",
    primaryClass  = "astro-ph.CO",
    doi           = "10.1103/PhysRevD.101.123505",
    journal       = "Phys. Rev. D",
    volume        = "101",
    number        = "12",
    pages         = "123505",
    year          = "2020"
}

@article{Kreisch:2022zxp,
    author        = "Kreisch, Christina D. and others",
    title         = "{Atacama Cosmology Telescope: The persistence of neutrino self-interaction in cosmological measurements}",
    eprint        = "2207.03164",
    archivePrefix = "arXiv",
    primaryClass  = "astro-ph.CO",
    doi           = "10.1103/PhysRevD.109.043501",
    journal       = "Phys. Rev. D",
    volume        = "109",
    number        = "4",
    pages         = "043501",
    year          = "2024"
}

@article{Cyr-Racine:2013jua,
    author        = "Cyr-Racine, Francis-Yan and Sigurdson, Kris",
    title         = "{Limits on Neutrino-Neutrino Scattering in the Early Universe}",
    eprint        = "1306.1536",
    archivePrefix = "arXiv",
    primaryClass  = "astro-ph.CO",
    doi           = "10.1103/PhysRevD.90.123533",
    journal       = "Phys. Rev. D",
    volume        = "90",
    number        = "12",
    pages         = "123533",
    year          = "2014"
}

@article{Lancaster:2017ksf,
    author        = "Lancaster, Lachlan and Cyr-Racine, Francis-Yan and Knox, Lloyd and Pan, Zhen",
    title         = "{A tale of two modes: Neutrino free-streaming in the early universe}",
    eprint        = "1704.06657",
    archivePrefix = "arXiv",
    primaryClass  = "astro-ph.CO",
    doi           = "10.1088/1475-7516/2017/07/033",
    journal       = "JCAP",
    volume        = "07",
    pages         = "033",
    year          = "2017"
}

@article{DESI:2024mwx,
    author        = "Adame, A. G. and others",
    collaboration = "DESI",
    title         = "{DESI 2024 VI: cosmological constraints from the measurements of baryon acoustic oscillations}",
    eprint        = "2404.03002",
    archivePrefix = "arXiv",
    primaryClass  = "astro-ph.CO",
    doi           = "10.1088/1475-7516/2025/02/021",
    journal       = "JCAP",
    volume        = "02",
    pages         = "021",
    year          = "2025"
}

@article{Nadler:2019zrb,
    author        = "Nadler, Ethan O. and Gluscevic, Vera and Boddy, Kimberly K. and Wechsler, Risa H.",
    title         = "{Constraints on Dark Matter Microphysics from the Milky Way Satellite Population}",
    eprint        = "1904.10000",
    archivePrefix = "arXiv",
    primaryClass  = "astro-ph.CO",
    doi           = "10.3847/2041-8213/ab1eb2",
    journal       = "Astrophys. J. Lett.",
    volume        = "878",
    number        = "2",
    pages         = "L32",
    year          = "2019"
}

@article{Gluscevic:2017ywp,
    author        = "Gluscevic, Vera and Boddy, Kimberly K.",
    title         = "{Constraints on Scattering of keV--TeV Dark Matter with Protons in the Early Universe}",
    eprint        = "1712.07133",
    archivePrefix = "arXiv",
    primaryClass  = "astro-ph.CO",
    doi           = "10.1103/PhysRevLett.121.081301",
    journal       = "Phys. Rev. Lett.",
    volume        = "121",
    number        = "8",
    pages         = "081301",
    year          = "2018"
}

@article{Boddy:2018kfv,
    author        = "Boddy, Kimberly K. and Gluscevic, Vera",
    title         = "{First Cosmological Constraint on the Effective Theory of Dark Matter-Proton Interactions}",
    eprint        = "1801.08609",
    archivePrefix = "arXiv",
    primaryClass  = "astro-ph.CO",
    doi           = "10.1103/PhysRevD.98.083510",
    journal       = "Phys. Rev. D",
    volume        = "98",
    number        = "8",
    pages         = "083510",
    year          = "2018"
}

@article{Maamari:2020aqz,
    author        = "Maamari, Karime and Gluscevic, Vera and Boddy, Kimberly K. and Nadler, Ethan O. and Wechsler, Risa H.",
    title         = "{Bounds on velocity-dependent dark matter-proton scattering from Milky Way satellite abundance}",
    eprint        = "2010.02936",
    archivePrefix = "arXiv",
    primaryClass  = "astro-ph.CO",
    doi           = "10.3847/2041-8213/abd807",
    journal       = "Astrophys. J. Lett.",
    volume        = "907",
    number        = "2",
    pages         = "L46",
    year          = "2021"
}

@article{Nguyen:2021cnb,
    author        = "Nguyen, David V. and Sarnaaik, Dimple and Boddy, Kimberly K. and Nadler, Ethan O. and Gluscevic, Vera",
    title         = "{Observational constraints on dark matter scattering with electrons}",
    eprint        = "2107.12380",
    archivePrefix = "arXiv",
    primaryClass  = "astro-ph.CO",
    doi           = "10.1103/PhysRevD.104.103521",
    journal       = "Phys. Rev. D",
    volume        = "104",
    number        = "10",
    pages         = "103521",
    year          = "2021"
}

@article{Crumrine:2024sdn,
    author        = "Crumrine, Wendy and Nadler, Ethan O. and An, Rui and Gluscevic, Vera",
    title         = "{Dark matter coupled to radiation: Limits from the Milky~Way satellites}",
    eprint        = "2406.19458",
    archivePrefix = "arXiv",
    primaryClass  = "astro-ph.CO",
    doi           = "10.1103/PhysRevD.111.023530",
    journal       = "Phys. Rev. D",
    volume        = "111",
    number        = "2",
    pages         = "023530",
    year          = "2025"
}

@article{Crumrine:2026rnp,
    author        = "Crumrine, Wendy and Pang, Dominic and Nadler, Ethan O. and Benson, Andrew and Gluscevic, Vera",
    title         = "{Mixed Dark Matter: Limits from the Milky Way Satellite Galaxies}",
    eprint        = "2606.10006",
    archivePrefix = "arXiv",
    primaryClass  = "astro-ph.CO",
    month         = "6",
    year          = "2026"
}

@article{Nadler:2024ims,
    author        = "Nadler, Ethan O. and Gluscevic, Vera and Driskell, Trey and Wechsler, Risa H. and Moustakas, Leonidas A. and Benson, Andrew and Mao, Yao-Yuan",
    title         = "{Forecasts for Galaxy Formation and Dark Matter Constraints from Dwarf Galaxy Surveys}",
    eprint        = "2401.10318",
    archivePrefix = "arXiv",
    primaryClass  = "astro-ph.GA",
    doi           = "10.3847/1538-4357/ad3bb1",
    journal       = "Astrophys. J.",
    volume        = "967",
    number        = "1",
    pages         = "61",
    year          = "2024"
}

@article{Nadler:2026wtt,
    author        = "Nadler, Ethan O. and Amin, Mustafa A. and Wechsler, Risa H. and Delos, M. Sten and Benson, Andrew and Gluscevic, Vera",
    title         = "{Warm, not Fuzzy: Generalized Ultralight Dark Matter Limits from Milky Way Satellites}",
    eprint        = "2605.15371",
    archivePrefix = "arXiv",
    primaryClass  = "astro-ph.CO",
    month         = "5",
    year          = "2026"
}

@article{An:2025gju,
    author        = "An, Rui and Nadler, Ethan O. and Benson, Andrew and Gluscevic, Vera",
    title         = "{COZMIC. II. Cosmological Zoom-in Simulations with Fractional non-CDM Initial Conditions}",
    eprint        = "2411.03431",
    archivePrefix = "arXiv",
    primaryClass  = "astro-ph.CO",
    doi           = "10.3847/1538-4357/adce83",
    journal       = "Astrophys. J.",
    volume        = "986",
    pages         = "128",
    year          = "2025"
}

@article{Nadler:2024kyz,
    author        = "Nadler, Ethan O. and An, Rui and Yang, Daneng and Yu, Hai-Bo and Benson, Andrew and Gluscevic, Vera",
    title         = "{COZMIC. III. Cosmological Zoom-in Simulations of Self-interacting Dark Matter with Suppressed Initial Conditions}",
    eprint        = "2412.13065",
    archivePrefix = "arXiv",
    primaryClass  = "astro-ph.CO",
    doi           = "10.3847/1538-4357/adce82",
    journal       = "Astrophys. J.",
    volume        = "986",
    pages         = "129",
    year          = "2025"
}

@article{Nadler:2025crd,
    author        = "Nadler, Ethan O. and Gluscevic, Vera and Benson, Andrew",
    title         = "{The Effects of Linear Matter Power Spectrum Enhancement on Dark Matter Substructure}",
    eprint        = "2507.16889",
    archivePrefix = "arXiv",
    primaryClass  = "astro-ph.CO",
    doi           = "10.3847/1538-4357/ae073b",
    journal       = "Astrophys. J.",
    volume        = "993",
    number        = "1",
    pages         = "17",
    year          = "2025"
}

@article{Benson:2026kdp,
    author        = "Benson, Andrew J. and Nadler, Ethan O. and Du, Xiaolong and Gluscevic, Vera",
    title         = "{A Unified Halo Mass Function Across Dark Matter Models from High-Resolution Multi-Scale Simulations}",
    eprint        = "2606.12137",
    archivePrefix = "arXiv",
    primaryClass  = "astro-ph.CO",
    month         = "6",
    year          = "2026"
}

@article{Fischer:2025snw,
    author        = "Fischer, Moritz S. and Dolag, Klaus and Garny, Mathias and Gluscevic, Vera and Groth, Frederick and Nadler, Ethan O.",
    title         = "{N-body simulations of dark matter--baryon interactions}",
    eprint        = "2504.12393",
    archivePrefix = "arXiv",
    primaryClass  = "astro-ph.CO",
    doi           = "10.1051/0004-6361/202554983",
    journal       = "Astron. Astrophys.",
    volume        = "700",
    pages         = "A145",
    year          = "2025"
}

@article{Driskell:2022pax,
    author        = "Driskell, Trey and Nadler, Ethan O. and Mirocha, Jordan and Benson, Andrew and Boddy, Kimberly K. and Morton, Timothy D. and Lashner, Jack and An, Rui and Gluscevic, Vera",
    title         = "{Structure formation and the global 21-cm signal in the presence of Coulomb-like dark matter-baryon interactions}",
    eprint        = "2209.04499",
    archivePrefix = "arXiv",
    primaryClass  = "astro-ph.CO",
    doi           = "10.1103/PhysRevD.106.103525",
    journal       = "Phys. Rev. D",
    volume        = "106",
    number        = "10",
    pages         = "103525",
    year          = "2022"
}

@ARTICLE{Madhavacheril2023,
       author = {{Madhavacheril}, Mathew S. and {Qu}, Frank J. and {Sherwin}, Blake D. and {MacCrann}, Niall and {Li}, Yaqiong and {Abril-Cabezas}, Irene and {Ade}, Peter A.~R. and {Aiola}, Simone and {Alford}, Tommy and {Amiri}, Mandana and {Amodeo}, Stefania and {An}, Rui and {Atkins}, Zachary and {Austermann}, Jason E. and {Battaglia}, Nicholas and {Battistelli}, Elia Stefano and {Beall}, James A. and {Bean}, Rachel and {Beringue}, Benjamin and {Bhandarkar}, Tanay and {Biermann}, Emily and {Bolliet}, Boris and {Bond}, J Richard and {Cai}, Hongbo and {Calabrese}, Erminia and {Calafut}, Victoria and {Capalbo}, Valentina and {Carrero}, Felipe and {Challinor}, Anthony and {Chesmore}, Grace E. and {Cho}, Hsiao-mei and {Choi}, Steve K. and {Clark}, Susan E. and {C{\'o}rdova Rosado}, Rodrigo and {Cothard}, Nicholas F. and {Coughlin}, Kevin and {Coulton}, William and {Crowley}, Kevin T. and {Dalal}, Roohi and {Darwish}, Omar and {Devlin}, Mark J. and {Dicker}, Simon and {Doze}, Peter and {Duell}, Cody J. and {Duff}, Shannon M. and {Duivenvoorden}, Adriaan J. and {Dunkley}, Jo and {D{\"u}nner}, Rolando and {Fanfani}, Valentina and {Fankhanel}, Max and {Farren}, Gerrit and {Ferraro}, Simone and {Freundt}, Rodrigo and {Fuzia}, Brittany and {Gallardo}, Patricio A. and {Garrido}, Xavier and {Givans}, Jahmour and {Gluscevic}, Vera and {Golec}, Joseph E. and {Guan}, Yilun and {Hall}, Kirsten R. and {Halpern}, Mark and {Han}, Dongwon and {Harrison}, Ian and {Hasselfield}, Matthew and {Healy}, Erin and {Henderson}, Shawn and {Hensley}, Brandon and {Herv{\'\i}as-Caimapo}, Carlos and {Hill}, J. Colin and {Hilton}, Gene C. and {Hilton}, Matt and {Hincks}, Adam D. and {Hlo{\v{z}}ek}, Ren{\'e}e and {Ho}, Shuay-Pwu Patty and {Huber}, Zachary B. and {Hubmayr}, Johannes and {Huffenberger}, Kevin M. and {Hughes}, John P. and {Irwin}, Kent and {Isopi}, Giovanni and {Jense}, Hidde T. and {Keller}, Ben and {Kim}, Joshua and {Knowles}, Kenda and {Koopman}, Brian J. and {Kosowsky}, Arthur and {Kramer}, Darby and {Kusiak}, Aleksandra and {La Posta}, Adrien and {Lague}, Alex and {Lakey}, Victoria and {Lee}, Eunseong and {Li}, Zack and {Limon}, Michele and {Lokken}, Martine and {Louis}, Thibaut and {Lungu}, Marius and {MacInnis}, Amanda and {Maldonado}, Diego and {Maldonado}, Felipe and {Mallaby-Kay}, Maya and {Marques}, Gabriela A. and {McMahon}, Jeff and {Mehta}, Yogesh and {Menanteau}, Felipe and {Moodley}, Kavilan and {Morris}, Thomas W. and {Mroczkowski}, Tony and {Naess}, Sigurd and {Namikawa}, Toshiya and {Nati}, Federico and {Newburgh}, Laura and {Nicola}, Andrina and {Niemack}, Michael D. and {Nolta}, Michael R. and {Orlowski-Scherer}, John and {Page}, Lyman A. and {Pandey}, Shivam and {Partridge}, Bruce and {Prince}, Heather and {Puddu}, Roberto and {Radiconi}, Federico and {Robertson}, Naomi and {Rojas}, Felipe and {Sakuma}, Tai and {Salatino}, Maria and {Schaan}, Emmanuel and {Schmitt}, Benjamin L. and {Sehgal}, Neelima and {Shaikh}, Shabbir and {Sierra}, Carlos and {Sievers}, Jon and {Sif{\'o}n}, Crist{\'o}bal and {Simon}, Sara and {Sonka}, Rita and {Spergel}, David N. and {Staggs}, Suzanne T. and {Storer}, Emilie and {Switzer}, Eric R. and {Tampier}, Niklas and {Thornton}, Robert and {Trac}, Hy and {Treu}, Jesse and {Tucker}, Carole and {Ulluom}, Joel and {Vale}, Leila R. and {Van Engelen}, Alexander and {Van Lanen}, Jeff and {van Marrewijk}, Joshiwa and {Vargas}, Cristian and {Vavagiakis}, Eve M. and {Wagoner}, Kasey and {Wang}, Yuhan and {Wenzl}, Lukas and {Wollack}, Edward J. and {Xu}, Zhilei and {Zago}, Fernando and {Zhang}, Kaiwen},
        title = "{The Atacama Cosmology Telescope: DR6 Gravitational Lensing Map and Cosmological Parameters}",
      journal = {arXiv e-prints},
         year = 2023,
        month = apr,
          eid = {arXiv:2304.05203},
        pages = {arXiv:2304.05203},
          doi = {10.48550/arXiv.2304.05203},
archivePrefix = {arXiv},
       eprint = {2304.05203},
 primaryClass = {astro-ph.CO},
       adsurl = {https://ui.adsabs.harvard.edu/abs/2023arXiv230405203M}
}

@ARTICLE{Belsunce21,
       author = {{de Belsunce}, Roger and {Gratton}, Steven and {Coulton}, William and {Efstathiou}, George},
        title = "{Inference of the optical depth to reionization from low multipole temperature and polarization Planck data}",
      journal = {\mnras},
         year = 2021,
        month = oct,
       volume = {507},
       number = {1},
        pages = {1072-1091},
          doi = {10.1093/mnras/stab2215},
archivePrefix = {arXiv},
       eprint = {2103.14378},
 primaryClass = {astro-ph.CO},
       adsurl = {https://ui.adsabs.harvard.edu/abs/2021MNRAS.507.1072D}
}

@ARTICLE{Qu2023,
       author = {{Qu}, Frank J. and {Sherwin}, Blake D. and {Madhavacheril}, Mathew S. and {Han}, Dongwon and {Crowley}, Kevin T. and {Abril-Cabezas}, Irene and {Ade}, Peter A.~R. and {Aiola}, Simone and {Alford}, Tommy and {Amiri}, Mandana and {Amodeo}, Stefania and {An}, Rui and {Atkins}, Zachary and {Austermann}, Jason E. and {Battaglia}, Nicholas and {Battistelli}, Elia Stefano and {Beall}, James A. and {Bean}, Rachel and {Beringue}, Benjamin and {Bhandarkar}, Tanay and {Biermann}, Emily and {Bolliet}, Boris and {Bond}, J Richard and {Cai}, Hongbo and {Calabrese}, Erminia and {Calafut}, Victoria and {Capalbo}, Valentina and {Carrero}, Felipe and {Carron}, Julien and {Challinor}, Anthony and {Chesmore}, Grace E. and {Cho}, Hsiao-mei and {Choi}, Steve K. and {Clark}, Susan E. and {C{\'o}rdova Rosado}, Rodrigo and {Cothard}, Nicholas F. and {Coughlin}, Kevin and {Coulton}, William and {Dalal}, Roohi and {Darwish}, Omar and {Devlin}, Mark J. and {Dicker}, Simon and {Doze}, Peter and {Duell}, Cody J. and {Duff}, Shannon M. and {Duivenvoorden}, Adriaan J. and {Dunkley}, Jo and {D{\"u}nner}, Rolando and {Fanfani}, Valentina and {Fankhanel}, Max and {Farren}, Gerrit and {Ferraro}, Simone and {Freundt}, Rodrigo and {Fuzia}, Brittany and {Gallardo}, Patricio A. and {Garrido}, Xavier and {Gluscevic}, Vera and {Golec}, Joseph E. and {Guan}, Yilun and {Halpern}, Mark and {Harrison}, Ian and {Hasselfield}, Matthew and {Healy}, Erin and {Henderson}, Shawn and {Hensley}, Brandon and {Herv{\'\i}as-Caimapo}, Carlos and {Hill}, J. Colin and {Hilton}, Gene C. and {Hilton}, Matt and {Hincks}, Adam D. and {Hlo{\v{z}}ek}, Ren{\'e}e and {Ho}, Shuay-Pwu Patty and {Huber}, Zachary B. and {Hubmayr}, Johannes and {Huffenberger}, Kevin M. and {Hughes}, John P. and {Irwin}, Kent and {Isopi}, Giovanni and {Jense}, Hidde T. and {Keller}, Ben and {Kim}, Joshua and {Knowles}, Kenda and {Koopman}, Brian J. and {Kosowsky}, Arthur and {Kramer}, Darby and {Kusiak}, Aleksandra and {La Posta}, Adrien and {Lague}, Alex and {Lakey}, Victoria and {Lee}, Eunseong and {Li}, Zack and {Li}, Yaqiong and {Limon}, Michele and {Lokken}, Martine and {Louis}, Thibaut and {Lungu}, Marius and {MacCrann}, Niall and {MacInnis}, Amanda and {Maldonado}, Diego and {Maldonado}, Felipe and {Mallaby-Kay}, Maya and {Marques}, Gabriela A. and {McMahon}, Jeff and {Mehta}, Yogesh and {Menanteau}, Felipe and {Moodley}, Kavilan and {Morris}, Thomas W. and {Mroczkowski}, Tony and {Naess}, Sigurd and {Namikawa}, Toshiya and {Nati}, Federico and {Newburgh}, Laura and {Nicola}, Andrina and {Niemack}, Michael D. and {Nolta}, Michael R. and {Orlowski-Scherer}, John and {Page}, Lyman A. and {Pandey}, Shivam and {Partridge}, Bruce and {Prince}, Heather and {Puddu}, Roberto and {Radiconi}, Federico and {Robertson}, Naomi and {Rojas}, Felipe and {Sakuma}, Tai and {Salatino}, Maria and {Schaan}, Emmanuel and {Schmitt}, Benjamin L. and {Sehgal}, Neelima and {Shaikh}, Shabbir and {Sierra}, Carlos and {Sievers}, Jon and {Sif{\'o}n}, Crist{\'o}bal and {Simon}, Sara and {Sonka}, Rita and {Spergel}, David N. and {Staggs}, Suzanne T. and {Storer}, Emilie and {Switzer}, Eric R. and {Tampier}, Niklas and {Thornton}, Robert and {Trac}, Hy and {Treu}, Jesse and {Tucker}, Carole and {Ulluom}, Joel and {Vale}, Leila R. and {Van Engelen}, Alexander and {Van Lanen}, Jeff and {van Marrewijk}, Joshiwa and {Vargas}, Cristian and {Vavagiakis}, Eve M. and {Wagoner}, Kasey and {Wang}, Yuhan and {Wenzl}, Lukas and {Wollack}, Edward J. and {Xu}, Zhilei and {Zago}, Fernando and {Zhang}, Kaiwen},
        title = "{The Atacama Cosmology Telescope: A Measurement of the DR6 CMB Lensing Power Spectrum and its Implications for Structure Growth}",
      journal = {arXiv e-prints},
         year = 2023,
        month = apr,
          eid = {arXiv:2304.05202},
        pages = {arXiv:2304.05202},
          doi = {10.48550/arXiv.2304.05202},
archivePrefix = {arXiv},
       eprint = {2304.05202},
 primaryClass = {astro-ph.CO},
       adsurl = {https://ui.adsabs.harvard.edu/abs/2023arXiv230405202Q}
}

@article{Carron:2022eyg,
    author = "Carron, Julien and Mirmelstein, Mark and Lewis, Antony",
    title = "{CMB lensing from Planck PR4~maps}",
    eprint = "2206.07773",
    archivePrefix = "arXiv",
    primaryClass = "astro-ph.CO",
    doi = "10.1088/1475-7516/2022/09/039",
    journal = "JCAP",
    volume = "09",
    pages = "039",
    year = "2022"
}

@ARTICLE{Palanque2020,
       author = {{Palanque-Delabrouille}, Nathalie and {Y{\`e}che}, Christophe and {Sch{\"o}neberg}, Nils and {Lesgourgues}, Julien and {Walther}, Michael and {Chabanier}, Sol{\`e}ne and {Armengaud}, Eric},
        title = "{Hints, neutrino bounds, and WDM constraints from SDSS DR14 Lyman-{\ensuremath{\alpha}} and Planck full-survey data}",
      journal = {\jcap},
         year = 2020,
        month = apr,
       volume = {2020},
       number = {4},
          eid = {038},
        pages = {038},
          doi = {10.1088/1475-7516/2020/04/038},
archivePrefix = {arXiv},
       eprint = {1911.09073},
 primaryClass = {astro-ph.CO},
       adsurl = {https://ui.adsabs.harvard.edu/abs/2020JCAP...04..038P}
}

@ARTICLE{Irsic:2023,
       author = {{Ir{\v{s}}i{\v{c}}}, Vid and {Viel}, Matteo and {Haehnelt}, Martin G. and {Bolton}, James S. and {Molaro}, Margherita and {Puchwein}, Ewald and {Boera}, Elisa and {Becker}, George D. and {Gaikwad}, Prakash and {Keating}, Laura C. and {Kulkarni}, Girish},
        title = "{Unveiling Dark Matter free-streaming at the smallest scales with high redshift Lyman-alpha forest}",
      journal = {arXiv e-prints},
         year = 2023,
        month = sep,
          eid = {arXiv:2309.04533},
        pages = {arXiv:2309.04533},
          doi = {10.48550/arXiv.2309.04533},
archivePrefix = {arXiv},
       eprint = {2309.04533},
 primaryClass = {astro-ph.CO},
       adsurl = {https://ui.adsabs.harvard.edu/abs/2023arXiv230904533I}
}

@article{Baumann:2010tm,
      author         = "Baumann, Daniel and Nicolis, Alberto and Senatore,
                        Leonardo and Zaldarriaga, Matias",
      title          = "{Cosmological Non-Linearities as an Effective Fluid}",
      journal        = "JCAP",
      volume         = "1207",
      year           = "2012",
      pages          = "051",
      doi            = "10.1088/1475-7516/2012/07/051",
      eprint         = "1004.2488",
      archivePrefix  = "arXiv",
      primaryClass   = "astro-ph.CO",
      SLACcitation   = "%%CITATION = ARXIV:1004.2488;%%"
}

@ARTICLE{Kaiser:1987,
       author = {{Kaiser}, Nick},
        title = "{Clustering in real space and in redshift space}",
      journal = {\mnras},
         year = 1987,
        month = jul,
       volume = {227},
        pages = {1-21},
          doi = {10.1093/mnras/227.1.1},
       adsurl = {https://ui.adsabs.harvard.edu/abs/1987MNRAS.227....1K}
}

@BOOK{Weinberg08,
   author = {{Weinberg}, S.},
    title = "{Cosmology}",
booktitle = {Cosmology, by Steven Weinberg.~ISBN 978-0-19-852682-7.~Published by Oxford University Press, Oxford, UK, 2008.},
     year = 2008,
publisher = {Oxford University Press},
   adsurl = {http://adsabs.harvard.edu/abs/2008cosm.book.....W}
}

@ARTICLE{Viel05,
   author = {{Viel}, M. and {Lesgourgues}, J. and {Haehnelt}, M.~G. and {Matarrese}, S. and 
	{Riotto}, A.},
    title = "{Constraining warm dark matter candidates including sterile neutrinos and light gravitinos with WMAP and the Lyman-{$\alpha$} forest}",
  journal = {\prd},
   eprint = {astro-ph/0501562},
     year = 2005,
    month = mar,
   volume = 71,
   number = 6,
      eid = {063534},
    pages = {063534},
      doi = {10.1103/PhysRevD.71.063534},
   adsurl = {http://adsabs.harvard.edu/abs/2005PhRvD..71f3534V}
}

@ARTICLE{Planck,
   author = {{Planck Collaboration} and {Ade}, P.~A.~R. and {Aghanim}, N. and 
	{Arnaud}, M. and {Ashdown}, M. and {Aumont}, J. and {Baccigalupi}, C. and 
	{Banday}, A.~J. and {Barreiro}, R.~B. and {Bartlett}, J.~G. and et al.},
    title = "{Planck 2015 results. XIII. Cosmological parameters}",
  journal = {\aap},
archivePrefix = "arXiv",
   eprint = {1502.01589},
     year = 2016,
    month = sep,
   volume = 594,
      eid = {A13},
    pages = {A13},
      doi = {10.1051/0004-6361/201525830},
   adsurl = {http://adsabs.harvard.edu/abs/2016A%26A...594A..13P}
}

@ARTICLE{Seljak:2005,
       author = {{Seljak}, Uro{\v{s}} and {Makarov}, Alexey and {McDonald}, Patrick and {Anderson}, Scott F. and {Bahcall}, Neta A. and {Brinkmann}, J. and {Burles}, Scott and {Cen}, Renyue and {Doi}, Mamoru and {Gunn}, James E. and {Ivezi{\'c}}, {\v{Z}}eljko and {Kent}, Stephen and {Loveday}, Jon and {Lupton}, Robert H. and {Munn}, Jeffrey A. and {Nichol}, Robert C. and {Ostriker}, Jeremiah P. and {Schlegel}, David J. and {Schneider}, Donald P. and {Tegmark}, Max and {Berk}, Daniel E. and {Weinberg}, David H. and {York}, Donald G.},
        title = "{Cosmological parameter analysis including SDSS Ly{\ensuremath{\alpha}} forest and galaxy bias: Constraints on the primordial spectrum of fluctuations, neutrino mass, and dark energy}",
      journal = {\prd},
         year = 2005,
        month = may,
       volume = {71},
       number = {10},
          eid = {103515},
        pages = {103515},
          doi = {10.1103/PhysRevD.71.103515},
archivePrefix = {arXiv},
       eprint = {astro-ph/0407372},
 primaryClass = {astro-ph},
       adsurl = {https://ui.adsabs.harvard.edu/abs/2005PhRvD..71j3515S}
}

@ARTICLE{Viel:2010,
       author = {{Viel}, Matteo and {Haehnelt}, Martin G. and {Springel}, Volker},
        title = "{The effect of neutrinos on the matter distribution as probed by the intergalactic medium}",
      journal = {\jcap},
         year = 2010,
        month = jun,
       volume = {2010},
       number = {6},
          eid = {015},
        pages = {015},
          doi = {10.1088/1475-7516/2010/06/015},
archivePrefix = {arXiv},
       eprint = {1003.2422},
 primaryClass = {astro-ph.CO},
       adsurl = {https://ui.adsabs.harvard.edu/abs/2010JCAP...06..015V}
}

@ARTICLE{Baur:2016,
       author = {{Baur}, Julien and {Palanque-Delabrouille}, Nathalie and {Y{\`e}che}, Christophe and {Magneville}, Christophe and {Viel}, Matteo},
        title = "{Lyman-alpha forests cool warm dark matter}",
      journal = {\jcap},
         year = 2016,
        month = aug,
       volume = {2016},
       number = {8},
          eid = {012},
        pages = {012},
          doi = {10.1088/1475-7516/2016/08/012},
archivePrefix = {arXiv},
       eprint = {1512.01981},
 primaryClass = {astro-ph.CO},
       adsurl = {https://ui.adsabs.harvard.edu/abs/2016JCAP...08..012B}
}

@ARTICLE{Planck_lensing:2020,
       author = {{Planck Collaboration} and {Aghanim}, N. and {Akrami}, Y. and {Ashdown}, M. and {Aumont}, J. and {Baccigalupi}, C. and {Ballardini}, M. and {Banday}, A.~J. and {Barreiro}, R.~B. and {Bartolo}, N. and {Basak}, S. and {Benabed}, K. and {Bernard}, J. -P. and {Bersanelli}, M. and {Bielewicz}, P. and {Bock}, J.~J. and {Bond}, J.~R. and {Borrill}, J. and {Bouchet}, F.~R. and {Boulanger}, F. and {Bucher}, M. and {Burigana}, C. and {Calabrese}, E. and {Cardoso}, J. -F. and {Carron}, J. and {Challinor}, A. and {Chiang}, H.~C. and {Colombo}, L.~P.~L. and {Combet}, C. and {Crill}, B.~P. and {Cuttaia}, F. and {de Bernardis}, P. and {de Zotti}, G. and {Delabrouille}, J. and {Di Valentino}, E. and {Diego}, J.~M. and {Dor{\'e}}, O. and {Douspis}, M. and {Ducout}, A. and {Dupac}, X. and {Efstathiou}, G. and {Elsner}, F. and {En{\ss}lin}, T.~A. and {Eriksen}, H.~K. and {Fantaye}, Y. and {Fernandez-Cobos}, R. and {Finelli}, F. and {Forastieri}, F. and {Frailis}, M. and {Fraisse}, A.~A. and {Franceschi}, E. and {Frolov}, A. and {Galeotta}, S. and {Galli}, S. and {Ganga}, K. and {G{\'e}nova-Santos}, R.~T. and {Gerbino}, M. and {Ghosh}, T. and {Gonz{\'a}lez-Nuevo}, J. and {G{\'o}rski}, K.~M. and {Gratton}, S. and {Gruppuso}, A. and {Gudmundsson}, J.~E. and {Hamann}, J. and {Handley}, W. and {Hansen}, F.~K. and {Herranz}, D. and {Hivon}, E. and {Huang}, Z. and {Jaffe}, A.~H. and {Jones}, W.~C. and {Karakci}, A. and {Keih{\"a}nen}, E. and {Keskitalo}, R. and {Kiiveri}, K. and {Kim}, J. and {Knox}, L. and {Krachmalnicoff}, N. and {Kunz}, M. and {Kurki-Suonio}, H. and {Lagache}, G. and {Lamarre}, J. -M. and {Lasenby}, A. and {Lattanzi}, M. and {Lawrence}, C.~R. and {Le Jeune}, M. and {Levrier}, F. and {Lewis}, A. and {Liguori}, M. and {Lilje}, P.~B. and {Lindholm}, V. and {L{\'o}pez-Caniego}, M. and {Lubin}, P.~M. and {Ma}, Y. -Z. and {Mac{\'\i}as-P{\'e}rez}, J.~F. and {Maggio}, G. and {Maino}, D. and {Mandolesi}, N. and {Mangilli}, A. and {Marcos-Caballero}, A. and {Maris}, M. and {Martin}, P.~G. and {Mart{\'\i}nez-Gonz{\'a}lez}, E. and {Matarrese}, S. and {Mauri}, N. and {McEwen}, J.~D. and {Melchiorri}, A. and {Mennella}, A. and {Migliaccio}, M. and {Miville-Desch{\^e}nes}, M. -A. and {Molinari}, D. and {Moneti}, A. and {Montier}, L. and {Morgante}, G. and {Moss}, A. and {Natoli}, P. and {Pagano}, L. and {Paoletti}, D. and {Partridge}, B. and {Patanchon}, G. and {Perrotta}, F. and {Pettorino}, V. and {Piacentini}, F. and {Polastri}, L. and {Polenta}, G. and {Puget}, J. -L. and {Rachen}, J.~P. and {Reinecke}, M. and {Remazeilles}, M. and {Renzi}, A. and {Rocha}, G. and {Rosset}, C. and {Roudier}, G. and {Rubi{\~n}o-Mart{\'\i}n}, J.~A. and {Ruiz-Granados}, B. and {Salvati}, L. and {Sandri}, M. and {Savelainen}, M. and {Scott}, D. and {Sirignano}, C. and {Sunyaev}, R. and {Suur-Uski}, A. -S. and {Tauber}, J.~A. and {Tavagnacco}, D. and {Tenti}, M. and {Toffolatti}, L. and {Tomasi}, M. and {Trombetti}, T. and {Valiviita}, J. and {Van Tent}, B. and {Vielva}, P. and {Villa}, F. and {Vittorio}, N. and {Wandelt}, B.~D. and {Wehus}, I.~K. and {White}, M. and {White}, S.~D.~M. and {Zacchei}, A. and {Zonca}, A.},
        title = "{Planck 2018 results. VIII. Gravitational lensing}",
      journal = {\aap},
         year = 2020,
        month = sep,
       volume = {641},
          eid = {A8},
        pages = {A8},
          doi = {10.1051/0004-6361/201833886},
archivePrefix = {arXiv},
       eprint = {1807.06210},
 primaryClass = {astro-ph.CO},
       adsurl = {https://ui.adsabs.harvard.edu/abs/2020A&A...641A...8P}
}

@article{deBelsunce:2024rvv,
       author = {{de Belsunce}, Roger and {Chen}, Shi-Fan and {Ivanov}, Mikhail M. and {Ravoux}, Corentin and {Chabanier}, Solene and {Sexton}, Jean and {Lukic}, Zarija},
        title = "{The ACCEL2 Project: Precision Measurements of EFT Parameters and BAO Peak Shifts for the Lyman-$\alpha$ Forest}",
      journal = {arXiv e-prints},
         year = 2024,
        month = dec,
          eid = {arXiv:2412.06892},
        pages = {arXiv:2412.06892},
          doi = {10.48550/arXiv.2412.06892},
archivePrefix = {arXiv},
       eprint = {2412.06892},
 primaryClass = {astro-ph.CO},
       adsurl = {https://ui.adsabs.harvard.edu/abs/2024arXiv241206892D}
}

@ARTICLE{Chudaykin:2025gsh,
       author = {{Chudaykin}, Anton and {Ivanov}, Mikhail M.},
        title = "{Lyman Alpha Forest - Halo Cross-Correlations in Effective Field Theory}",
      journal = {arXiv e-prints},
         year = 2025,
        month = jan,
          eid = {arXiv:2501.04770},
        pages = {arXiv:2501.04770},
archivePrefix = {arXiv},
       eprint = {2501.04770},
 primaryClass = {astro-ph.CO},
       adsurl = {https://ui.adsabs.harvard.edu/abs/2025arXiv250104770C}
}

@article{Hadzhiyska:2025cvk,
       author = {{Hadzhiyska}, Boryana and {de Belsunce}, Roger and {Cuceu}, A. and {Guy}, J. and {Ivanov}, M.~M. and {Coquinot}, H. and {Font-Ribera}, A.},
        title = "{Measuring and unbiasing the BAO shift in the Ly {\ensuremath{\alpha}} forest with ABACUSSUMMIT}",
      journal = {\mnras},
         year = 2025,
        month = jun,
       volume = {540},
       number = {2},
        pages = {1960-1983},
          doi = {10.1093/mnras/staf824},
archivePrefix = {arXiv},
       eprint = {2503.13442},
 primaryClass = {astro-ph.CO},
       adsurl = {https://ui.adsabs.harvard.edu/abs/2025MNRAS.540.1960H}
}

@article{Ivanov:2025pbu,
    author = "Ivanov, Mikhail M. and Trifinopoulos, Sokratis",
    title = "{Effective Field Theory Constraints on Primordial Black Holes from the High-Redshift Lyman-$\alpha$ Forest}",
    eprint = "2508.04767",
    archivePrefix = "arXiv",
    primaryClass = "astro-ph.CO",
    reportNumber = "MIT-CTP/5895, CERN-TH-2025-155",
    month = "8",
    year = "2025"
}

@article{DESICollaboration2024,
    author        = {{DESI Collaboration}},
    title         = {{DESI 2024 V}: Full-Shape Galaxy Clustering from
                     Galaxies and Quasars},
    eprint        = {2411.12021},
    archivePrefix = {arXiv},
    primaryClass  = {astro-ph.CO},
    year          = {2024},
    note          = {DR1 full-shape measurement and bandpower release},
}

@article{Bond:1998zw,
    author = "Bond, J. R. and Jaffe, Andrew H. and Knox, L.",
    title = "{Estimating the power spectrum of the cosmic microwave background}",
    eprint = "astro-ph/9708203",
    archivePrefix = "arXiv",
    doi = "10.1103/PhysRevD.57.2117",
    journal = "Phys. Rev. D",
    volume = "57",
    pages = "2117--2137",
    year = "1998"
}

@article{Seljak:1997wx,
    author = "Seljak, Uros",
    title = "{Cosmography and power spectrum estimation: a unified approach}",
    eprint = "astro-ph/9710269",
    archivePrefix = "arXiv",
    doi = "10.1086/306019",
    journal = "Astrophys. J.",
    volume = "503",
    pages = "492",
    year = "1998"
}

@article{Bond:1998qg,
    author = "Bond, J. R. and Jaffe, Andrew H. and Knox, L. E.",
    title = "{Radical compression of cosmic microwave background data}",
    eprint = "astro-ph/9808264",
    archivePrefix = "arXiv",
    reportNumber = "CFPA-98-TH-16, CITA-98-25",
    doi = "10.1086/308625",
    journal = "Astrophys. J.",
    volume = "533",
    pages = "19",
    year = "2000"
}

@article{Belsunce_Sullivan_skewspectrum,
    author = "de Belsunce, Roger and Sullivan, James M. and McDonald, Patrick",
    title = "{Compressed 3D Lyman-{\ensuremath{\alpha}} forest bispectrum}",
    eprint = "2510.23597",
    archivePrefix = "arXiv",
    primaryClass = "astro-ph.CO",
    reportNumber = "MIT-CTP/5942",
    doi = "10.1103/7167-57fs",
    journal = "Phys. Rev. D",
    volume = "113",
    number = "6",
    pages = "063550",
    year = "2026"
}

@ARTICLE{VogelAbazajian2023,
       author = {{Vogel}, Cannon M. and {Abazajian}, Kevork N.},
        title = "{Entering the era of measuring sub-Galactic dark matter structure: Accurate transfer functions for axino, gravitino, and sterile neutrino thermal warm dark matter}",
      journal = {\prd},
         year = 2023,
       volume = {108},
       number = {4},
        pages = {043520},
          doi = {10.1103/PhysRevD.108.043520},
       eprint = {2210.10753},
archivePrefix = {arXiv},
}

@ARTICLE{Nadler2025_COZMIC,
       author = {{Nadler}, Ethan O. and {An}, Rui and {Gluscevic}, Vera and {Benson}, Andrew and {Du}, Xiaolong},
        title = "{COZMIC. I. Cosmological Zoom-in Simulations with Initial Conditions Beyond Cold Dark Matter}",
      journal = {\apj},
         year = 2025,
       volume = {986},
       number = {2},
        pages = {127},
          doi = {10.3847/1538-4357/adceef},
       eprint = {2410.03635},
archivePrefix = {arXiv},
}

@ARTICLE{BondSzalay1983,
       author = {{Bond}, J.~R. and {Szalay}, A.~S.},
        title = "{The collisionless damping of density fluctuations in an expanding universe}",
      journal = {\apj},
         year = 1983,
       volume = {274},
        pages = {443-468},
          doi = {10.1086/161460},
}

@ARTICLE{Bode2001,
       author = {{Bode}, Paul and {Ostriker}, Jeremiah P. and {Turok}, Neil},
        title = "{Halo Formation in Warm Dark Matter Models}",
      journal = {\apj},
         year = 2001,
       volume = {556},
       number = {1},
        pages = {93-107},
          doi = {10.1086/321541},
       eprint = {astro-ph/0010389},
archivePrefix = {arXiv},
}

@ARTICLE{Schneider2012,
       author = {{Schneider}, Aurel and {Smith}, Robert E. and {Macci{\`o}}, Andrea V. and {Moore}, Ben},
        title = "{Non-linear evolution of cosmological structures in warm dark matter models}",
      journal = {\mnras},
         year = 2012,
       volume = {424},
       number = {1},
        pages = {684-698},
          doi = {10.1111/j.1365-2966.2012.21252.x},
       eprint = {1112.0330},
archivePrefix = {arXiv},
}

@ARTICLE{Decant2022,
       author = {{Decant}, Quentin and {Heisig}, Jan and {Hooper}, Deanna C. and {Lopez-Honorez}, Laura},
        title = "{Lyman-$\alpha$ constraints on freeze-in and superWIMPs}",
      journal = {\jcap},
         year = 2022,
       volume = {2022},
       number = {3},
        pages = {041},
          doi = {10.1088/1475-7516/2022/03/041},
       eprint = {2111.09321},
archivePrefix = {arXiv},
}

@article{Esposito:2022plo,
    author = "Esposito, Matteo and Ir{\v{s}}i{\v{c}}, Vid and Costanzi, Matteo and Borgani, Stefano and Saro, Alexandro and Viel, Matteo",
    title = "{Weighing cosmic structures with clusters of galaxies and the intergalactic medium}",
    eprint = "2202.00974",
    archivePrefix = "arXiv",
    primaryClass = "astro-ph.CO",
    doi = "10.1093/mnras/stac1825",
    journal = "Mon. Not. Roy. Astron. Soc.",
    volume = "515",
    number = "1",
    pages = "857--870",
    year = "2022"
}

@article{Philcox:2024rqr,
    author = {Philcox, Oliver H. E. and Fl{\"o}ss, Thomas},
    title = "{Suite of optimal and efficient power spectrum and bispectrum estimators for large-scale structure analyses}",
    eprint = "2404.07249",
    archivePrefix = "arXiv",
    primaryClass = "astro-ph.CO",
    doi = "10.1103/rr6c-cf3s",
    journal = "Phys. Rev. D",
    volume = "112",
    number = "6",
    pages = "063507",
    year = "2025"
}

@article{DES:2022qpf,
    author = "Doux, C. and others",
    collaboration = "DES",
    title = "{Dark energy survey year 3 results: cosmological constraints from the analysis of cosmic shear in harmonic space}",
    eprint = "2203.07128",
    archivePrefix = "arXiv",
    primaryClass = "astro-ph.CO",
    reportNumber = "FERMILAB-PUB-22-042-PPD-SCD",
    doi = "10.1093/mnras/stac1826",
    journal = "Mon. Not. Roy. Astron. Soc.",
    volume = "515",
    number = "2",
    pages = "1942--1972",
    year = "2022"
}

@article{deBelsunce:2026tks,
    author = "de Belsunce, Roger and Ivanov, Mikhail M. and Sullivan, James M. and Chen, Shi-Fan and Akitsu, Kazuyuki",
    title = "{Lyman-Alpha Forest and its Cross-Correlation with High-Redshift Galaxies in Effective Field Theory at the Field Level}",
    eprint = "2606.26234",
    archivePrefix = "arXiv",
    primaryClass = "astro-ph.CO",
    reportNumber = "MIT-CTP/5998, KEK-Cosmo-0408",
    month = "6",
    year = "2026"
}

@article{deBelsunce:2025bqc,
    author = "de Belsunce, Roger and Ivanov, Mikhail M. and Sullivan, James M. and Akitsu, Kazuyuki and Chen, Shi-Fan",
    title = "{Modeling the Cosmological Lyman-{\ensuremath{\alpha}} Forest at the Field Level}",
    eprint = "2507.00284",
    archivePrefix = "arXiv",
    primaryClass = "astro-ph.CO",
    reportNumber = "MIT-CTP/5882",
    doi = "10.1103/8g9h-68ms",
    journal = "Phys. Rev. Lett.",
    volume = "136",
    number = "10",
    pages = "101001",
    year = "2026"
}

@article{SPT-3G:2025bzu,
    author = "Camphuis, E. and others",
    collaboration = "SPT-3G",
    title = "{SPT-3G D1: CMB temperature and polarization power spectra and cosmology from 2019 and 2020 observations of the SPT-3G main field}",
    eprint = "2506.20707",
    archivePrefix = "arXiv",
    primaryClass = "astro-ph.CO",
    reportNumber = "FERMILAB-PUB-25-0144-PPD",
    doi = "10.1103/7wt3-9v2y",
    journal = "Phys. Rev. D",
    volume = "113",
    number = "8",
    pages = "083504",
    year = "2026"
}

@article{Scolnic:2021amr,
    author = "Scolnic, Dan and others",
    title = "{The Pantheon+ Analysis: The Full Data Set and Light-curve Release}",
    eprint = "2112.03863",
    archivePrefix = "arXiv",
    primaryClass = "astro-ph.CO",
    doi = "10.3847/1538-4357/ac8b7a",
    journal = "Astrophys. J.",
    volume = "938",
    number = "2",
    pages = "113",
    year = "2022"
}

@article{Croft:1998pe,
    author = "Croft, Rupert A. C. and Weinberg, David H. and Pettini, Max and Hernquist, Lars and Katz, Neal",
    title = "{The Power spectrum of mass fluctuations measured from the Lyman alpha forest at redshift Z = 2.5}",
    eprint = "astro-ph/9809401",
    archivePrefix = "arXiv",
    doi = "10.1086/307438",
    journal = "Astrophys. J.",
    volume = "520",
    pages = "1",
    year = "1999"
}

@article{Karacayli:2025dcw,
       author = {{Kara{\c{c}}ayl}, Naim G{\"o}ksel and {Taylor}, Peter L.},
        title = "{Unified reconstruction of the Lyman-alpha power spectrum with Hamiltonian Monte Carlo}",
      journal = {\prd},
         year = 2026,
        month = feb,
       volume = {113},
       number = {4},
          eid = {043528},
        pages = {043528},
          doi = {10.1103/b391-g2rm},
archivePrefix = {arXiv},
       eprint = {2506.08198},
 primaryClass = {astro-ph.CO},
       adsurl = {https://ui.adsabs.harvard.edu/abs/2026PhRvD.113d3528K}
}

@article{Karacayli:2026wtw,
    author = {Kara{\c{c}}ayli, Naim G{\"o}ksel and Ivanov, Mikhail and de Belsunce, Roger and Ravoux, Corentin and Sexton, Jean M. and Luk{\'\i}c, Zarija},
    title = "{Analytic compression of the effective field theory of the Lyman-alpha forest}",
    eprint = "2604.09407",
    archivePrefix = "arXiv",
    primaryClass = "astro-ph.CO",
    reportNumber = "MIT-CTP/6027",
    month = "4",
    year = "2026"
}

@article{Verdiani:2026ula,
    author        = "Verdiani, Francesco and Castorina, Emanuele and Salvioni, Ennio and Sefusatti, Emiliano and Viel, Matteo",
    title         = "{Constraints on Ultra-Light Axions from the DESI DR1 Full Shape, Planck and ACT}",
    eprint        = "2607.11876",
    archivePrefix = "arXiv",
    primaryClass  = "astro-ph.CO",
    year          = "2026"
}

@article{Hu2000_fuzzy,
    author        = "Hu, Wayne and Barkana, Rennan and Gruzinov, Andrei",
    title         = "{Cold and fuzzy dark matter}",
    journal       = "Phys. Rev. Lett.",
    volume        = "85",
    pages         = "1158",
    year          = "2000",
    eprint        = "astro-ph/0003365",
    archivePrefix = "arXiv"
}

@article{Rogers2023_axions,
    author        = "Rogers, Keir K. and Hlozek, Ren\'ee and Lague, Alex and Ivanov, Mikhail M. and Philcox, Oliver H. E. and Cabass, Giovanni and Akitsu, Kazuyuki and Marsh, David J. E.",
    title         = "{Ultra-light axions and the $S_8$ tension: joint constraints from the cosmic microwave background and galaxy clustering}",
    journal       = "JCAP",
    volume        = "06",
    pages         = "023",
    year          = "2023",
    eprint        = "2301.08361",
    archivePrefix = "arXiv",
    primaryClass  = "astro-ph.CO"
}

@article{Marsh2016_review,
    author        = "Marsh, David J. E.",
    title         = "{Axion Cosmology}",
    journal       = "Phys. Rept.",
    volume        = "643",
    pages         = "1",
    year          = "2016",
    eprint        = "1510.07633",
    archivePrefix = "arXiv",
    primaryClass  = "astro-ph.CO"
}

@article{Irsic:2017ixq,
    author = "Ir{\v{s}}i{\v{c}}, Vid and others",
    title = "{New Constraints on the free-streaming of warm dark matter from intermediate and small scale Lyman-$\alpha$ forest data}",
    eprint = "1702.01764",
    archivePrefix = "arXiv",
    primaryClass = "astro-ph.CO",
    doi = "10.1103/PhysRevD.96.023522",
    journal = "Phys. Rev. D",
    volume = "96",
    number = "2",
    pages = "023522",
    year = "2017"
}

@article{Peccei:1977hh,
    author = "Peccei, R. D. and Quinn, Helen R.",
    title = "{CP Conservation in the Presence of Instantons}",
    reportNumber = "ITP-568-STANFORD",
    doi = "10.1103/PhysRevLett.38.1440",
    journal = "Phys. Rev. Lett.",
    volume = "38",
    pages = "1440--1443",
    year = "1977"
}

@article{Wilczek:1977pj,
    author = "Wilczek, Frank",
    title = "{Problem of Strong  $P$  and  $T$  Invariance in the Presence of Instantons}",
    reportNumber = "Print-77-0939 (COLUMBIA)",
    doi = "10.1103/PhysRevLett.40.279",
    journal = "Phys. Rev. Lett.",
    volume = "40",
    pages = "279--282",
    year = "1978"
}

@article{Weinberg:1977ma,
    author = "Weinberg, Steven",
    title = "{A New Light Boson?}",
    reportNumber = "HUTP-77/A074",
    doi = "10.1103/PhysRevLett.40.223",
    journal = "Phys. Rev. Lett.",
    volume = "40",
    pages = "223--226",
    year = "1978"
}

@article{Hlozek:2014lca,
    author = "Hlozek, Ren{\'e}e and Grin, Daniel and Marsh, David J. E. and Ferreira, Pedro G.",
    title = "{A search for ultralight axions using precision cosmological data}",
    eprint = "1410.2896",
    archivePrefix = "arXiv",
    primaryClass = "astro-ph.CO",
    doi = "10.1103/PhysRevD.91.103512",
    journal = "Phys. Rev. D",
    volume = "91",
    number = "10",
    pages = "103512",
    year = "2015"
}

@article{Bullock:2017xww,
    author = "Bullock, James S. and Boylan-Kolchin, Michael",
    title = "{Small-Scale Challenges to the $\Lambda$CDM Paradigm}",
    eprint = "1707.04256",
    archivePrefix = "arXiv",
    primaryClass = "astro-ph.CO",
    doi = "10.1146/annurev-astro-091916-055313",
    journal = "Ann. Rev. Astron. Astrophys.",
    volume = "55",
    pages = "343--387",
    year = "2017"
}

@article{Weinberg:2013aya,
    author = "Weinberg, David H. and Bullock, James S. and Governato, Fabio and Kuzio de Naray, Rachel and Peter, Annika H. G.",
    title = "{Cold dark matter: controversies on small scales}",
    eprint = "1306.0913",
    archivePrefix = "arXiv",
    primaryClass = "astro-ph.CO",
    doi = "10.1073/pnas.1308716112",
    journal = "Proc. Nat. Acad. Sci.",
    volume = "112",
    pages = "12249--12255",
    year = "2015"
}

@article{Passaglia:2022bcr,
    author = "Passaglia, Samuel and Hu, Wayne",
    title = "{Accurate effective fluid approximation for ultralight axions}",
    eprint = "2201.10238",
    archivePrefix = "arXiv",
    primaryClass = "astro-ph.CO",
    doi = "10.1103/PhysRevD.105.123529",
    journal = "Phys. Rev. D",
    volume = "105",
    number = "12",
    pages = "123529",
    year = "2022"
}

@article{Pagano:2019tci,
    author = "Pagano, L. and Delouis, J. -M. and Mottet, S. and Puget, J. -L. and Vibert, L.",
    title = "{Reionization optical depth determination from Planck HFI data with ten percent accuracy}",
    eprint = "1908.09856",
    archivePrefix = "arXiv",
    primaryClass = "astro-ph.CO",
    doi = "10.1051/0004-6361/201936630",
    journal = "Astron. Astrophys.",
    volume = "635",
    pages = "A99",
    year = "2020"
}

@article{ACT_DR6_Louis2025,
    author = "Louis, Thibaut and others",
    collaboration = "Atacama Cosmology Telescope",
    title = "{The Atacama Cosmology Telescope: DR6 power spectra, likelihoods and {\ensuremath{\Lambda}}CDM parameters}",
    eprint = "2503.14452",
    archivePrefix = "arXiv",
    primaryClass = "astro-ph.CO",
    reportNumber = "FERMILAB-PUB-25-0071-PPD",
    doi = "10.1088/1475-7516/2025/11/062",
    journal = "JCAP",
    volume = "11",
    pages = "062",
    year = "2025"
}

@article{ACT_DR6_Calabrese2025,
    author = "Calabrese, Erminia and others",
    collaboration = "Atacama Cosmology Telescope",
    title = "{The Atacama Cosmology Telescope: DR6 constraints on extended cosmological models}",
    eprint = "2503.14454",
    archivePrefix = "arXiv",
    primaryClass = "astro-ph.CO",
    reportNumber = "FERMILAB-PUB-25-0157-PPD",
    doi = "10.1088/1475-7516/2025/11/063",
    journal = "JCAP",
    volume = "11",
    pages = "063",
    year = "2025"
}

@article{Mead:2015yca,
    author = "Mead, Alexander and Peacock, John and Heymans, Catherine and Joudaki, Shahab and Heavens, Alan",
    title = "{An accurate halo model for fitting non-linear cosmological power spectra and baryonic feedback models}",
    eprint = "1505.07833",
    archivePrefix = "arXiv",
    primaryClass = "astro-ph.CO",
    doi = "10.1093/mnras/stv2036",
    journal = "Mon. Not. Roy. Astron. Soc.",
    volume = "454",
    number = "2",
    pages = "1958--1975",
    year = "2015"
}

@article{Arza:2026rsl,
    author = "Arza, A. and others",
    title = "{The COSMIC WISPers White Paper: The physics case for Weakly Interacting Slim Particles}",
    eprint = "2603.03433",
    archivePrefix = "arXiv",
    primaryClass = "hep-ph",
    reportNumber = "BARI-TH/784-26, CERN-TH-2026-016, IPPP/26/13, IFT-UAM/CSIC-26-13, KCL-PH-TH/2026-04, KEK-Cosmo-0411, KEK-TH-2804, LAPTH-008/26, MPP-2026-21, RESCEU-5/26, SLAC-PUB-260219, ST/T006994/1, ST/Y004531/1",
    month = "3",
    year = "2026"
}

@article{Svrcek:2006yi,
    author = "Svrcek, Peter and Witten, Edward",
    title = "{Axions In String Theory}",
    eprint = "hep-th/0605206",
    archivePrefix = "arXiv",
    reportNumber = "SLAC-PUB-11894",
    doi = "10.1088/1126-6708/2006/06/051",
    journal = "JHEP",
    volume = "06",
    pages = "051",
    year = "2006"
}

@article{Arvanitaki:2009fg,
    author = "Arvanitaki, Asimina and Dimopoulos, Savas and Dubovsky, Sergei and Kaloper, Nemanja and March-Russell, John",
    title = "{String Axiverse}",
    eprint = "0905.4720",
    archivePrefix = "arXiv",
    primaryClass = "hep-th",
    doi = "10.1103/PhysRevD.81.123530",
    journal = "Phys. Rev. D",
    volume = "81",
    pages = "123530",
    year = "2010"
}

@article{Bird2010MinimallyPP,
  title={Minimally parametric power spectrum reconstruction from the Lyman $\alpha$ forest},
  author={Simeon Bird and Hiranya V. Peiris and Matteo Viel and Licia Verde},
  journal={Monthly Notices of the Royal Astronomical Society},
  year={2010},
  volume={413},
  pages={1717-1728},
  url={https://api.semanticscholar.org/CorpusID:56574031}
}

@article{Narayanan:2000tp,
    author = "Narayanan, Vijay K. and Spergel, David N. and Dave, Romeel and Ma, Chung-Pei",
    title = "{Constraints on the mass of warm dark matter particles and the shape of the linear power spectrum from the Ly$\alpha$ forest}",
    eprint = "astro-ph/0005095",
    archivePrefix = "arXiv",
    doi = "10.1086/317269",
    journal = "Astrophys. J. Lett.",
    volume = "543",
    pages = "L103--L106",
    year = "2000"
}

@article{Munoz:2026diy,
    author = "Mu{\~n}oz, Julian B. and others",
    title = "{A GLIMPSE of Dark Matter: JWST Constraints on Early Structure Formation}",
    eprint = "2610.37751",
    archivePrefix = "arXiv",
    primaryClass = "astro-ph.CO",
    month = "10",
    year = "2026"
}

@article{DES:2020fxi,
    author = "Nadler, E. O. and others",
    collaboration = "DES",
    title = "{Milky Way Satellite Census. III. Constraints on Dark Matter Properties from Observations of Milky Way Satellite Galaxies}",
    eprint = "2008.00022",
    archivePrefix = "arXiv",
    primaryClass = "astro-ph.CO",
    reportNumber = "FERMILAB-PUB-20-277-AE, SLAC-PUB-17554, DES-2020-546",
    doi = "10.1103/PhysRevLett.126.091101",
    journal = "Phys. Rev. Lett.",
    volume = "126",
    pages = "091101",
    year = "2021"
}

@article{Banik:2019smi,
    author = "Banik, Nilanjan and Bovy, Jo and Bertone, Gianfranco and Erkal, Denis and de Boer, T. J. L.",
    title = "{Novel constraints on the particle nature of dark matter from stellar streams}",
    eprint = "1911.02663",
    archivePrefix = "arXiv",
    primaryClass = "astro-ph.GA",
    doi = "10.1088/1475-7516/2021/10/043",
    journal = "JCAP",
    volume = "10",
    pages = "043",
    year = "2021"
}

@article{deBelsunce:2026lnd,
    author = "de Belsunce, Roger and Sullivan, James M. and Ivanov, Mikhail M.",
    title = "{Full-shape analysis of the Lyman-alpha forest power spectrum and bispectrum: validation on simulations}",
    eprint = "2611.17405",
    archivePrefix = "arXiv",
    primaryClass = "astro-ph.CO",
    reportNumber = "MIT-CTP/6145",
    month = "11",
    year = "2026"
}

@article{LoVerde:2008re,
    author = "LoVerde, Marilena and Afshordi, Niayesh",
    title = "{Extended Limber Approximation}",
    eprint = "0809.5112",
    archivePrefix = "arXiv",
    primaryClass = "astro-ph",
    doi = "10.1103/PhysRevD.78.123506",
    journal = "Phys. Rev. D",
    volume = "78",
    pages = "123506",
    year = "2008"
}

@article{Limber:1954zz,
    author = "Limber, D. Nelson",
    title = "{The Analysis of Counts of the Extragalactic Nebulae in Terms of a Fluctuating Density Field. II}",
    doi = "10.1086/145870",
    journal = "Astrophys. J.",
    volume = "119",
    pages = "655",
    year = "1954"
}

@article{Nadler:2026waz,
    author = "Nadler, Ethan O. and Rogers, Keir K. and Drlica-Wagner, Alex",
    title = "{Dark Matter Constraints from Small-Scale Cosmic Structure}",
    eprint = "2607.28564",
    archivePrefix = "arXiv",
    primaryClass = "astro-ph.CO",
    reportNumber = "FERMILAB-PUB-26-0577-PPD",
    month = "7",
    year = "2026"
}

@article{Liu:2025vhk,
    author = "Liu, Jianxiang and Gong, Yan and Liao, Kai",
    title = "{Joint Constraints on Fuzzy and Warm Dark Matter from Satellite Populations of the Milky Way and Andromeda}",
    eprint = "2512.01361",
    archivePrefix = "arXiv",
    primaryClass = "astro-ph.CO",
    doi = "10.3847/1538-4357/ae48e9",
    journal = "Astrophys. J.",
    volume = "1000",
    number = "1",
    pages = "88",
    year = "2026"
}

@article{Gilman:2025fhy,
    author = "Gilman, D. and others",
    title = "{JWST lensed quasar dark matter survey. IV. Stringent warm dark matter constraints from the joint reconstruction of extended lensed arcs and quasar flux ratios}",
    eprint = "2511.07513",
    archivePrefix = "arXiv",
    primaryClass = "astro-ph.CO",
    doi = "10.1103/k2m5-kf6p",
    journal = "Phys. Rev. D",
    volume = "114",
    number = "4",
    pages = "043044",
    year = "2026"
}

@article{Ellis:2025dpw,
    author = "Ellis, John and Fairbairn, Malcolm and Urrutia, Juan and Vaskonen, Ville",
    title = "{Constraints on Dark Matter Models from Supermassive Black Hole Evolution}",
    eprint = "2509.06955",
    archivePrefix = "arXiv",
    primaryClass = "astro-ph.CO",
    reportNumber = "KCL-PH-TH/2025-37, CERN-TH-2025-186, AION-REPORT/2025-07",
    doi = "10.1103/njd2-3vdl",
    journal = "Phys. Rev. Lett.",
    volume = "136",
    number = "13",
    pages = "131001",
    year = "2026"
}

@article{Nadler:2021dft,
    author = "Nadler, Ethan O. and Birrer, Simon and Gilman, Daniel and Wechsler, Risa H. and Du, Xiaolong and Benson, Andrew and Nierenberg, Anna M. and Treu, Tommaso",
    title = "{Dark Matter Constraints from a Unified Analysis of Strong Gravitational Lenses and Milky Way Satellite Galaxies}",
    eprint = "2101.07810",
    archivePrefix = "arXiv",
    primaryClass = "astro-ph.CO",
    doi = "10.3847/1538-4357/abf9a3",
    journal = "Astrophys. J.",
    volume = "917",
    number = "1",
    pages = "7",
    year = "2021"
}

@article{deBelsunce:2025qku,
    author = "de Belsunce, R. and others",
    title = "{Cosmology from Planck CMB lensing and DESI DR1 quasar tomography}",
    eprint = "2506.22416",
    archivePrefix = "arXiv",
    primaryClass = "astro-ph.CO",
    reportNumber = "FERMILAB-PUB-25-0443-PPD",
    doi = "10.1088/1475-7516/2025/10/077",
    journal = "JCAP",
    volume = "10",
    pages = "077",
    year = "2025"
}

@article{Tsedrik:2025hmj,
    author = "Tsedrik, Maria and Carrilho, Pedro and Moretti, Chiara",
    title = "{The simple way to measure evolving dark energy without prior-volume effects}",
    eprint = "2509.09562",
    archivePrefix = "arXiv",
    primaryClass = "astro-ph.CO",
    doi = "10.1088/1475-7516/2026/04/030",
    journal = "JCAP",
    volume = "04",
    pages = "030",
    year = "2026"
}

@article{Maus:2024dzi,
    author = "Maus, M. and others",
    title = "{An analysis of parameter compression and Full-Modeling techniques with Velocileptors for DESI 2024 and beyond}",
    eprint = "2404.07312",
    archivePrefix = "arXiv",
    primaryClass = "astro-ph.CO",
    doi = "10.1088/1475-7516/2025/01/138",
    journal = "JCAP",
    volume = "01",
    pages = "138",
    year = "2025"
}

@software{polybin3d,
  author = {{Philcox}, Oliver H.~E.},
  title = {{PolyBin3D: Binned polyspectrum estimation for 3D large-scale structure}},
  howpublished = {Astrophysics Source Code Library, record ascl:2404.006},
  year = {2024},
  month = apr,
  eid = {ascl:2404.006},
  adsurl = {https://ui.adsabs.harvard.edu/abs/2024ascl.soft04006P},
}

@article{Chudaykin:2024wlw,
  author = {Chudaykin, Anton and Ivanov, Mikhail M. and Nishimichi, Takahiro},
  title = {{On priors and scale cuts in EFT-based full-shape analyses}},
  eprint = {2410.16358},
  archiveprefix = {arXiv},
  primaryclass = {astro-ph.CO},
  month = {10},
  year = {2024},
}

@article{Meerburg:2013dla,
    author = "Meerburg, P. Daniel and Spergel, David N.",
    title = "{Searching for oscillations in the primordial power spectrum. II. Constraints from Planck data}",
    eprint = "1308.3705",
    archivePrefix = "arXiv",
    primaryClass = "astro-ph.CO",
    doi = "10.1103/PhysRevD.89.063537",
    journal = "Phys. Rev. D",
    volume = "89",
    number = "6",
    pages = "063537",
    year = "2014"
}

@article{Poulin:2018cxd,
    author = "Poulin, Vivian and Smith, Tristan L. and Karwal, Tanvi and Kamionkowski, Marc",
    title = "{Early Dark Energy Can Resolve The Hubble Tension}",
    eprint = "1811.04083",
    archivePrefix = "arXiv",
    primaryClass = "astro-ph.CO",
    doi = "10.1103/PhysRevLett.122.221301",
    journal = "Phys. Rev. Lett.",
    volume = "122",
    number = "22",
    pages = "221301",
    year = "2019"
}

@article{Amendola:2023awr,
    author = "Amendola, Luca and Marinucci, Marco and Pietroni, Massimo and Quartin, Miguel",
    title = "{Improving precision and accuracy in cosmology with model-independent spectrum and bispectrum}",
    eprint = "2307.02117",
    archivePrefix = "arXiv",
    primaryClass = "astro-ph.CO",
    doi = "10.1088/1475-7516/2024/01/001",
    journal = "JCAP",
    volume = "01",
    pages = "001",
    year = "2024"
}

@article{Connor:2026nex,
    author = "Connor, Liam and others",
    title = "{The DSA/Chronoscope fast radio burst survey: forecasts and science overview}",
    eprint = "2608.30943",
    archivePrefix = "arXiv",
    primaryClass = "astro-ph.HE",
    month = "8",
    year = "2026"
}

@article{Newburgh:2016mwi,
    author = "Newburgh, L. B. and others",
    editor = "Hall, Helen J. and Gilmozzi, Roberto and Marshall, Heather K.",
    title = "{HIRAX: A Probe of Dark Energy and Radio Transients}",
    eprint = "1607.02059",
    archivePrefix = "arXiv",
    primaryClass = "astro-ph.IM",
    doi = "10.1117/12.2234286",
    journal = "Proc. SPIE Int. Soc. Opt. Eng.",
    volume = "9906",
    pages = "99065X",
    year = "2016"
}

@inproceedings{Bandura2026OverviewOT,
  title={Overview of the Canadian hydrogen observatory and radio transient detector (CHORD) project},
  author={Kevin Bandura and Leonid Belostotski and Lindsay M. Berkhout and Gianni Bernardi and Akanksha Bij and Duncan Cameron-Steinke and Arnab Chakraborty and H. Cynthia Chiang and Jean-François Cliche and Sophia Da Costa and Evan Davies-Velie and Matt A. Dobbs and Emmanuel Fonseca and Simon Foreman and Qwin Goodwin and Ian Hendricksen and Jason W. T. Hessels and Alex S. Hill and Mohammad Nouroz N. Islam and Michael Jafs and Aditya Krishna Karigiri Madhusudhan and Gordon E. Lacy and Dustin Lang and Calvin Leung and Jessie Lin and Adrian Liu and Vincent Mackay and Kiyoshi W. Masui and Juan Mena-Parra and James B. Mertens and Daniele Michilli and Kenzie Nimmo and Robert Pascua and Maura Pilia and Andrea Possenti and Aniket Prasad and Andre Renard and Sophia D'Agostino Rubens and Mawson W. Sammons and Erik Schnetter and Paul Scholz and Seth Robert Siegel and Jonathan L. Sievers and Kendrick M. Smith and Kristine Spekkens and S. Tiwari and Martin Topinka and Matteo Trudu and Keith Vanderlinde and Dallas Wulf and Yi-Fan Zhao},
  booktitle={Astronomical Telescopes + Instrumentation},
  year={2026},
  url={https://api.semanticscholar.org/CorpusID:290118973}
}

@article{CHIMEFRB:2025crt,
    author = "Amiri, Mandana and others",
    collaboration = "CHIME/FRB",
    title = "{CHIME/FRB Outriggers: Design Overview}",
    eprint = "2504.05192",
    archivePrefix = "arXiv",
    primaryClass = "astro-ph.HE",
    doi = "10.3847/1538-4357/adfdcc",
    journal = "Astrophys. J.",
    volume = "993",
    number = "1",
    pages = "55",
    year = "2025"
}

@article{Hill:2020osr,
    author = "Hill, J. Colin and McDonough, Evan and Toomey, Michael W. and Alexander, Stephon",
    title = "{Early dark energy does not restore cosmological concordance}",
    eprint = "2003.07355",
    archivePrefix = "arXiv",
    primaryClass = "astro-ph.CO",
    doi = "10.1103/PhysRevD.102.043507",
    journal = "Phys. Rev. D",
    volume = "102",
    number = "4",
    pages = "043507",
    year = "2020"
}

@article{McDonough:2023qcu,
    author = "McDonough, Evan and Hill, J. Colin and Ivanov, Mikhail M. and La Posta, Adrien and Toomey, Michael W.",
    title = "{Observational constraints on early dark energy}",
    eprint = "2310.19899",
    archivePrefix = "arXiv",
    primaryClass = "astro-ph.CO",
    reportNumber = "MIT-CTP/5618",
    doi = "10.1142/S0218271824300039",
    journal = "Int. J. Mod. Phys. D",
    volume = "33",
    number = "11",
    pages = "2430003",
    year = "2024"
}

@article{Karwal:2016vyq,
    author = "Karwal, Tanvi and Kamionkowski, Marc",
    title = "{Dark energy at early times, the Hubble parameter, and the string axiverse}",
    eprint = "1608.01309",
    archivePrefix = "arXiv",
    primaryClass = "astro-ph.CO",
    doi = "10.1103/PhysRevD.94.103523",
    journal = "Phys. Rev. D",
    volume = "94",
    number = "10",
    pages = "103523",
    year = "2016"
}

@article{Chen:2026gxp,
    author = "Chen, Shi-Fan and Chudaykin, Anton and Ivanov, Mikhail M. and Philcox, Oliver H. E. and Ballardini, Mario",
    title = "{Constraints on Primordial Oscillatory Features from the Power Spectrum and Bispectrum of Redshift-Space Galaxy Clustering in DESI DR1}",
    eprint = "2610.10530",
    archivePrefix = "arXiv",
    primaryClass = "astro-ph.CO",
    month = "10",
    year = "2026"
}

@article{Saraivanov:2026sxc,
    author = "Saraivanov, Evan and Rubira, Henrique and Miranda, Vivian and Eifler, Tim",
    title = "{Toward the two-loop EFTofLSS in galaxy lensing surveys}",
    eprint = "2603.13031",
    archivePrefix = "arXiv",
    primaryClass = "astro-ph.CO",
    doi = "10.1103/rt45-qyn8",
    journal = "Phys. Rev. D",
    volume = "114",
    number = "8",
    pages = "083524",
    year = "2026"
}

@article{Chudaykin:2025lww,
    author = "Chudaykin, Anton and Ivanov, Mikhail M. and Philcox, Oliver H. E.",
    title = "{Reanalyzing DESI DR1. II. Constraints on dark energy, spatial curvature, and neutrino masses}",
    eprint = "2511.20757",
    archivePrefix = "arXiv",
    primaryClass = "astro-ph.CO",
    reportNumber = "MIT-CTP/5960",
    doi = "10.1103/42f4-grkj",
    journal = "Phys. Rev. D",
    volume = "113",
    number = "12",
    pages = "123506",
    year = "2026"
}

@article{Ivanov:2026dvl,
    author = "Ivanov, Mikhail M. and Sullivan, James M. and de Belsunce, Roger and Chen, Shi-Fan and Chudaykin, Anton and Maus, Mark and Philcox, Oliver H. E.",
    title = "{Reanalyzing DESI DR1: IV. Percent-level cosmological constraints from combined probes and robust evidence for the normal neutrino mass hierarchy}",
    eprint = "2601.16165",
    archivePrefix = "arXiv",
    primaryClass = "astro-ph.CO",
    reportNumber = "MIT-CTP/5993",
    doi = "10.1103/sjff-yj2t",
    journal = "Phys. Rev. D",
    volume = "114",
    number = "6",
    pages = "063526",
    year = "2026"
}

@article{Voruz:2013vqa,
    author = "Voruz, Luc and Lesgourgues, Julien and Tram, Thomas",
    title = "{The effective gravitational decoupling between dark matter and the CMB}",
    eprint = "1312.5301",
    archivePrefix = "arXiv",
    primaryClass = "astro-ph.CO",
    reportNumber = "CERN-PH-TH-2013-313, LAPTH-073-13",
    doi = "10.1088/1475-7516/2014/03/004",
    journal = "JCAP",
    volume = "03",
    pages = "004",
    year = "2014"
}

@article{Ivanov:2024jtl,
    author = {Ivanov, Mikhail M. and Toomey, Michael W. and Kara\c{c}ayl\i{}, Naim G\"oksel},
    title = "{Fundamental physics with the Lyman-alpha forest: constraints on the growth of structure and neutrino masses from SDSS with effective field theory}",
    eprint = "2405.13208",
    archivePrefix = "arXiv",
    primaryClass = "astro-ph.CO",
    reportNumber = "MIT-CTP/5721",
    month = "5",
    year = "2024"
}

@article{Chen:2024vuf,
    author = "Chen, Shi-Fan and Ivanov, Mikhail M. and Philcox, Oliver H. E. and Wenzl, Lukas",
    title = "{Suppression without Thawing: Constraining Structure Formation and Dark Energy with Galaxy Clustering}",
    eprint = "2406.13388",
    archivePrefix = "arXiv",
    primaryClass = "astro-ph.CO",
    month = "6",
    year = "2024"
}

@article{Garny:2018byk,
    author = "Garny, Mathias and Konstandin, Thomas and Sagunski, Laura and Tulin, Sean",
    title = "{Lyman-$\alpha$ forest constraints on interacting dark sectors}",
    eprint = "1805.12203",
    archivePrefix = "arXiv",
    primaryClass = "astro-ph.CO",
    reportNumber = "TUM-HEP-1141-18, DESY-18-081, TUM-HEP 1141/18, DESY 18-081",
    doi = "10.1088/1475-7516/2018/09/011",
    journal = "JCAP",
    volume = "09",
    pages = "011",
    year = "2018"
}

@article{Irsic:2017yje,
    author = "Ir\v{s}i\v{c}, Vid and Viel, Matteo and Haehnelt, Martin G. and Bolton, James S. and Becker, George D.",
    title = "{First constraints on fuzzy dark matter from Lyman-$\alpha$ forest data and hydrodynamical simulations}",
    eprint = "1703.04683",
    archivePrefix = "arXiv",
    primaryClass = "astro-ph.CO",
    doi = "10.1103/PhysRevLett.119.031302",
    journal = "Phys. Rev. Lett.",
    volume = "119",
    number = "3",
    pages = "031302",
    year = "2017"
}

@article{Hui:2016ltb,
    author = "Hui, Lam and Ostriker, Jeremiah P. and Tremaine, Scott and Witten, Edward",
    title = "{Ultralight scalars as cosmological dark matter}",
    eprint = "1610.08297",
    archivePrefix = "arXiv",
    primaryClass = "astro-ph.CO",
    doi = "10.1103/PhysRevD.95.043541",
    journal = "Phys. Rev. D",
    volume = "95",
    number = "4",
    pages = "043541",
    year = "2017"
}

@article{Viel:2013fqw,
    author = "Viel, Matteo and Becker, George D. and Bolton, James S. and Haehnelt, Martin G.",
    title = "{Warm dark matter as a solution to the small scale crisis: New constraints from high redshift Lyman-\ensuremath{\alpha} forest data}",
    eprint = "1306.2314",
    archivePrefix = "arXiv",
    primaryClass = "astro-ph.CO",
    doi = "10.1103/PhysRevD.88.043502",
    journal = "Phys. Rev. D",
    volume = "88",
    pages = "043502",
    year = "2013"
}

@article{Seljak:2006qw,
    author = "Seljak, Uros and Makarov, Alexey and McDonald, Patrick and Trac, Hy",
    title = "{Can sterile neutrinos be the dark matter?}",
    eprint = "astro-ph/0602430",
    archivePrefix = "arXiv",
    doi = "10.1103/PhysRevLett.97.191303",
    journal = "Phys. Rev. Lett.",
    volume = "97",
    pages = "191303",
    year = "2006"
}

@article{Croft:1997jf,
    author = "Croft, Rupert A. C. and Weinberg, David H. and Katz, Neal and Hernquist, Lars",
    title = "{Recovery of the power spectrum of mass fluctuations from observations of the Lyman alpha forest}",
    eprint = "astro-ph/9708018",
    archivePrefix = "arXiv",
    doi = "10.1086/305289",
    journal = "Astrophys. J.",
    volume = "495",
    pages = "44",
    year = "1998"
}

@article{Ivanov:2022mrd,
    author = "Ivanov, Mikhail M.",
    title = "{Effective Field Theory for Large Scale Structure}",
    eprint = "2212.08488",
    archivePrefix = "arXiv",
    primaryClass = "astro-ph.CO",
    month = "12",
    year = "2022"
}

@article{Ivanov:2021fbu,
    author = "Ivanov, Mikhail M. and Philcox, Oliver H. E. and Simonovi\'c, Marko and Zaldarriaga, Matias and Nischimichi, Takahiro and Takada, Masahiro",
    title = "{Cosmological constraints without nonlinear redshift-space distortions}",
    eprint = "2110.00006",
    archivePrefix = "arXiv",
    primaryClass = "astro-ph.CO",
    reportNumber = "YITP-21-106, YITP-21-10, CERN-TH-2021-143",
    doi = "10.1103/PhysRevD.105.043531",
    journal = "Phys. Rev. D",
    volume = "105",
    number = "4",
    pages = "043531",
    year = "2022"
}

@article{Philcox:2020zyp,
    author = "Philcox, Oliver H. E. and Ivanov, Mikhail M. and Zaldarriaga, Matias and Simonovic, Marko and Schmittfull, Marcel",
    title = "{Fewer Mocks and Less Noise: Reducing the Dimensionality of Cosmological Observables with Subspace Projections}",
    eprint = "2009.03311",
    archivePrefix = "arXiv",
    primaryClass = "astro-ph.CO",
    reportNumber = "CERN-TH-2020-146, INR-TH-2020-037",
    doi = "10.1103/PhysRevD.103.043508",
    journal = "Phys. Rev. D",
    volume = "103",
    number = "4",
    pages = "043508",
    year = "2021"
}

@article{Chudaykin:2020aoj,
    author = "Chudaykin, Anton and Ivanov, Mikhail M. and Philcox, Oliver H. E. and Simonovi\'c, Marko",
    title = "{Nonlinear perturbation theory extension of the Boltzmann code CLASS}",
    eprint = "2004.10607",
    archivePrefix = "arXiv",
    primaryClass = "astro-ph.CO",
    reportNumber = "INR-TH-2020-016, CERN-TH-2020-062",
    doi = "10.1103/PhysRevD.102.063533",
    journal = "Phys. Rev. D",
    volume = "102",
    number = "6",
    pages = "063533",
    year = "2020"
}

@article{Desjacques:2016bnm,
      author         = "Desjacques, Vincent and Jeong, Donghui and Schmidt,
                        Fabian",
      title          = "{Large-Scale Galaxy Bias}",
      journal        = "Phys. Rept.",
      volume         = "733",
      year           = "2018",
      pages          = "1-193",
      doi            = "10.1016/j.physrep.2017.12.002",
      eprint         = "1611.09787",
      archivePrefix  = "arXiv",
      primaryClass   = "astro-ph.CO",
      SLACcitation   = "%%CITATION = ARXIV:1611.09787;%%"
}

@article{Ivanov:2018gjr,
      author         = "Ivanov, Mikhail M. and Sibiryakov, Sergey",
      title          = "{Infrared Resummation for Biased Tracers in Redshift
                        Space}",
      journal        = "JCAP",
      volume         = "1807",
      year           = "2018",
      number         = "07",
      pages          = "053",
      doi            = "10.1088/1475-7516/2018/07/053",
      eprint         = "1804.05080",
      archivePrefix  = "arXiv",
      primaryClass   = "astro-ph.CO",
      reportNumber   = "CERN-TH-2018-076, INR-TH-2018-006",
      SLACcitation   = "%%CITATION = ARXIV:1804.05080;%%"
}

@article{Carrasco:2013mua,
    author = "Carrasco, John Joseph M. and Foreman, Simon and Green, Daniel and Senatore, Leonardo",
    archivePrefix = "arXiv",
    doi = "10.1088/1475-7516/2014/07/057",
    eprint = "1310.0464",
    journal = "JCAP",
    pages = "057",
    primaryClass = "astro-ph.CO",
    title = "{The Effective Field Theory of Large Scale Structures at Two Loops}",
    volume = "07",
    year = "2014"
}

@article{McDonald:2009dh,
      author         = "McDonald, Patrick and Roy, Arabindo",
      title          = "{Clustering of dark matter tracers: generalizing bias for
                        the coming era of precision LSS}",
      journal        = "JCAP",
      volume         = "0908",
      year           = "2009",
      pages          = "020",
      doi            = "10.1088/1475-7516/2009/08/020",
      eprint         = "0902.0991",
      archivePrefix  = "arXiv",
      primaryClass   = "astro-ph.CO",
      SLACcitation   = "%%CITATION = ARXIV:0902.0991;%%"
}

@article{Desjacques:2018pfv,
          author         = "Desjacques, Vincent and Jeong, Donghui and Schmidt,
                                  Fabian",
                            title          = "{The Galaxy Power Spectrum and Bispectrum in Redshift
                                                    Space}",
      journal        = "JCAP",
            volume         = "1812",
              year           = "2018",
                number         = "12",
                  pages          = "035",
                        doi            = "10.1088/1475-7516/2018/12/035",
                          eprint         = "1806.04015",
                            archivePrefix  = "arXiv",
                              primaryClass   = "astro-ph.CO",
                                    SLACcitation   = "%%CITATION = ARXIV:1806.04015;%%"
}

@article{Palanque-Delabrouille:2015pga,
      author         = "Palanque-Delabrouille, Nathalie and others",
      title          = "{Neutrino masses and cosmology with Lyman-alpha forest
                        power spectrum}",
      journal        = "JCAP",
      volume         = "1511",
      year           = "2015",
      number         = "11",
      pages          = "011",
      doi            = "10.1088/1475-7516/2015/11/011",
      eprint         = "1506.05976",
      archivePrefix  = "arXiv",
      primaryClass   = "astro-ph.CO",
      SLACcitation   = "%%CITATION = ARXIV:1506.05976;%%"
}

@article{Beutler:2019ojk,
      author         = "Beutler, Florian and Biagetti, Matteo and Green, Daniel
                        and Slosar, Anže and Wallisch, Benjamin",
      title          = "{Primordial Features from Linear to Nonlinear Scales}",
      year           = "2019",
      eprint         = "1906.08758",
      archivePrefix  = "arXiv",
      primaryClass   = "astro-ph.CO",
      SLACcitation   = "%%CITATION = ARXIV:1906.08758;%%"
}

@article{Ivanov:2020ril,
    author = "Ivanov, Mikhail M. and McDonough, Evan and Hill, J. Colin and Simonovi\'c, Marko and Toomey, Michael W. and Alexander, Stephon and Zaldarriaga, Matias",
    title = "{Constraining Early Dark Energy with Large-Scale Structure}",
    eprint = "2006.11235",
    archivePrefix = "arXiv",
    primaryClass = "astro-ph.CO",
    reportNumber = "INR-TH-2020-035; CERN-TH-2020-103",
    doi = "10.1103/PhysRevD.102.103502",
    journal = "Phys. Rev. D",
    volume = "102",
    number = "10",
    pages = "103502",
    year = "2020"
}

@article{Ivanov:2019hqk,
    author = "Ivanov, Mikhail M. and Simonovi\'c, Marko and Zaldarriaga, Matias",
    title = "{Cosmological Parameters and Neutrino Masses from the Final Planck and Full-Shape BOSS Data}",
    eprint = "1912.08208",
    archivePrefix = "arXiv",
    primaryClass = "astro-ph.CO",
    reportNumber = "INR-TH-2019-023, CERN-TH-2019-217",
    doi = "10.1103/PhysRevD.101.083504",
    journal = "Phys. Rev. D",
    volume = "101",
    number = "8",
    pages = "083504",
    year = "2020"
}

@article{Chudaykin:2019ock,
    author = "Chudaykin, Anton and Ivanov, Mikhail M.",
    title = "{Measuring neutrino masses with large-scale structure: Euclid forecast with controlled theoretical error}",
    eprint = "1907.06666",
    archivePrefix = "arXiv",
    primaryClass = "astro-ph.CO",
    reportNumber = "INR-TH-2019-014",
    doi = "10.1088/1475-7516/2019/11/034",
    journal = "JCAP",
    volume = "11",
    pages = "034",
    year = "2019"
}

@article{Vasudevan:2019ewf,
    author = "Vasudevan, Anagha and Ivanov, Mikhail M. and Sibiryakov, Sergey and Lesgourgues, Julien",
    title = "{Time-sliced perturbation theory with primordial non-Gaussianity and effects of large bulk flows on inflationary oscillating features}",
    eprint = "1906.08697",
    archivePrefix = "arXiv",
    primaryClass = "astro-ph.CO",
    reportNumber = "CERN-TH-2019-091, INR-TH-2019-012, TTK-19-22",
    doi = "10.1088/1475-7516/2019/09/037",
    journal = "JCAP",
    volume = "09",
    pages = "037",
    year = "2019"
}

@article{Lewis:2006fu,
      author         = "Lewis, Antony and Challinor, Anthony",
      title          = "{Weak gravitational lensing of the CMB}",
      journal        = "Phys. Rept.",
      volume         = "429",
      year           = "2006",
      pages          = "1-65",
      doi            = "10.1016/j.physrep.2006.03.002",
      eprint         = "astro-ph/0601594",
      archivePrefix  = "arXiv",
      primaryClass   = "astro-ph",
      SLACcitation   = "%%CITATION = ASTRO-PH/0601594;%%"
}

@article{Tegmark:1997yq,
    author = "Tegmark, Max and Hamilton, Andrew J.S. and Strauss, Michael A. and Vogeley, Michael S. and Szalay, Alexander S.",
    archivePrefix = "arXiv",
    doi = "10.1086/305663",
    eprint = "astro-ph/9708020",
    journal = "Astrophys. J.",
    pages = "555--576",
    reportNumber = "IASSNS-AST-97-46",
    title = "{Measuring the galaxy power spectrum with future redshift surveys}",
    volume = "499",
    year = "1998"
}

@article{Tegmark:1997rp,
    author = "Tegmark, Max",
    archivePrefix = "arXiv",
    doi = "10.1103/PhysRevLett.79.3806",
    eprint = "astro-ph/9706198",
    journal = "Phys. Rev. Lett.",
    pages = "3806--3809",
    reportNumber = "IASSNS-AST-97-44",
    title = "{Measuring cosmological parameters with galaxy surveys}",
    volume = "79",
    year = "1997"
}

@ARTICLE{Ivanov2024,
       author = {{Ivanov}, Mikhail M.},
        title = "{Lyman alpha forest power spectrum in effective field theory}",
      journal = {\prd},
         year = 2024,
        month = jan,
       volume = {109},
       number = {2},
          eid = {023507},
        pages = {023507},
          doi = {10.1103/PhysRevD.109.023507},
archivePrefix = {arXiv},
       eprint = {2309.10133},
 primaryClass = {astro-ph.CO},
       adsurl = {https://ui.adsabs.harvard.edu/abs/2024PhRvD.109b3507I}
}

@article{Chudaykin:2025aux,
    author = "Chudaykin, Anton and Ivanov, Mikhail M. and Philcox, Oliver H. E.",
    title = "{Reanalyzing DESI DR1. I. {\ensuremath{\Lambda}}CDM constraints from the power spectrum and bispectrum}",
    eprint = "2507.13433",
    archivePrefix = "arXiv",
    primaryClass = "astro-ph.CO",
    reportNumber = "MIT-CPT/5890",
    doi = "10.1103/qsnt-dppc",
    journal = "Phys. Rev. D",
    volume = "113",
    number = "6",
    pages = "063502",
    year = "2026"
}

\appendix

\section{Correlation matrices for each compressed data vector} 
\label{app:corr_matrices}

In Figs.~\ref{fig:CMBlens_corr_modes}--\ref{fig:Lya_corr_modes} we show the correlation matrices, $\rho_{ij}=\mathbf C^X_{ij}/\sqrt{\mathbf C^X_{ii}\,\mathbf C^X_{jj}}$, of the compressed data vectors $\mathbf d^X=(\hat{\bm\theta}^X_{\rm cosmo},\hat{\bm p}^X)$ of Sec.~\ref{sec:jointlike} for 
the six DESI DR1 samples,
\textit{Planck} PR4 + ACT DR6 CMB lensing observations, 
and the high-resolution MIKE/HIRES \Lya forest data. The bias and EFT parameters are marginalized over and we stack this part of the covariance with the one for the cosmological parameters. In each panel, the cosmology block sits in the bottom-left corner and the bandpower block in the top-right corner, and the two off-diagonal blocks show the response of the reconstructed bandpowers to changes in cosmological parameters. Note that for the fits we use flat priors on $\bm\theta_{\rm cosmo}$. When using a single tracer some cosmological parameters are unconstrained which appear as correlation coefficients close to $\pm1$ (red or blue) in the cosmology block (bottom left corner). 
In the joint likelihood, however, these degeneracies are resolved by including the CMB primaries either through the full likelihood or a Gaussian compressed version thereof.


In Fig.~\ref{fig:DESI_cov} for each DESI sample, we find an increasing degree of cross-correlation between the $k$-bins with increasing sample redshift. 
In Fig.~\ref{fig:CMBlens_corr_modes} we show the correlation matrix for CMB lensing. The lensing kernel introduces very mild coupling between adjacent $k$-bins. 
Both correlation matrices (DESI and CMB lensing data) include a smoothness prior to regularize the covariance matrices.
Finally, in Fig.~\ref{fig:Lya_corr_modes} we show the correlation matrix for the \Lya forest where we have increased correlation among the small-scale $k$-bins. This stems from the fact that the counterterms needed to regularize the 1D integral are most sensitive to the small scales.

\begin{figure*}
    \centering
    \includegraphics[width=0.9\linewidth]{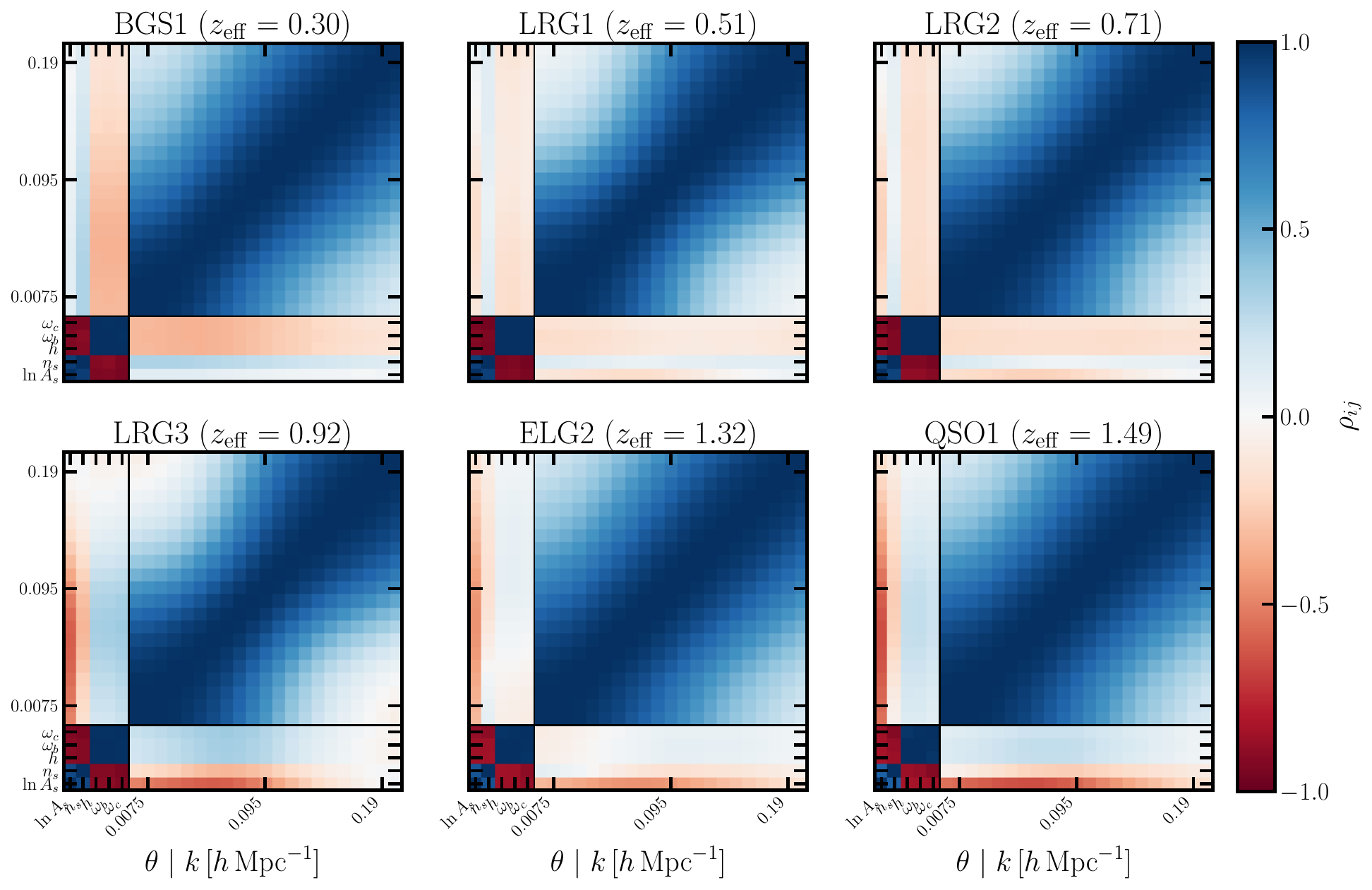}\\
    \caption{\textbf{Correlation matrices DESI DR1 data:} Data samples introduced in Sec.~\ref{sec:data} from DESI DR1 centered at their respective effective redshifts $z_{\rm eff}=0.30,\, 0.51,\, 0.71,\, 0.92,\, 1.32,\, 1.49$ for the BGS, LRG1, LRG2, LRG3, ELG2 and QSO samples. The correlation matrix is given by $\rho_{ij} = \mathbf{C}_{ij}/\sqrt{\mathbf{C}_{ii}\mathbf{C}_{jj}}$ for covariance matrix $\mathbf{C}_{ij}$ with blue (red) regions indicating fully (anti-) correlated $k$-bins. Each panel shows the correlation matrix of the $(\bm\theta_{\rm cosmo},\hat{\bm p})$ data vector after marginalizing over the bias and EFT parameters. As expected, the reconstruction increases the error bars at low and high $k$ and correlates neighboring wavenumbers.
    }
    \label{fig:DESI_cov}
\end{figure*}

\begin{figure}
    \centering
    \includegraphics[width=\linewidth]{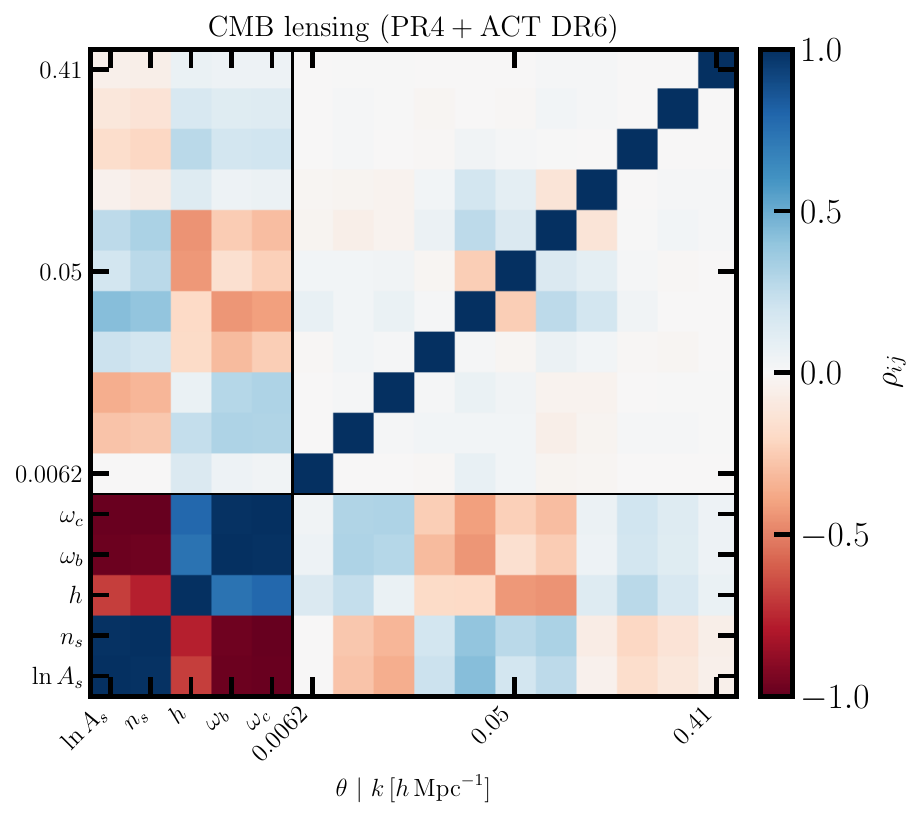}
    \caption{\textbf{CMB lensing reconstruction correlation matrix}: Correlation matrix $\rho_{ij}$ of the reconstructed CMB lensing data vector as measured by ACT DR6 and \emph{Planck} PR4. The broad lensing kernel slightlz correlates the data points along the $k$-direction when projecting from angular bandpowers to 3D $k$-modes. }
    \label{fig:CMBlens_corr_modes}
\end{figure}

\begin{figure}
    \centering
    \includegraphics[width=0.9\linewidth]{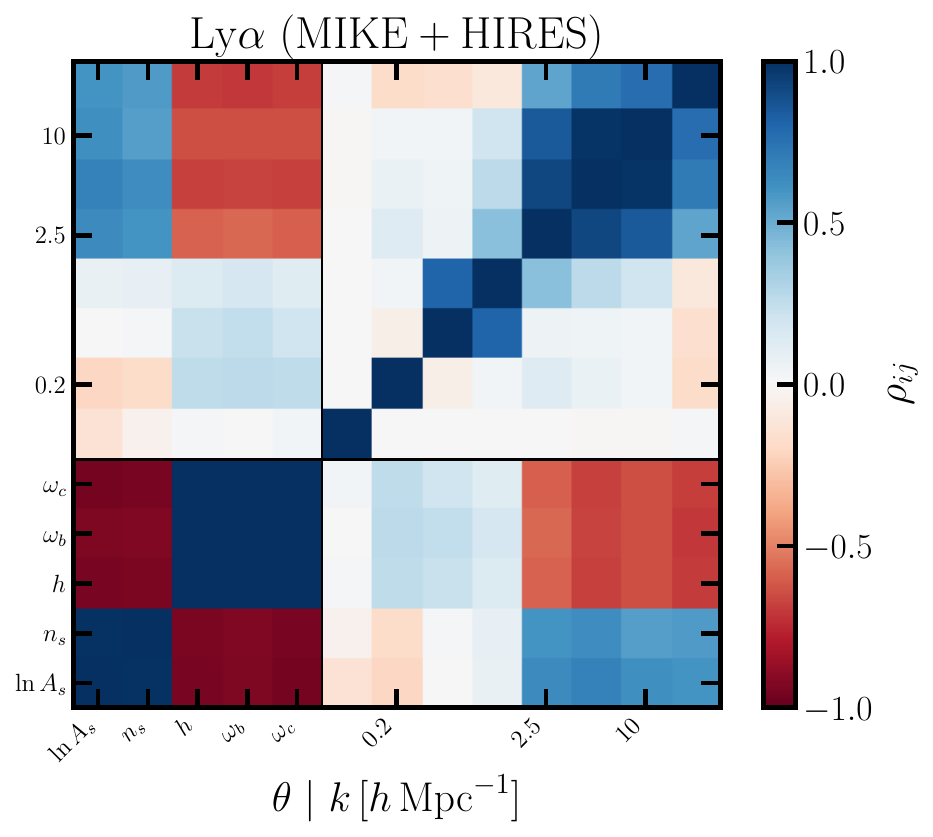}
    \caption{\textbf{\Lya forest reconstruction correlation matrix}: Correlation matrix $\rho_{ij}$ of the reconstructed
    $P_{\mathrm{mm}}(k,z{=}0)$ from the MIKE/HIRES \Lya forest data, introduced in Sec.~\ref{sec:data}. We combine all the measured one-dimensional spectra in the redshift bins $z=4.2-5.4$.}
    \label{fig:Lya_corr_modes}
\end{figure}

\end{document}